\documentclass[11pt,letterpaper]{article}
\usepackage[margin=1in]{geometry}
\usepackage[T1]{fontenc}
\usepackage[utf8]{inputenc}
\usepackage{lmodern}
\usepackage{amsmath,amssymb,amsthm,bm,dsfont}
\usepackage{graphicx,float}
\usepackage[figuresright]{rotating}
\usepackage{tikz}
\usetikzlibrary{arrows.meta}
\usepackage{booktabs,array,longtable,etoolbox}
\usepackage{caption}
\AtBeginEnvironment{table}{\renewcommand{\footnotesize}{\small}}
\usepackage{titlesec,titletoc}
\titleformat{\section}{\normalfont\large\bfseries}{\thesection}{.65em}{}
\titleformat{\subsection}{\normalfont\normalsize\bfseries}{\thesubsection}{.65em}{}
\usepackage[round,authoryear]{natbib}
\bibpunct{(}{)}{;}{a}{,}{,}
\usepackage[unicode,hidelinks,bookmarksnumbered]{hyperref}
\usepackage{bookmark}
\hypersetup{pdftitle={Augmenting Matching-Adjusted Indirect Comparisons Under Simple and Covariate-Adaptive Randomization Schemes},%
  pdfauthor={Enrico Roma, Marie-Félicia Beclin, Antonio Remiro-Azócar, Shu Yang, Tat-Thang Vo}}
\allowdisplaybreaks[1]
\newcommand{\E}{\mathbb{E}}
\newcommand{\PP}{\mathbb{P}}
\newcommand{\1}{\mathds{1}}

\DeclareMathOperator{\Var}{Var}
\DeclareMathOperator{\Cov}{Cov}

\newcommand{\indep}{\mathpalette{\independenT}{\perp}}

\newcommand{\Pn}{\mathbb P_N}
\DeclareMathOperator{\diag}{diag}
\newtheorem{theorem}{Theorem}
\newtheorem{lemma}{Lemma}
\newtheorem{corollary}{Corollary}
\newtheorem{proposition}{Proposition}
\theoremstyle{remark}
\newtheorem{remark}{Remark}
\theoremstyle{plain}
\newtheorem{stheorem}{Theorem}[section]
\newtheorem{slemma}[stheorem]{Lemma}
\newtheorem{sproposition}[stheorem]{Proposition}
\newtheorem{scorollary}[stheorem]{Corollary}
\newtheorem{sassumption}[stheorem]{Condition}
\theoremstyle{remark}

\begin{document}
\addtocontents{toc}{\protect\setcounter{tocdepth}{-1}}
\label{firstpage}
\begin{center}
  {\fontsize{14}{17}\selectfont\bfseries Augmenting Matching-Adjusted Indirect Comparisons\\Under Simple and Covariate-Adaptive Randomization Schemes\par}
  \vspace{1.15em}
  {\large Enrico Roma$^{1,*}$,
Marie-Félicia Beclin$^{1}$,
Antonio Remiro-Azócar$^{2,3}$,
\\[2pt]Shu Yang$^{4}$,
and Tat-Thang Vo$^{1}$\par}
  \vspace{.8em}
  {\small $^{1}$EPILOGY, IMRB, INSERM U955, Université Paris-Est Créteil, F-94010 Créteil, France\\[1pt]
$^{2}$External Collaboration and Experimentation, Novo, Madrid, Spain\\[1pt]
$^{3}$Department of Statistical Science, University College London, London, United Kingdom\\[1pt]
$^{4}$Department of Statistics, North Carolina State University, Raleigh, NC, USA\par}
  \vspace{.35em}
  {\small $^{*}$\textit{email:} \href{mailto:enrico.roma@u-pec.fr}{enrico.roma@u-pec.fr}\par}
\end{center}
\begin{abstract}
Indirect treatment comparisons in health technology assessment often combine individual participant data from a source trial with aggregate summaries from a target trial. Matching-adjusted indirect comparison (MAIC) reweights source participants to match target covariate moments. Even after weighting, chance imbalances in prognostic covariates between randomized treatment arms remain a potential source of sampling variability. We propose treatment-augmented MAIC (T-MAIC), which combines outcome regression with known assignment probabilities to construct a mean-zero adjustment. It preserves the MAIC weights and requires no additional target information. With target summaries held fixed, we derive the efficient influence function for transported treatment means under an exponential tilting model. Under suitable conditions, T-MAIC with consistently estimated outcome regressions attains the semiparametric efficiency bound in the source model and has the same Gaussian limit across admissible covariate-adaptive designs with common assignment probabilities. We also propose a calibration procedure that restores randomization universality even when the outcome models are misspecified. Under Bernoulli randomization, we characterize when two-stage MAIC and arm-specific entropy balancing are first-order equivalent to optimally augmented T-MAIC. We show how to account for uncertainty in the target summaries even when their covariance matrix is only partially known. We evaluate T-MAIC in simulations and illustrate its use in an anchored comparison of semaglutide and dulaglutide based on data from two randomized phase 3b trials in adults with type 2 diabetes.
\end{abstract}


\section{Introduction}
\label{s:intro}

In health technology assessment (HTA), reimbursement decisions often require comparing interventions that have not been evaluated head-to-head in the same randomized trial \citep{truong2023population}. Even when the conditional treatment-effect function is shared across trial populations, differences in their covariate distributions may lead to different marginal treatment effects, creating a transportability problem \citep{degtiar2023review}. When individual participant data (IPD) are available from both populations, semiparametric methods combining weighting and outcome regression can provide doubly robust and, under suitable conditions, efficient estimators \citep{dahabreh2020extending, degtiar2023review}. In practice, however, IPD are often available for the sponsor's trial, whereas the target trial is represented by aggregate summaries because of data-sharing restrictions \citep{phillippo2016nice}. 

This asymmetric information structure has motivated ad hoc population-adjusted indirect comparison methods, most notably Matching-Adjusted Indirect Comparison (MAIC) \citep{signorovitch2010comparative} and approaches based on outcome regression, such as simulated treatment comparison \citep{caro2010no} or parametric G-computation \citep*{remiro2022parametric}. When targeting marginal effects, the latter require a representation of the joint target covariate distribution over which predictions can be averaged \citep{remiro2022parametric}. In contrast, MAIC targets a marginal estimand by reweighting source-trial participants to reproduce the reported target covariate moments. The same weights can be obtained through entropy balancing, which minimizes their relative entropy with respect to uniform weights subject to the same moment constraints \citep{phillippo2020equivalence}.

The comparative simplicity and assumption-lean formulation of MAIC make it the most widely used population-adjustment method \citep{truong2023population}. It can nevertheless be less efficient than correctly specified parametric G-computation, particularly when weak overlap produces highly variable calibration weights \citep{remiro2022parametric}. This well-studied limitation has motivated remedies such as weight truncation, which entail bias--variance trade-offs \citep{remiro2022two}. A complementary opportunity for precision improvement lies in adjusting for chance covariate imbalance between source-trial treatment arms, arising in finite samples because of randomization \citep{li2017general}. Previous approaches address it by estimating treatment-assignment weights in a two-stage MAIC procedure \citep{remiro2022two} and by using entropy balancing to match target moments within each source arm \citep{josey2021transporting}, with \citet*{chen2023entropy} extending between-arm balance to additional covariate functions. These methods adjust for covariates through weighting.

Using the known treatment-assignment probabilities, we can instead construct an explicit control variate with mean zero over randomization for any fixed function of baseline covariates \citep{tsiatis2008covariate}. By augmenting MAIC with such a control variate, we obtain Treatment-Augmented MAIC (T-MAIC). The estimator retains the original calibration weights, preserves the transported estimand under the same identification conditions, and requires no additional target information. We show that the treatment-specific outcome regressions in the source trial minimize the estimator's first-order variance. The optimal augmentation can therefore be estimated through flexible outcome regression, accommodating arbitrary treatment allocation ratios. Under suitable conditions, T-MAIC attains the semiparametric efficiency bound in the source model with target summaries held fixed.

Under Bernoulli randomization, we derive necessary and sufficient conditions for optimally augmented T-MAIC to be first-order equivalent to two-stage MAIC \citep{remiro2022two} at arbitrary allocation ratios and to the entropy-balancing estimator of \citet{chen2023entropy} under equal allocation. These conditions depend on whether the treatment-model regressors or the balancing functions span specific functions of the unknown outcome regressions. When they fail, optimally augmented T-MAIC achieves strictly smaller asymptotic variance.

Randomized controlled trials often use covariate-adaptive randomization (CAR) to balance prognostic baseline covariates across arms \citep{bannick2025general}. The induced dependence among assignments can affect MAIC's asymptotic variance. Optimal augmentation also yields randomization universality. Under suitable regularity conditions, T-MAIC with consistently estimated source outcome regressions has the same Gaussian limit across admissible source designs sharing the same assignment probabilities. This parallels the results of \citet{bannick2025general} for augmented inverse probability weighted estimators within a single trial. We establish universality with estimated calibration weights and aggregate target summaries, extending MAIC to covariate-dependent assignments. The key is that optimal augmentation yields weighted outcome residuals with mean zero within each randomization stratum. Under suitable conditions, a further regression adjustment ensures universality without asymptotic efficiency loss relative to MAIC, even with misspecified outcome models.

We begin by introducing the notation and framework in Section~\ref{s:notation_framework}, before reviewing MAIC in Section~\ref{sec:maic_estimation} and developing its control-variate augmentation in Section~\ref{sec:control_variate_augmentation}. In Section~\ref{sec:estimation_inference}, we use a first-order expansion of T-MAIC to establish asymptotic normality, characterize the optimal augmentation, and derive conditions for randomization universality. We also derive the efficient influence functions with target summaries held fixed and show how to account for their uncertainty in inference. We then investigate the finite-sample performance of T-MAIC through simulations in Section~\ref{s:simulations} and illustrate its use in an indirect comparison of semaglutide and dulaglutide in Section~\ref{s:data_app}. Section~\ref{s:discussion} concludes the paper.

\section{Notation and Framework}
\label{s:notation_framework}

Consider two populations \(P_s\), indexed by \(s=0\) for the target and \(s=1\) for the source. Let \(L\in\mathcal L\subseteq\mathbb R^p\) denote baseline covariates and \(Y(x,s)\in\mathcal Y\subseteq\mathbb R\) the potential outcome under treatment \(x\in\mathcal X=\{0,1,2\}\) in the context of trial \(s\). Define \(W_s=\left(L,\{Y(x,s)\}_{x\in\mathcal X}\right)\in\mathbb W:=\mathcal L\times\mathcal Y^{|\mathcal X|}\). We draw independent samples \(W_{si}=\left(L_{si},\{Y_{si}(x,s)\}_{x\in\mathcal X}\right)\overset{\mathrm{iid}}{\sim}P_s\), \(i=1,\ldots,n_s\), from the two populations. Under \(P_s\), we write \(L\sim Q_s\) and use \(\mathbb E_s\) for expectation.

\begin{figure}[!htbp]
\centering
\begingroup
\resizebox{\linewidth}{!}{\begingroup%
\definecolor{source}{RGB}{24,70,92}%
\definecolor{target}{RGB}{29,100,79}%
\definecolor{accent}{RGB}{35,65,84}%
\definecolor{assignment}{RGB}{143,65,22}%
\definecolor{muted}{RGB}{82,91,99}%
\definecolor{ghost}{RGB}{138,145,151}%
\begin{tikzpicture}[
  x=1cm,y=1cm,
  every node/.style={outer sep=0pt,align=center},
  panel/.style={draw,line width=.6pt,inner sep=3pt,minimum width=8cm,font=\fontsize{9}{11}\selectfont},
  population/.style={panel,minimum width=5.8cm,minimum height=1.05cm},
  sample/.style={panel,minimum height=1.52cm},
  trial/.style={panel,minimum height=2.12cm},
  info/.style={panel,minimum height=1.87cm},
  flow/.style={-{Stealth[length=2.25mm,width=1.7mm]},line width=.8pt},
  stage/.style={font=\fontsize{10}{12}\selectfont\bfseries,inner sep=1pt},
  note/.style={font=\fontsize{9}{11}\selectfont,inner sep=1pt}
]
  \node[population,draw=target,fill=target!5,text=target] (p0) at (3.75,0)
    {\textbf{Target population} \(P_0\), \(s=0\)\\[2pt]
     \(L\sim Q_0\)\quad \(Y(0,0),\,Y(1,0),\,Y(2,0)\)};
  \node[population,draw=source,fill=source!5,text=source] (p1) at (12.5,0)
    {\textbf{Source population} \(P_1\), \(s=1\)\\[2pt]
     \(L\sim Q_1\)\quad \(Y(0,1),\,Y(1,1),\,Y(2,1)\)};
  \draw[flow,accent] (p1.west) --
    node[note,above=2pt] {\(r(l)=\frac{dQ_0}{dQ_1}(l)\)}
    node[note,below=2pt] {\(Q_0\ll Q_1\)} (p0.east);

  \node[sample,minimum width=7.5cm,draw=target] (sample0) at (3.75,-2.36) {
    \setlength{\arraycolsep}{6pt}%
    \(\begin{array}{@{}cccc@{}}
       L_{0i} & Y_{0i}(0,0) & Y_{0i}(1,0) & Y_{0i}(2,0)\\\midrule
       \ell_{01} & y_{01}(0,0) & y_{01}(1,0) & y_{01}(2,0)\\
       \ell_{02} & y_{02}(0,0) & y_{02}(1,0) & y_{02}(2,0)
    \end{array}\)};
  \node[sample,minimum width=9.2cm,draw=source] (sample1) at (12.5,-2.36) {
    \setlength{\arraycolsep}{6pt}%
    \(\begin{array}{@{}cccc@{}}
       L_{1i} & Y_{1i}(0,1) & Y_{1i}(1,1) & Y_{1i}(2,1)\\\midrule
       \ell_{11} & y_{11}(0,1) & y_{11}(1,1) & y_{11}(2,1)\\
       \ell_{12} & y_{12}(0,1) & y_{12}(1,1) & y_{12}(2,1)
    \end{array}\)};
  \fill[accent!7] (0,-.77) rectangle (17.1,-1.35);
  \node[stage,text=accent] at (8.125,-1.06) {Independent sampling};
  \draw[flow,target] (p0.south) -- node[note,left=5pt] {\(n_0\) participants} (sample0.north);
  \draw[flow,source] (p1.south) -- node[note,right=5pt] {\(n_1\) participants} (sample1.north);

  \node[trial,minimum width=7.5cm,draw=muted,dashed] (trial0) at (3.75,-5.69)
    {\textbf{\textcolor{muted}{Target trial (IPD unavailable)}}\vphantom{\(\{Y_{1i}\}_{i=1}^{n_1}\)}\\[4pt]
     \setlength{\arraycolsep}{2.45pt}%
     \(\begin{array}{@{}cccccc@{}}
       L_{0i} & \textcolor{assignment}{X_{0i}} & Y_{0i}(0,0) & Y_{0i}(1,0) & Y_{0i}(2,0) & Y_{0i}\\\midrule
       \ell_{01} & \textcolor{assignment}{0} & \boldsymbol{y_{01}(0,0)} & \textcolor{ghost}{y_{01}(1,0)} & \textcolor{ghost}{y_{01}(2,0)} & y_{01}(0,0)\\
       \ell_{02} & \textcolor{assignment}{2} & \textcolor{ghost}{y_{02}(0,0)} & \textcolor{ghost}{y_{02}(1,0)} & \boldsymbol{y_{02}(2,0)} & y_{02}(2,0)
     \end{array}\)};
  \node[trial,minimum width=9.2cm,draw=source,minimum height=2.59cm] (trial1) at (12.5,-5.925)
    {\textbf{\textcolor{source}{Source trial}}\quad
     \emph{Available}\enspace\(\mathcal D_1=\{(L_{1i},X_{1i},Y_{1i})\}_{i=1}^{n_1}\)\\[4pt]
     \setlength{\arraycolsep}{2.25pt}%
     \(\begin{array}{@{}cccccccc@{}}
       L_{1i} & \textcolor{source}{G_{1i}} & \textcolor{source}{\pi_{1xi}} & \textcolor{assignment}{X_{1i}} & Y_{1i}(0,1) & Y_{1i}(1,1) & Y_{1i}(2,1) & Y_{1i}\\\midrule
       \ell_{11} & \textcolor{source}{\mathrm{A}} & \textcolor{source}{\pi_x(\mathrm{A})} & \textcolor{assignment}{1} & \textcolor{ghost}{y_{11}(0,1)} & \boldsymbol{y_{11}(1,1)} & \textcolor{ghost}{y_{11}(2,1)} & y_{11}(1,1)\\
       \ell_{12} & \textcolor{source}{\mathrm{B}} & \textcolor{source}{\pi_x(\mathrm{B})} & \textcolor{assignment}{2} & \textcolor{ghost}{y_{12}(0,1)} & \textcolor{ghost}{y_{12}(1,1)} & \boldsymbol{y_{12}(2,1)} & y_{12}(2,1)
     \end{array}\)\\[4pt]
     \emph{Design}\enspace \(\mathbf G_1,\ D,\quad \pi_{1xi}=\pi_x(G_{1i}),\;\;x\in\{1,2\}\)};
  \fill[assignment!7] (0,-3.39) rectangle (17.1,-4.36);
  \node[stage,text=assignment] at (8.125,-3.875) {Randomization};
  \draw[flow,assignment] (sample0.south) --
    node[note,left=6pt] {\(\mathbf X_0\sim R_{0,n_0}\)\\[2pt]\(X_{0i}\in\{0,2\}\)} (trial0.north);
  \draw[flow,assignment] (sample1.south) --
    node[note,right=4pt] {\(\mathbf X_1\sim R_{1,n_1}(\cdot\mid\mathbf G_1,D)\)\\[2pt]\(X_{1i}\in\{1,2\}\)} (trial1.north);

  \node[info,minimum width=7.5cm,draw=target,fill=target!5,text=target] (release0) at (3.75,-8.66)
    {\textbf{Available target summaries}\\[3pt]
     \(\widehat\eta=(\widehat\eta_1,\ldots,\widehat\eta_{K_h})^\top\)\\[3pt]
     \(\widehat\zeta=(\widehat\eta^\top,\widehat\mu_0^{(0)},\widehat\mu_2^{(0)})^\top
       \overset{a}{\sim} N\!\left(\zeta,\Sigma_0/n_0\right)\)};
  \draw[flow,target] (trial0.south) -- node[note,right=4pt] {Summarize} (release0.north);
\end{tikzpicture}%
\endgroup%
}
\endgroup
\caption[Sampling, randomization, and data available to the analyst.]{Sampling and randomization scheme used in this paper. The final box in each branch shows the data available to the analyst. Bold entries mark observed potential outcomes. \emph{Note:} Information on the asymptotic covariance matrix \(\Sigma_0\) may be incomplete.}
\label{fig:trial_sampling}
\par{\small\raggedright\noindent\textbf{Alt text:} Two parallel trial diagrams show individual participant records available from the source trial and aggregate covariate and outcome summaries available from the target trial.\par}
\end{figure}
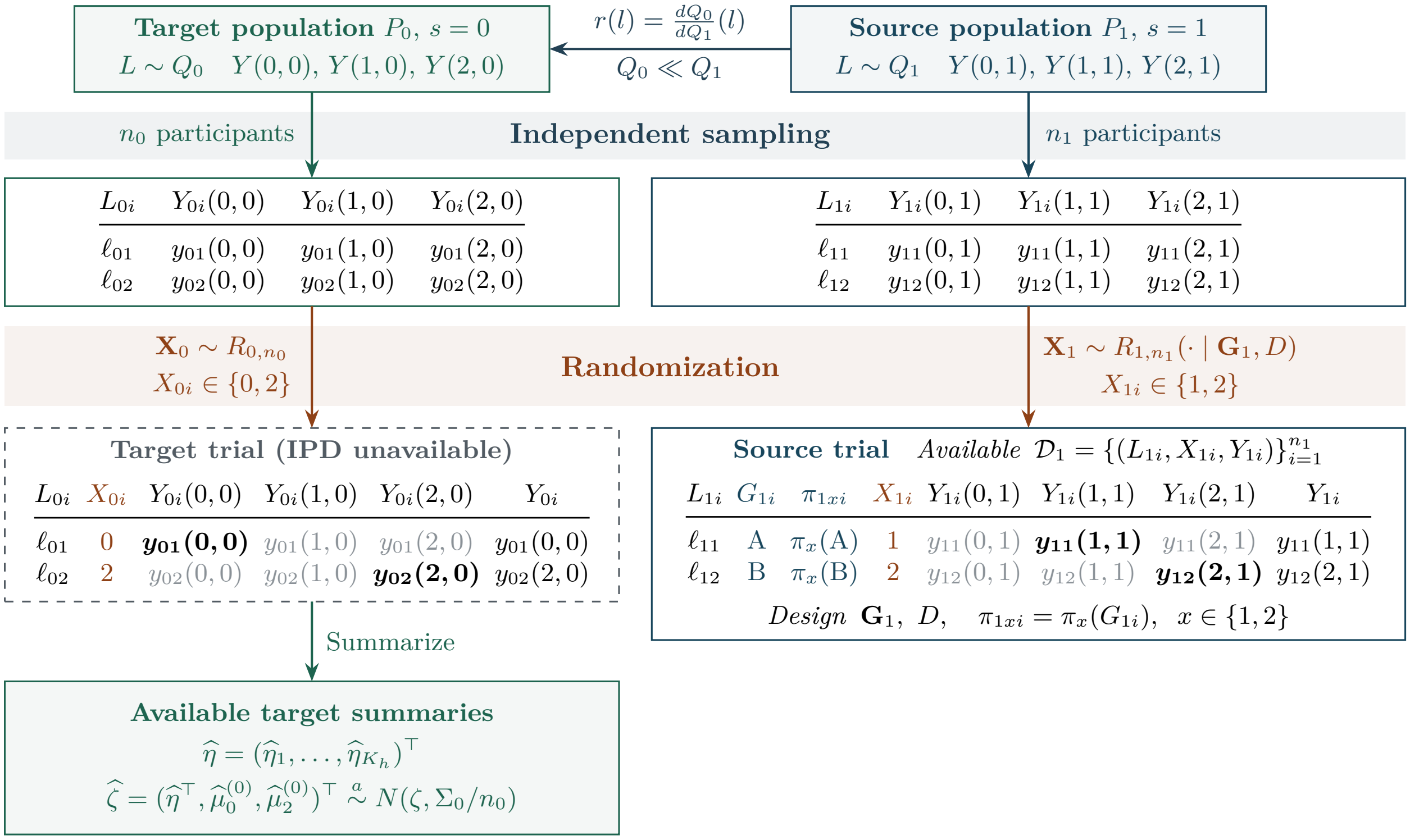

After sampling, treatments are assigned according to a trial-specific randomization law \(R_{s,n_s}\). The target trial assigns treatments in \(\mathcal X_0=\{0,2\}\), whereas the source trial assigns treatments in \(\mathcal X_1=\{1,2\}\), with treatment \(2\) as the common comparator. Write \(\mathbf X_s=(X_{s1},\ldots,X_{sn_s})\) and define \(\mathbf W_s\) and \(\mathbf L_s\) analogously. The target trial provides only the aggregate summaries described at the end of this section. Figure~\ref{fig:trial_sampling} illustrates sampling, randomization, and the data available from each trial.

In the source trial, a prespecified rule partitions \(\mathcal L\) into a fixed number of strata. Let \(G\) denote the stratum label and assume \(P_1(G=g)>0\) for every \(g\). We consider CAR algorithms that use \(L\) only through \(G\). Write \(\mathbf G_1=(G_{11},\ldots,G_{1n_1})\). We condition throughout on fixed design information \(D\), such as enrollment order, fixed pair identifiers, or allocation parameters. The known source randomization law satisfies \(R_{1,n_1}(\cdot\mid\mathbf W_1,D)=R_{1,n_1}(\cdot\mid\mathbf G_1,D)\). Thus, given \(\mathbf G_1\) and \(D\), assignments do not depend on potential outcomes or remaining baseline information. We write \(\mathbb E_R\) for expectation under this law.

For \(x\in\mathcal X_s\), define \(I_{sxi}=\1(X_{si}=x)\), \(n_{sx}=\sum_{i=1}^{n_s}I_{sxi}\), and let \(\pi_{sxi}\) denote the marginal assignment probability under the corresponding randomization law. In the source trial, these probabilities are known and satisfy \(\mathbb E_R\{I_{1xi}\mid\mathbf G_1,D\}=\pi_x(G_{1i})=\pi_{1xi}\), where \(\pi_1(g)+\pi_2(g)=1\) and \(\epsilon\leq\pi_x(g)\leq1-\epsilon\) for some \(\epsilon>0\), every stratum \(g\), and \(x\in\mathcal X_1\). Write \(n(g)=\sum_{i=1}^{n_1}\1(G_{1i}=g)\) and \(n_x(g)=\sum_{i=1}^{n_1}I_{1xi}\1(G_{1i}=g)\). We require
\begin{equation}
\max_{x,g}\frac{|n_x(g)-\pi_x(g)n(g)|}{\sqrt{n_1}}=O_p(1).
\label{eq:main_root_n_balance}
\end{equation}
These conditions adapt Assumption~1 of \citet{bannick2025general}, allowing stratum-specific assignment probabilities and explicit conditioning on design information. 

Under condition~\eqref{eq:main_root_n_balance}, the difference between each treatment count \(n_x(g)\) and its expectation under randomization, \(\pi_x(g)n(g)\), is \(O_p(\sqrt{n_1})\). Since each stratum has positive probability in the source population, \(n(g)\) grows proportionally to \(n_1\), making this discrepancy negligible relative to the stratum size. The condition thus allows random fluctuations in treatment allocation without requiring exact balance in finite samples. Web Appendix~\ref{app:revised:A} describes the randomization schemes and their balance properties and includes a worked example.

Let \(X\) and \(Y\) denote the assigned treatment and observed outcome, with trial observations \(O_{si}=(L_{si},X_{si},Y_{si})\) and \(X_{si}\in\mathcal X_s\). Sampling and randomization induce the law \(\mathbb P_{s,n_s}=P_s^{\otimes n_s}R_{s,n_s}\) of \((\mathbf W_s,\mathbf X_s)\). The trials are independent, with joint law \(\mathbb P_{0,n_0}\otimes\mathbb P_{1,n_1}\).

For \(x\in\mathcal X\), the target-population marginal mean is \(\mu_x:=\mathbb E_0\{Y(x,0)\}\). Our primary estimand is \(\theta:=g(\mu_1)-g(\mu_0)\), where \(g\) is continuously differentiable on neighborhoods of the relevant means, all of which lie in the interior of its domain. The methods also apply to the target mean \(g(\mu_1)\) and contrast \(g(\mu_1)-g(\mu_2)\).

We use the following identification conditions \citep{degtiar2023review}:
\begin{enumerate}
\item[(i)] \emph{Source-trial randomization.} \(\mathbf X_1\indep\{Y_{1i}(x,1):i=1,\ldots,n_1,\ x\in\mathcal X_1\}\mid\mathbf L_1\).
\item[(ii)] \emph{Source-trial treatment-assignment positivity.}
\(\pi_{1xi}>0\ \text{a.s.}\quad\forall\,(i,x)\in\{1,\ldots,n_1\}\times\mathcal X_1\).
\item[(iii)] \emph{Consistency.} For \(s\in\{0,1\}\) and \(x\in\mathcal X_s\), \(Y=Y(x,s)\) whenever \(X=x\) in trial \(s\).
\item[(iv)] \emph{Treatment-version irrelevance.}
\(x=1\) denotes the same intervention for \(s=0,1\).
\item[(v)] \emph{Covariate overlap.} \(Q_0\ll Q_1\).
\item[(vi)] \emph{Conditional mean transportability.} \(\mathbb E_0\{Y(1,0)\mid L\}=\mathbb E_1\{Y(1,1)\mid L\}\), \(Q_0\)-a.e.
\end{enumerate}
Conditions (i) and (ii) hold by design. For anchored identification \citep*{cheng2020statistical}, we replace (iv) and (vi) by the requirement that treatments \(1\) and \(2\) denote the same well-defined interventions across trial contexts and that \(\mathbb E_0\{Y(1,0)-Y(2,0)\mid L\}=\mathbb E_1\{Y(1,1)-Y(2,1)\mid L\}\), \(Q_0\)-a.e.

Under (v), let \(r(l):=dQ_0/dQ_1(l)\), so that \(\mathbb E_1\{r(L)f(L)\}=\mathbb E_0\{f(L)\}\) for every integrable \(f\). For \(x\in\mathcal X_1\), define \(\nu_x:=\mathbb E_1\{r(L)Y(x,1)\}\), and write \(\boldsymbol\nu:=(\nu_1,\nu_2)^\top\). Under (i)--(iii), these standardized source means have the observed-data representation
\begin{equation}
\label{eq:transported_arm_mean}
\nu_x=\mathbb E_{P_1^{\otimes n_1}}\left[\mathbb E_{R\mid\mathbf W_1,D}\left\{r(L_{1i})\frac{I_{1xi}Y_{1i}}{\pi_{1xi}}\right\}\right].
\end{equation}
Conditions (iv)--(vi) imply \(\nu_1=\mu_1\), so that \(\theta=g(\nu_1)-g(\mu_0)\). Under the anchored alternative, the standardized source contrast \(\delta_{12}:=\nu_1-\nu_2\) equals \(\mu_1-\mu_2\), even when the corresponding arm means differ. Hence, \(\mu_1=\mu_2+\delta_{12}\) and \(\theta=g(\mu_2+\delta_{12})-g(\mu_0)\). For affine \(g\), this expression coincides with the standard anchored comparison in the HTA literature \citep{phillippo2016nice}. Web Appendix~\ref{webapp:identification} proves both identification results.

The analyst observes source IPD \(\mathcal D_1:=\{O_{1i}:i=1,\ldots,n_1\}\), the marginal assignment probabilities, stratum labels, and any additional design information needed for inference. The target trial is available only through aggregate summaries. For fixed \(K_h\), let \(h:\mathcal L\to\mathbb R^{K_h}\) be a prespecified vector of covariate functions and define \(\eta:=\mathbb E_0\{h(L)\}\). The reported target summaries \(\widehat\zeta:=\left(\widehat\eta^\top,\widehat\mu_0^{(0)},\widehat\mu_2^{(0)}\right)^\top\) estimate the corresponding population quantities \(\zeta:=\left(\eta^\top,\mu_0,\mu_2\right)^\top\). Let \(n=n_0+n_1\) and assume \(n_s/n\to\kappa_s\in(0,1)\), \(s\in\{0,1\}\). We require, under \(\mathbb P_{0,n_0}\), \(\sqrt{n_0}(\widehat\zeta-\zeta)\rightsquigarrow N(0,\Sigma_0)\). The existence of this limit does not imply that all components of \(\Sigma_0\) are released or estimable from the available summaries.

\section{MAIC Estimation}
\label{sec:maic_estimation}

The identification result in \eqref{eq:transported_arm_mean} depends on the unknown density ratio \(r(l)\). Let \(H(l):=(1,h(l)^\top)^\top\in\mathbb R^{K_h+1}\). We assume (vii) \emph{correct specification of the exponential-tilting representation} and in particular, for some \(\beta_0\in\mathbb R^{K_h+1}\),
\begin{equation}
r(l)=r(l;\beta_0):=\exp\{\beta_0^\top H(l)\},
\qquad Q_1\text{-a.e.}
\label{eq:density_ratio_model}
\end{equation}
This specification is stronger than condition~(v). It restricts the form of the density ratio and, because \(r(l;\beta_0)>0\) \(Q_1\)-a.e., also implies \(Q_1\ll Q_0\). Since \(r=dQ_0/dQ_1\), we have \(\mathbb E_1\{r(L;\beta_0)H(L)\}=(1,\eta^\top)^\top\). Accordingly, following the literature on MAIC \citep{cheng2020statistical,signorovitch2010comparative}, we define \(\widehat\beta\) as a solution to
\begin{equation}
\frac{1}{n_1}\sum_{i=1}^{n_1}r(L_{1i};\beta)H(L_{1i})
=
\left(1,\widehat\eta^\top\right)^\top.
\label{eq:maic_calibration}
\end{equation}

The first equation normalizes the fitted weights \(\widehat r_i:=r(L_{1i};\widehat\beta)\), while the remaining equations balance the reported target covariate moments. With uniform base weights, whenever a finite solution exists, \(\widehat r_i/n_1\) coincide with the entropy-balancing solution under the same constraints \citep{hainmueller2012entropy,phillippo2020equivalence}. Web Appendix~\ref{app:calibration} gives conditions for existence, local uniqueness, and consistency of the calibration solution, considering different tilting and balance functions (and overidentified systems).

For \(x\in\{1,2\}\), the standard arm-normalized H\'ajek estimator (hereafter MAIC) is
\begin{equation}
\widehat\nu_x^{\mathrm{MAIC}}
:=
\frac{\sum_{i=1}^{n_1}I_{1xi}\widehat r_iY_{1i}/\pi_{1xi}}
{\sum_{i=1}^{n_1}I_{1xi}\widehat r_i/\pi_{1xi}}.
\label{eq:maic_hajek}
\end{equation}

Under Bernoulli randomization, a treatment arm may be empty in finite samples. When \(n_{1x}=0\), we assign \(\widehat\nu_x^{\mathrm{MAIC}}\) an arbitrary constant solely for asymptotic purposes. Under positivity and condition~\eqref{eq:main_root_n_balance}, the probability of this event tends to zero.

Write \(m_x(l):=\mathbb E_1\{Y(x,1)\mid L=l\}\), so that \(\nu_x=\mathbb E_0\{m_x(L)\}\). If assumption~(vii) is relaxed, exact calibration still yields consistency of \(\widehat\nu_x^{\mathrm{MAIC}}\) for \(\nu_x\) when \(m_x\in\operatorname{span}(H)\), and of \(\widehat\nu_1^{\mathrm{MAIC}}-\widehat\nu_2^{\mathrm{MAIC}}\) for \(\delta_{12}\) when \(m_1-m_2\in\operatorname{span}(H)\) \citep{cheng2020statistical,zhao2017entropy}. Web Appendix~\ref{app:robustness} gives the corresponding conditions and proofs.

\section{Control-Variate Augmentation}
\label{sec:control_variate_augmentation}

The known source treatment assignment probabilities can be used to construct control-variates that may improve precision. Let \(a_x:\mathcal L\to\mathbb R\) be a fixed function such that the moments below are finite. Since \(\mathbb E_{R\mid\mathbf W_1,D}\{I_{1xi}\}=\pi_{1xi}\),
\begin{equation}
\mathbb E_{R\mid\mathbf W_1,D}
\left[
r(L_{1i})a_x(L_{1i})
\left\{
\frac{I_{1xi}}{\pi_{1xi}}-1
\right\}
\right]
=0.
\label{eq:randomization_control_variate}
\end{equation}
Subtracting the mean-zero term in \eqref{eq:randomization_control_variate} from the contribution in \eqref{eq:transported_arm_mean} gives
\begin{equation}
U_{xi}(a_x)
:=
r(L_{1i})
\left[
\frac{I_{1xi}}{\pi_{1xi}}
\{Y_{1i}-a_x(L_{1i})\}
+a_x(L_{1i})
\right].
\label{eq:augmented_source_contribution}
\end{equation}
Let \(\overline U_x(a_x):=n_1^{-1}\sum_{i=1}^{n_1}U_{xi}(a_x)\) denote the average of these contributions, using the true density ratio \(r\) and a fixed augmentation \(a_x\). Lemma~\ref{lem:oracle_augmentation} decomposes its variance under source sampling and randomization and motivates the T-MAIC estimator introduced below.

\begin{lemma}[Oracle augmentation]
\label{lem:oracle_augmentation}
Under conditions~(i)--(iii) and~(v), let \(a_x\) be fixed and suppose that \(r(L)Y(x,1)\) and \(r(L)a_x(L)\) have finite second moments under \(P_1\). Then \(\mathbb E_{\mathbb P_{1,n_1}}\{\overline U_x(a_x)\}=\nu_x\), and
\begin{equation}
\operatorname{Var}_{\mathbb P_{1,n_1}}\{\overline U_x(a_x)\}
=
\operatorname{Var}_{\mathbb P_{1,n_1}}\{\overline U_x(m_x)\}
+
\mathbb E_{\mathbb P_{1,n_1}}
\left[
\{\overline U_x(a_x)-\overline U_x(m_x)\}^{2}
\right].
\label{eq:oracle_variance_gap}
\end{equation}
Consequently, \(\overline U_x(m_x)\) has minimum variance within the class of estimators defined above.
\end{lemma}

Taking \(a_x=0\) gives the unaugmented average \(\overline U_x(0)\). By~\eqref{eq:oracle_variance_gap}, replacing any admissible \(a_x\) with \(m_x\) cannot increase variance. Web Appendix~\ref{app:oracle_augmentation} gives the proof and equality conditions.

Lemma~\ref{lem:oracle_augmentation} motivates the choice \(a_x=m_x\) but does not account for estimation of the weights and augmentation or for H\'ajek normalization. We retain a general estimated augmentation \(\widehat a_x\) to determine whether \(m_x\) remains optimal at first order and when this optimum can be attained with estimated functions. For \(n_{1x}>0\), we use the calibrated weights \(\widehat r_i\) and the arm-specific normalization in~\eqref{eq:maic_hajek} to define the T-MAIC estimator as

\begin{equation}
\widehat\nu_x^{\mathrm H}
:=
\frac{
\sum_{i=1}^{n_1}
\widehat r_i I_{1xi}
\{Y_{1i}-\widehat a_x(L_{1i})\}/\pi_{1xi}
}{
\sum_{i=1}^{n_1}
\widehat r_i I_{1xi}/\pi_{1xi}
}
+
\frac{
\sum_{i=1}^{n_1}
\widehat r_i\widehat a_x(L_{1i})
}{
\sum_{i=1}^{n_1}\widehat r_i
}.
\label{eq:tmaic_hajek}
\end{equation}

To recover MAIC in~\eqref{eq:maic_hajek} when \(\widehat a_x=0\), we retain the arm-specific denominator and adopt the same convention for empty arms as in Section~\ref{sec:maic_estimation}. We could instead divide both terms by \(\sum_i\widehat r_i\), which is fixed at \(n_1\) by~\eqref{eq:maic_calibration}. 
If arm \(x\) is empty and \(\widehat a_x\) can still be evaluated (e.g., using an external model), the resulting Horvitz--Thompson-type estimator reduces to the weighted mean of the predictions over the full source sample.

In Web Appendix~\ref{app:pmaic}, we propose a second approach called Population-MAIC (P-MAIC), using a control-variate based on population membership. Its arm-normalized form coincides with T-MAIC when the augmentation is linear in the calibrated functions, \(\widehat a_x(l)=\widehat\gamma_x^\top H(l)\), and both methods use the same calibrated weights and coefficient estimates. In this case, calibration implies that the weighted mean in the second term of~\eqref{eq:tmaic_hajek} equals \(\widehat\gamma_x^\top(1,\widehat\eta^\top)^\top\). Web Appendix~\ref{app:pmaic} also describes a strategy for estimating \(\gamma_x\) under additional assumptions.

\section{Estimation and Inference}
\label{sec:estimation_inference}

\subsection{First-Order Expansion and Asymptotic Normality}
\label{sec:first_order_theory}

In this subsection, we derive a first-order expansion of T-MAIC with estimated, possibly misspecified augmentation functions, and establish asymptotic normality under an additional condition on treatment imbalances. These results clarify the role of randomization and lay the groundwork for studying the efficiency gains attainable with consistently estimated outcome regressions and the benefits of randomization universality under misspecification.

Let \(a_x\) denote the deterministic limit of \(\widehat a_x\) and write \(\boldsymbol a=(a_1,a_2)^\top\). Define \(J=\mathbb E_1(rHH^\top)\), \(b_x(a_x)=\mathbb E_1[r\{Y(x,1)-a_x(L)\}]\), \(B_x=\mathbb E_1\{rY(x,1)H^\top\}J^{-1}\), and \(B=(B_1^\top,B_2^\top)^\top\). Let \(\widehat{\boldsymbol\nu}^{\mathrm H}(\boldsymbol a)\) denote the vector of estimates in \eqref{eq:tmaic_hajek} with \(\widehat a_x\) replaced by \(a_x\).

\begin{lemma}[First-order expansion]
\label{lem:tmaic_first_order_expansion}
\label{thm:tmaic_first_order_expansion}
Under the assumptions stated above, the calibration and moment conditions of Web Appendix~\ref{app:expansion}, and the augmentation replacement conditions of Web Appendix~\ref{app:replacement}, 
\begin{equation}
\widehat{\boldsymbol\nu}^{\mathrm H}-\widehat{\boldsymbol\nu}^{\mathrm H}(\boldsymbol a)=o_p(n_1^{-1/2}),   
\label{eq:augmentation_replacement}
\end{equation}
and
\begin{equation}
\widehat{\boldsymbol\nu}^{\mathrm H}-\boldsymbol\nu
=\frac1{n_1}\sum_i\boldsymbol\varphi^{\mathrm H}(O_{1i};\boldsymbol a)
+B\begin{pmatrix}0\\\widehat\eta-\eta\end{pmatrix}
+o_p(n_1^{-1/2}),
\label{eq:augmentation_joint_expansion}
\end{equation}
where \(\boldsymbol\varphi^{\mathrm H}=(\varphi_1^{\mathrm H},\varphi_2^{\mathrm H})^\top\) and
\begin{equation}
\varphi_x^{\mathrm H}(O;a_x)
=r(L)\left[\frac{\1(X=x)}{\pi_x(G)}\{Y-a_x(L)-b_x(a_x)\}+a_x(L)+b_x(a_x)-B_xH(L)\right].
\label{eq:generic_influence_row}
\end{equation}
\end{lemma}

By~\eqref{eq:augmentation_replacement}, replacing \(\widehat a_x\) by its limit \(a_x\) has no first-order effect, even if \(a_x\neq m_x\). In~\eqref{eq:augmentation_joint_expansion}, only the source term depends on \(a_x\). The matrix \(B\) captures how sampling variation in the source covariates and in \(\widehat\eta\) propagates to T-MAIC through the calibration weights.

The source term also depends on the normalization in~\eqref{eq:tmaic_hajek}. Replacing the H\'ajek arm denominator by \(n_1\) removes the centering term \(b_x(a_x)\) from~\eqref{eq:generic_influence_row}. The two estimators are first-order equivalent if \(b_x(a_x)=0\), as when \(a_x=m_x\), but may differ otherwise.

Web Appendices~\ref{app:expansion}--\ref{app:cross_fitting} derive the expansion and give sufficient conditions for~\eqref{eq:augmentation_replacement} under smooth parametric fitting, fitting in suitable weighted Donsker classes, and cross-fitting. When we assign participants to folds uniformly at random, the \(O_p(\sqrt{n_1})\) imbalance bound in~\eqref{eq:main_root_n_balance} still holds within each stratum and fold. Web Appendix~\ref{app:cross_fitting} gives additional conditions to control weighted prediction errors and the effect of estimating the calibration weights.

Condition~\eqref{eq:main_root_n_balance} controls the order of the imbalances but leaves their joint limiting law unspecified. For a general augmentation, Corollary~\ref{cor:tmaic_imbalance_clt} establishes asymptotic normality when the imbalances for treatment~\(1\) across strata satisfy a conditional central limit theorem.

\begin{corollary}[Asymptotic normality]
\label{cor:tmaic_imbalance_clt}
Let \(\boldsymbol\Delta_{n_1}=n_1^{-1/2}\{n_1(g)-\pi_1(g)n(g)\}_{g}\). Assume 
\begin{equation}
(\mathsf B_\pi)\qquad
\mathcal L_R\!\left(
\boldsymbol\Delta_{n_1}\mid\mathbf G_1,D
\right)
\rightsquigarrow_p N(0,\Sigma_\Delta),
\label{eq:imbalance_clt}
\end{equation}
where \(\Sigma_\Delta\) may be singular. Let \(B_h\) collect the columns of \(B\) corresponding to \(\eta\), and let \(\Sigma_{\eta\eta}\) denote the associated block of \(\Sigma_0\). Under the conditions of Lemma~\ref{lem:tmaic_first_order_expansion} and \((\mathsf B_\pi)\),
\[
\sqrt{n_1}(\widehat{\boldsymbol\nu}^{\mathrm H}-\boldsymbol\nu)
\rightsquigarrow
N\!\left\{
0,\,
 \Omega_{\mathsf B}^{\mathrm H}(\boldsymbol a)
+\frac{\kappa_1}{\kappa_0}
B_h\Sigma_{\eta\eta}B_h^\top
\right\},
\]
where the source covariance \(\Omega_{\mathsf B}^{\mathrm H}(\boldsymbol a)\) is given in~\eqref{eq:generic_source_covariance}. See Web Appendix~\ref{webapp:universal_applicability} for the proof.
\end{corollary}

Condition~\((\mathsf B_\pi)\) extends the imbalance condition of \citet{bannick2025general} by allowing stratum-specific assignment probabilities and correlated imbalances across strata. It holds under Bernoulli and stratified permuted-block randomization, with \(\Sigma_\Delta=0\) in the latter case \citep{bannick2025general}. Rerandomization with equal arm sizes and a fixed positive Mahalanobis acceptance threshold based on stratum indicators satisfies~\eqref{eq:main_root_n_balance} but yields a truncated Gaussian limit for \(\boldsymbol\Delta_{n_1}\), violating \((\mathsf B_\pi)\) \citep*{li2018asymptotic}. Even under \((\mathsf B_\pi)\), variance estimation must generally account for the source randomization design.

To overcome these limitations, Proposition \ref{prop:tmaic_universality} below proposes an alternative strategy for establishing the asymptotic normality of $\sqrt{n_1}(\widehat{\boldsymbol\nu}^{\mathrm H}-\boldsymbol\nu)$ without relying on condition $(\mathsf B_\pi)$. The key idea is to choose the augmentation function $a_x$ so that the first-order contribution of the treatment imbalance vector $\bm\Delta_{n_1}$ vanishes. This eliminates the need for $(\mathsf B_\pi)$ and enables the construction of a common source variance estimator across CAR designs sharing the same assignment probabilities $\pi_x(G)$. We refer to this property as \textit{randomization universality}.

\begin{proposition}[Randomization universality]
\label{prop:tmaic_universality}
Assume that the selected $a_x$ satisfies
\begin{equation}
(U_T^{\mathrm H})\qquad
\mathbb E_1\!\left[r\{Y(x,1)-a_x(L)-b_x(a_x)\}\mid G\right]=0,
\qquad x=1,2.
\label{eq:transported_universality}
\end{equation}
Under the conditions of Lemma~\ref{lem:tmaic_first_order_expansion} and \eqref{eq:transported_universality},
\[
\frac1{\sqrt{n_1}}\sum_i\boldsymbol\varphi^{\mathrm H}(O_{1i};\boldsymbol a)
\rightsquigarrow N\{0,\Omega_U^{\mathrm H}(\boldsymbol a)\},
\qquad
\Omega_U^{\mathrm H}(\boldsymbol a)
=\operatorname{Var}\{\boldsymbol\varphi^{\mathrm H}(O;\boldsymbol a)\},
\]
where the variance is taken under the marginal observed source law. As a consequence, the normal limit in Corollary~\ref{cor:tmaic_imbalance_clt} holds with \(\Omega_U^{\mathrm H}(\boldsymbol a)\) in place of \(\Omega_{\mathsf B}^{\mathrm H}(\boldsymbol a)\), without imposing \((\mathsf B_\pi)\). 
\end{proposition}

A natural choice is \(a_x=m_x\), for which \(b_x(m_x)=0\) and~\eqref{eq:transported_universality} holds. Even with misspecified initial outcome regressions, we can still achieve randomization universality by adapting the joint-calibration approach of \citet{bannick2025general}. Write \(\boldsymbol a^{(0)}\) and \(\boldsymbol a^{\mathrm{cal}}\) for the limits of the initial and calibrated augmentation pairs, respectively.

\begin{proposition}[Calibrated augmentation]
\label{prop:tmaic_calibrated_augmentation}
Suppose that the initial and calibrated augmentations satisfy the conditions of Lemma~\ref{lem:tmaic_first_order_expansion}, together with the calibration regularity conditions given in Web Appendix~\ref{app:calibrated_augmentation}. Then \(\boldsymbol a^{\mathrm{cal}}\) satisfies \eqref{eq:transported_universality}. If, in addition, \((\mathsf B_\pi)\) holds,
$\Omega_U^{\mathrm H}(\boldsymbol a^{\mathrm{cal}})
\preceq \Omega_{\mathsf B}^{\mathrm H}(\boldsymbol 0)$ and $
\Omega_U^{\mathrm H}(\boldsymbol a^{\mathrm{cal}})
\preceq \Omega_{\mathsf B}^{\mathrm H}(\boldsymbol a^{(0)})$, where \(\preceq\) denotes positive semidefinite ordering.
\end{proposition}

Thus, under the stated conditions, calibration produces a universal estimator without increasing the asymptotic variance of any fixed linear contrast relative to MAIC or the initial T-MAIC estimator, even when the outcome regressions are misspecified. This does not imply double robustness for transport. Under density-ratio misspecification, moment balance still ensures consistency for \(\nu_x\) if \(m_x\in\operatorname{span}(H)\) and for \(\delta_{12}\) if \(m_1-m_2\in\operatorname{span}(H)\) (Section~\ref{sec:maic_estimation}). The construction, fitting conditions, and proofs are provided in Web Appendix~\ref{app:calibrated_augmentation}.

\subsection{Source Efficiency Attainment by T-MAIC}
\label{sec:source_efficiency}

We derive the source efficient influence function and the covariance bound, then decompose the asymptotic covariance to clarify the roles of augmentation and randomization.

The central limit theorem assumed for the target summaries does not specify their behavior under local perturbations. We therefore assess source efficiency with \(\zeta\) (and the known randomization law) held fixed. We perturb the source covariate and conditional outcome distributions, recalibrating \(r\) to preserve \(\eta\) while allowing the induced target covariate distribution to vary. We assume that compatibility with \(\zeta\) imposes no additional first-order restrictions on these perturbations. This holds under unanchored identification and under anchored identification with unrestricted outcomes. For anchored identification with outcomes on \([\ell,u]\), allowing mass at the endpoints, a sufficient condition is
\begin{equation}
\ell+\mathbb E_1\!\left[r(m_2-m_1)_+\right]
<\mu_2<
u-\mathbb E_1\!\left[r(m_1-m_2)_+\right],
\label{eq:anchored_compatibility}
\end{equation}
where \(z_+=\max(z,0)\). These inequalities place the fixed comparator mean strictly inside the range compatible with the source conditional contrast. For outcomes bounded on only one side, the corresponding strict inequality suffices. Web Appendix~\ref{app:source_efficiency} characterizes the source tangent space and treats boundary cases. The next theorem identifies the source efficient influence function and gives conditions for T-MAIC to attain the covariance bound.

\begin{theorem}[Source efficient influence function and attainment]
\label{thm:source_eif}
\label{lem:source_eif}
Under the full source tangent-space condition discussed above and the calibration, moment, and local regularity conditions of Web Appendix~\ref{app:source_efficiency}, the efficient influence function of \(\nu_x\), with \(\zeta\) fixed, is
\begin{equation}
\phi_x(O)
=r(L)\left[
\frac{\1(X=x)}{\pi_x(G)}\{Y-m_x(L)\}
+m_x(L)-B_xH(L)
\right],
\qquad x=1,2.
\label{eq:source_eif}
\end{equation}
Writing \(\boldsymbol\phi=(\phi_1,\phi_2)^\top\), the covariance bound for regular estimation of \(\boldsymbol\nu\) on the \(\sqrt{n_1}\) scale is
$\Omega_{\mathrm{src}}
=\operatorname{Var}\{\boldsymbol\phi(O)\}$,
with the variance taken under the marginal observed source law. If the estimation conditions of Lemma~\ref{lem:tmaic_first_order_expansion} hold with \(a_x=m_x\) and \(\widehat\zeta=\zeta\), \(\varphi_x^{\mathrm H}(O;m_x)=\phi_x(O)\). Thus, T-MAIC is regular in the stated source experiment and attains \(\Omega_{\mathrm{src}}\).
\end{theorem}

The source efficiency bound provides a benchmark for quantifying the additional variance associated with a generic augmentation and identifying which part depends on the randomization design. To obtain this decomposition, define
\[
\boldsymbol v(L)
=r(L)
\begin{pmatrix}
\{m_1(L)-a_1(L)-b_1(a_1)\}/\pi_1(G)\\
-\{m_2(L)-a_2(L)-b_2(a_2)\}/\pi_2(G)
\end{pmatrix},
\]
so that \(\boldsymbol\varphi^{\mathrm H}(O;\boldsymbol a)=\boldsymbol\phi(O)+\{\1(X=1)-\pi_1(G)\}\boldsymbol v(L)\). Let \(\Lambda_{\mathrm H}(\boldsymbol a)_{\cdot g}=\mathbb E_1\{\boldsymbol v(L)\mid G=g\}\). Under \((\mathsf B_\pi)\), the source covariance in Corollary~\ref{cor:tmaic_imbalance_clt} can then be written as
\begin{equation}
\Omega_{\mathsf B}^{\mathrm H}(\boldsymbol a)
=\Omega_{\mathrm{src}}
+\mathbb E_1\!\left[
\pi_1(G)\pi_2(G)\operatorname{Var}_1\{\boldsymbol v(L)\mid G\}
\right]
+\Lambda_{\mathrm H}(\boldsymbol a)\Sigma_\Delta
 \Lambda_{\mathrm H}(\boldsymbol a)^\top.
\label{eq:generic_source_covariance}
\end{equation}
Universality implies \(\mathbb E_1\{\boldsymbol v(L)\mid G\}=0\), eliminating the imbalance term
\(\Lambda_{\mathrm H}(\boldsymbol a)\Sigma_\Delta\Lambda_{\mathrm H}(\boldsymbol a)^\top\).
The within-stratum term
\(\mathbb E_1[\pi_1(G)\pi_2(G)\operatorname{Var}_1\{\boldsymbol v(L)\mid G\}]\)
may still be nonzero.

For fixed assignment probabilities, Bernoulli randomization gives \(\Sigma_\Delta=D_\pi\), where \(D_\pi=\operatorname{diag}_g\{P_1(G=g)\pi_1(g)\pi_2(g)\}\). With stratified permuted blocks, \(\Sigma_\Delta=0\), eliminating the last term in~\eqref{eq:generic_source_covariance}, although within-stratum excess variance may remain. For both MAIC (\(\boldsymbol a=\boldsymbol 0\)) and T-MAIC, using the Bernoulli formula under another design adds \(\Lambda_{\mathrm H}(\boldsymbol a)(D_\pi-\Sigma_\Delta)\Lambda_{\mathrm H}(\boldsymbol a)^\top\) to the true asymptotic source covariance. The formula is conservative when \(\Sigma_\Delta\preceq D_\pi\) and exact for universal augmentations, but its error has no fixed sign under general CAR.

Web Appendix~\ref{app:competitors} shows when, under Bernoulli randomization, two-stage MAIC \citep{remiro2022two} and Chen's entropy balancing \citep{chen2023entropy} are first-order equivalent to T-MAIC with \(a_x=m_x\), attaining the source efficiency bound for the corresponding estimand.

\begin{remark}[Targeted maximum likelihood estimation]
With \(\zeta\) fixed, the efficient influence function in~\eqref{eq:source_eif} provides a basis for targeted maximum likelihood estimation (TMLE) \citep{vanderlaan2006targeted}. Here, \(B_xH(L)\) is the \(r\)-weighted linear projection of \(m_x(L)\) onto \(\operatorname{span}(H)\). Since \(H\) includes an intercept, the corresponding empirical projection yields residuals with \(\widehat r\)-weighted mean zero for any fitted regression. It therefore suffices to center the first term in~\eqref{eq:source_eif}. We update the initial regressions \(\widehat m_x^{(0)}\) separately for each arm, obtaining the targeting equation and corresponding plug-in estimator
\[
\sum_i\frac{\widehat r_i I_{1xi}}{\pi_{1xi}}
\{Y_{1i}-\widehat m_x^*(L_{1i})\}=0,
\qquad
\widehat\nu_x^*:=\frac1{n_1}\sum_i\widehat r_i
\widehat m_x^*(L_{1i}).
\]

Under the additive fluctuation \(\widehat m_x^*=\widehat m_x^{(0)}+\widehat\epsilon_x\), the estimated shift \(\widehat\epsilon_x\) is precisely the residual correction in~\eqref{eq:tmaic_hajek}. Thus, \(\widehat\nu_x^*\) coincides exactly with T-MAIC using \(\widehat a_x=\widehat m_x^{(0)}\). For outcomes rescaled to \([0,1]\), a logit-scale intercept update preserves the bounds.

In either case, \(\widehat\nu_x^*\) equals T-MAIC evaluated at the updated regression. Consequently, asymptotic normality and source efficiency follow from Proposition~\ref{prop:tmaic_universality} and Theorem~\ref{thm:source_eif}, respectively, under their conditions applied to the updated regressions with \(a_x=m_x\). Under anchored identification, the strict inequalities in~\eqref{eq:anchored_compatibility} ensure compatibility with \(\mu_2\) with probability tending to one if the bounds are consistently estimated.
\end{remark}

\subsection{Target-Summary Uncertainty and Inference}
\label{sec:target_summary_inference}

Our estimand concerns the target population \(P_0\), from which the target trial participants are sampled, rather than the particular individuals enrolled in that trial. In this subsection, we use the delta method to account for source and target-summary uncertainty and describe approaches for inference when some of the required covariance information is unavailable.

For either identification strategy, write \(\theta=\mathcal T(\boldsymbol\nu,\zeta)\), with plug-in estimator \(\widehat\theta^{\mathrm H}=\mathcal T(\widehat{\boldsymbol\nu}^{\mathrm H},\widehat\zeta)\). Define \(d=\nabla_{\boldsymbol\nu}\mathcal T\) and \(q=\nabla_\zeta\mathcal T+(d^\top B_h,0,0)^\top\), where the additional term accounts for the dependence of the calibration weights on the target covariate summaries. The delta method and independence of the trials give the plug-in variance estimate
\begin{equation}
\widehat{\mathrm{se}}^{\,2}
=
\frac{\widehat d^\top\widehat\Omega\,\widehat d}{n_1}
+
\frac{\widehat q^\top\widehat\Sigma_0\,\widehat q}{n_0},
\label{eq:treatment_effect_inference}
\end{equation}
where \(\widehat\Omega\) estimates \(\Omega_U^{\mathrm H}(\boldsymbol a)\) for universal augmentations, or the design-dependent covariance \(\Omega_{\mathsf B}^{\mathrm H}(\boldsymbol a)\) under \((\mathsf B_\pi)\) for generic augmentations. Under the normality results, the variance-estimation conditions in Web Appendix~\ref{app:inference}, and a positive limiting variance, an asymptotic \((1-\alpha)\) confidence interval is \(\widehat\theta^{\mathrm H}\pm z_{1-\alpha/2}\widehat{\mathrm{se}}\). Web Appendix~\ref{app:inference} describes source covariance estimation, including the randomization correction for nonuniversal augmentations.

Only the target variances and covariances entering \(q^\top\Sigma_0q\) are required. If \(\widehat\eta\) is the empirical mean of \(h(L)\) in an iid target sample, \(\Sigma_{\eta\eta}\) can be estimated from reweighted source covariates under the correctly specified density-ratio model. The variance of \(\widehat\mu_0\) and its covariance with \(\widehat\eta\) require separate information or assumptions. Under anchored identification, the same holds for the variance of \(\widehat\mu_2\) and its covariances with \(\widehat\eta\) and \(\widehat\mu_0\).

When this information is incomplete, we propose two approximations and a Cauchy--Schwarz (CS) bound \citep{cheng2020statistical}. Full omission (FO) drops all variance and covariance terms due to estimation of the calibration parameters. Partial omission (PO) retains those due to source sampling but drops those due to estimation of the target covariate moments. Both retain the direct variance contribution of the target outcome means. Neither is necessarily conservative, as the net omitted contribution can have either sign. CS bounds unavailable covariances using consistently estimable component variances or valid upper bounds. Under the conditions in Web Appendix~\ref{app:target_covariance_bounds}, this yields a conservative variance bound and confidence intervals with asymptotic coverage of at least \(1-\alpha\).

Note that when target summaries are estimated imprecisely, their contribution \(q^\top\Sigma_0q/n_0\) may dominate the total variance. Since augmentation leaves this term unchanged at first order, even substantial gains may yield only modest improvements in overall precision.

\section{Simulations}
\label{s:simulations}

We conducted four simulation studies to assess the finite-sample implications of our asymptotic results. Study~1 compares the efficiency of T-MAIC, two-stage MAIC \citep{remiro2022two}, and the entropy-balancing estimator of \citet{chen2023entropy} across allocation ratios under Bernoulli randomization. Study~2 evaluates how estimating the augmentation affects inference for continuous outcomes under complete and incomplete target covariance information. Study~3 extends Study~2 to binary outcomes and nonlinear effect scales. Study~4 examines randomization universality (Proposition~\ref{prop:tmaic_universality}) across six source randomization designs. We focus here on Studies~1 and~2, with Studies~3 and~4 reported in Web Appendix~\ref{app:additional_simulations}.

In all four studies, \(Q_1=N_5(0,\Sigma)\) and \(Q_0=N_5\{(\tau,-\tau,0,0,0)^\top,\Sigma\}\), with \(\tau=.40\), unit variances, \(\Sigma_{12}=.25\), \(\Sigma_{34}=\Sigma_{45}=.30\), \(\Sigma_{35}=.09\), and all remaining covariances equal to zero. Since \(r(L)=\exp\{4\tau(L_1-L_2-\tau)/3\}\), calibration on \(h(L)=(L_1,L_2)^\top\) is correctly specified. The shift yields moderate overlap, with an absolute standardized mean difference (SMD) of \(.40\) for \(L_1\) and \(L_2\). The MAIC effective sample size relative to \(n_1\) converges to \(1/\mathbb E_1\{r(L)^2\}=\exp(-8\tau^2/3)\approx.65\).

To separate prognostic variation from effect modification, we define \(\xi_+=(L_1+L_2)/\sqrt{5/2}\), \(\xi_{\Delta,\tau}=(L_1-L_2-2\tau)/\sqrt{3/2}\), \(Z=(.60L_3+.40L_4)/\sqrt{.664}\), and \(L_5^\perp=(L_5-\rho Z)/\sqrt{1-\rho^2}\), where \(\rho=.174/\sqrt{.664}\). Under \(Q_0\), these four variables are independent standard normals, as are the prognostic score \(\chi(L)=\sqrt{.20}\xi_++\sqrt{.40}(Z+L_5^\perp)\) and the effect modifier \(\psi(L)=\xi_{\Delta,\tau}\). Under \(Q_1\), the two scores remain independent and only \(\psi\) changes location, with mean \(-2\tau/\sqrt{3/2}\). In Study~4, \(Z\) links prognosis to the randomization strata, while \(L_5^\perp\) retains prognostic variation independent of stratification.

Study~4, the linear scenario of Study~1, and the baseline scenario of Study~2 use \(m_x(L)=\mu_x+.90\chi(L)+.40c_x\psi(L)\), with \(c_1=1\), \(c_0=c_2=-1\), and \((\mu_0,\mu_1,\mu_2)=\sqrt{1.97}(.20,.50,0)\). We generate \(Y_{si}(x,s)=m_x(L_{si})+\varepsilon_{six}\), where \((\varepsilon_{si0},\varepsilon_{si1},\varepsilon_{si2})^\top\mid L_{si}\overset{\mathrm{iid}}{\sim}N_3\{0,.5I_3+.5\boldsymbol 1\boldsymbol 1^\top\}\). To introduce interactions in Study~1, we replace \(L_5^\perp\) in \(\chi\) by \(\xi_+L_5^\perp\) and \(\psi\) in \(m_x\) by \(\xi_{\Delta,\tau}(\sqrt{.60}+\sqrt{.40}Z)\). The resulting scores \(\chi_{\rm int}\) and \(\psi_{\rm int}\) remain centered and uncorrelated with unit variance under \(Q_0\), preserving the target outcome means and variances.

We use \(5000\) replications per scenario with \(n_0=n_1\), giving a Monte Carlo standard error of \(.0031\) at \(95\%\) coverage. Studies~1--3 use Bernoulli randomization in the source trial. When simulating target outcomes, we use independent \(1{:}1\) Bernoulli randomization. All estimators use H\'ajek-type normalization, and outcome-oracle T-MAIC sets \(\widehat a_x=m_x\).

\subsection{Study 1: Allocation imbalance and competing estimators}
\label{sec:sim_study2}

We set \(n_0=n_1\in\{200,1600\}\) to assess finite-sample performance and its agreement with the asymptotic results as sample size increased. We used Bernoulli randomization in the source trial with allocation ratios \(\pi_1:\pi_2\in\{4{:}1,3{:}1,2{:}1,1{:}1,1{:}2,1{:}3,1{:}4\}\). Within each replication, we held both trial samples fixed and varied only the source treatment allocation. We compared MAIC, outcome-oracle T-MAIC, cross-fitted random-forest T-MAIC, the entropy-balancing estimator of \citet{chen2023entropy}, and two-stage MAIC \citep{remiro2022two}. Both specifications of Chen's estimator used \(H(L)=(1,L_1,L_2)^\top\) to match the target sample means of \(L_1\) and \(L_2\) in each source arm. The oracle specification also equated the weighted arm means of \(Z+L_5^\perp\) in the linear scenario and of \(Z+\xi_+L_5^\perp\) and \(\xi_{\Delta,\tau}Z\) under interactions. Together with \(H(L)\), these functions span the conditional outcome means. The naive specification instead balanced \(L_3,L_4,L_5\) between arms. We evaluated it only under interactions because these covariates span \(Z+L_5^\perp\) but not the interaction terms. For two-stage MAIC, we fitted a logistic treatment model to the full source sample and divided each MAIC weight by the fitted probability of the assigned treatment. In addition to an intercept, we used \(r(L)\{m_x(L)-\nu_x\}\), \(x=1,2\), in the oracle model and \(L_1,\ldots,L_5\) in the naive model. Here, oracle refers to the choice of regressors, whose coefficients were estimated from the source sample. Both models contain the true constant treatment probability, and their comparison assesses how the choice of regressors affects variance reduction. Oracle two-stage MAIC is first-order equivalent to outcome-oracle T-MAIC for \(\nu_1\), \(\nu_2\), and \(\delta_{12}\) at every allocation (Web Appendix~\ref{app:competitors}). For oracle-basis Chen, equivalence holds for all three at \(1{:}1\). Under unequal allocation, it holds only for \(\delta_{12}\) in the linear scenario.
For each estimand \(\upsilon\), we quantified the fraction of the variance reduction from MAIC (\(M\)) to outcome-oracle T-MAIC (\(O\)) recovered by method \(E\) as \((\widehat V_M-\widehat V_E)/(\widehat V_M-\widehat V_O)\), where \(\widehat V_j=\widehat{\Var}_{\mathrm{MC}}(\widehat\upsilon_j)\). For each \(E\), we computed all three variances using the same \(4998\)--\(5000\) replications in which all three methods yielded valid estimates of \(\nu_1\), \(\nu_2\), and \(\delta_{12}\).

\begin{figure}[!htbp]
\centering
\begin{tikzpicture}[x=.90\linewidth,y=-.90\linewidth,inner sep=0pt,outer sep=0pt]
  \begin{scope}
    \clip (.098,.051) rectangle (1,.305)
          (.098,.353) rectangle (1,.607)
          (.098,.655) rectangle (1,.909)
          (.098,.957) rectangle (1,1.35);
    \node[anchor=north west] (plotdata) at (0,0)
      {\includegraphics[width=0.90\linewidth]{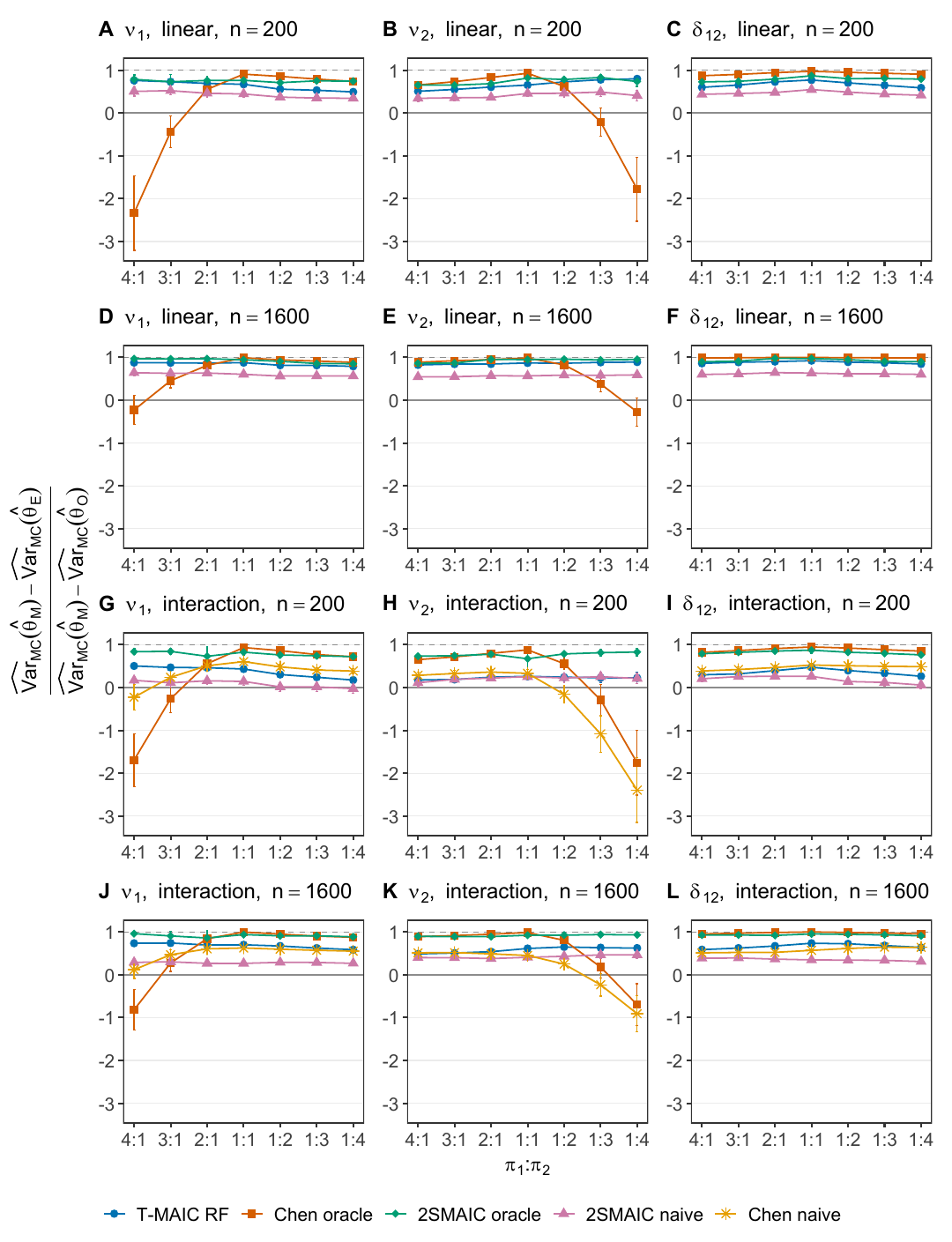}};
  \end{scope}
  \pgfresetboundingbox
  \path[use as bounding box] (plotdata.north west) rectangle (plotdata.south east);
  \foreach \ypos/\scenario/\ntrial/\leftid/\midid/\rightid in {
    .037/linear/200/A/B/C, .339/linear/1600/D/E/F,
    .641/interaction/200/G/H/I, .943/interaction/1600/J/K/L}{
    \foreach \xpos/\panelid/\estimand in {
      .103/\leftid/{\nu_1}, .402/\midid/{\nu_2}, .700/\rightid/{\delta_{12}}}{
      \node[anchor=base west,font=\fontfamily{phv}\fontsize{9}{10}\selectfont]
        at (\xpos,\ypos) {\textbf{\panelid}\enspace$\estimand$, \scenario, $n_s=\ntrial$};
    }
  }
  \newcommand{\mcvariance}[1]{\widehat{\Var}_{\mathrm{MC}}(\widehat\upsilon_{#1})}
  \node[rotate=90,font=\fontsize{9}{10}\selectfont] at (.052,.621)
    {$\displaystyle\frac{\mcvariance{M}-\mcvariance{E}}{\mcvariance{M}-\mcvariance{O}}$};
\end{tikzpicture}
\caption[Study~1: recovery of the oracle variance gain across source allocations.]
{Study~1: recovery of the MAIC-to-oracle variance gain across different (source) Bernoulli allocations. Here \(\widehat\upsilon_M\), \(\widehat\upsilon_E\), and \(\widehat\upsilon_O\) denote MAIC, the evaluated method, and oracle T-MAIC, respectively, for the estimand indicated in each panel. Values of \(0\) and \(1\) correspond to MAIC and outcome-oracle T-MAIC, respectively. Negative values indicate variance exceeding that of MAIC. Vertical bars are pointwise \(95\%\) Monte Carlo intervals. Chen naive is not applicable in the linear scenario.}
\label{fig:sim2_recovery}
\par{\small\raggedright\noindent\textbf{Alt text:} In 12 panels, random-forest T-MAIC generally recovers more oracle gain than naive two-stage MAIC.\par}
\end{figure}
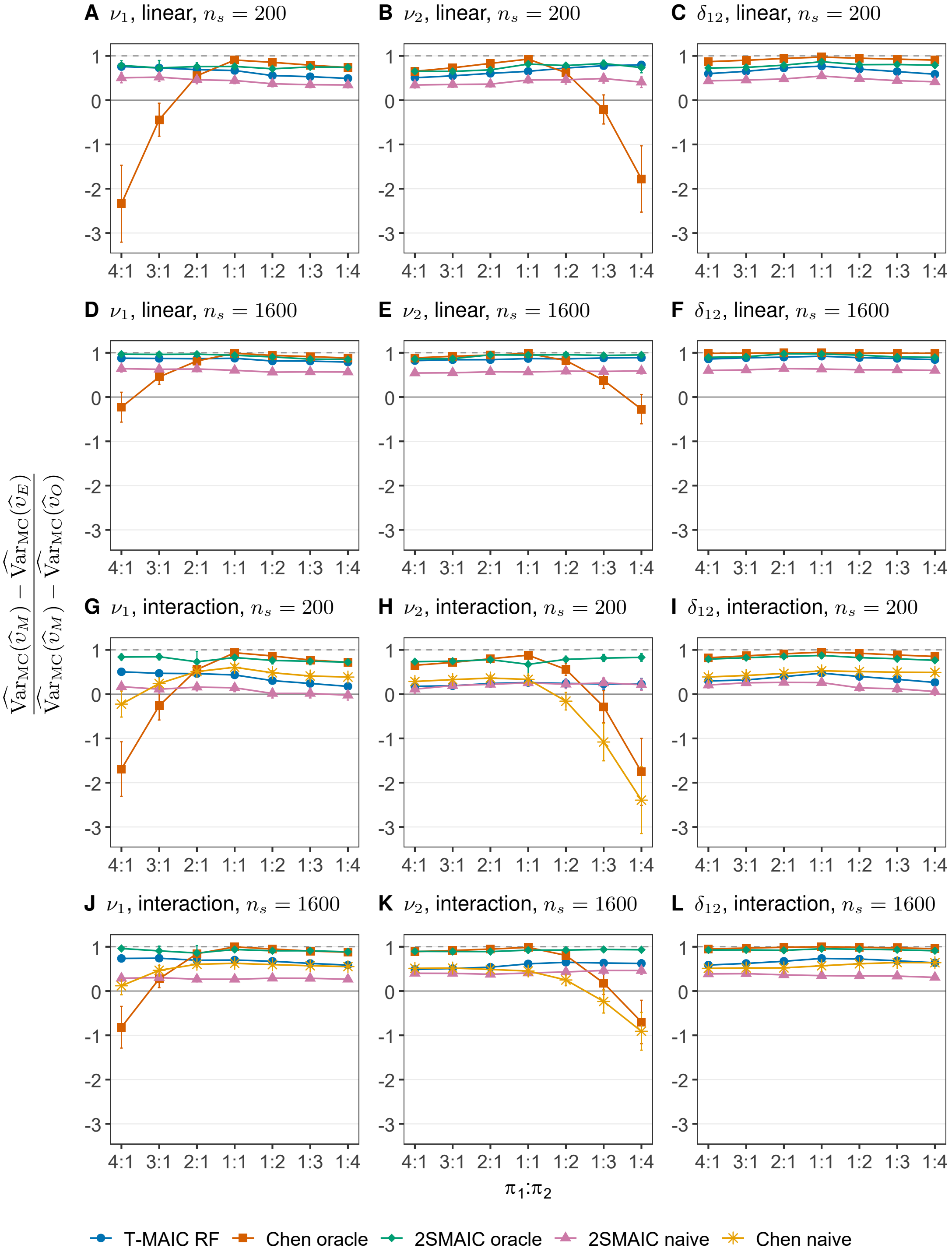

Figure~\ref{fig:sim2_recovery} shows that cross-fitted random-forest T-MAIC reduced variance relative to MAIC for every estimand and allocation, generally recovering more of the oracle gain than naive two-stage MAIC. Recovery improved with sample size, but the larger gap under interactions suggests that the forests had more difficulty learning these terms. Oracle two-stage MAIC approached the outcome-oracle benchmark as sample size increased, consistent with first-order equivalence. For oracle-basis Chen, recovery for each transported mean declined and sometimes fell below zero when most source participants were assigned to the corresponding arm. In the linear scenario, recovery for \(\delta_{12}\) was close to one across allocations at \(n_0=n_1=1600\). With interactions, recovery was lower under unequal allocation, as expected.

The strong performance of oracle-basis Chen for \(\delta_{12}\) reflects a particularly favorable setting. Even under interactions, its low-dimensional basis spans the conditional outcome means, whereas the forests must learn this structure from the raw covariates. Differences in recovery matter because unanchored comparisons rely on \(\nu_1\) and anchored comparisons on \(\delta_{12}\). In both cases, precision also depends on uncertainty in the target outcome summaries.

\subsection{Study 2: Relative efficiency and coverage with estimated augmentation}
\label{sec:sim_study3}

We evaluated relative efficiency (RE) and coverage of \(95\%\) confidence intervals for \(\theta_A\) and \(\theta_U\) on the identity scale, with \(n_0=n_1\in\{100,200,400,800,1600\}\) and source allocation ratios of \(1{:}1\) and \(1{:}3\). To examine the three fitting regimes considered in the theory, we compared MAIC with T-MAIC using ordinary least squares (OLS), generalized additive models (GAM), or random forests (RF). Oracle T-MAIC served as a benchmark. The OLS and GAM specifications both contain the true linear conditional means. We fitted them separately using all observations in each source arm and used five-fold cross-fitting for RF.

To assess sensitivity to the target covariance structure, we changed the coefficient of \(\psi(L)\) in \(m_0(L)\) from \(-.40\) to \(1.20\), holding the source data and fitted augmentations fixed. Since \(\mathbb E_0\{\psi(L)\}=0\), both scenarios have the same marginal effects. The modification alters the covariance between target covariate and outcome summaries and raises the marginal variance of \(Y(0,0)\) from \(1.97\) to \(3.25\). We used the variance estimators in Section~\ref{sec:target_summary_inference}.

Table~\ref{tab:sim03-coverage-re} focuses on \(1{:}3\) allocation, which leaves fewer observations for fitting the treatment-1 regression. Every T-MAIC variant reduced empirical variance relative to MAIC across the settings shown. Among the fitted augmentations, OLS yielded the largest gains at \(n_s=100\) (RE \(1.22\)--\(1.33\)). By \(n_s=1600\), OLS and GAM nearly matched the oracle benchmark, with RE ranging from \(1.38\) to \(1.44\) for both methods, compared with \(1.30\) to \(1.37\) for RF.

At \(n_s=1600\), coverage was close to nominal with full target covariance information (Full, \(94.4\%\)--\(95.5\%\)) and conservative under CS (\(96.4\%\)--\(98.4\%\)). At \(n_s=100\), even oracle T-MAIC fell short of nominal coverage under Full. Undercoverage was most pronounced for GAM in the baseline unanchored comparison (\(87.7\%\) under Full and \(91.5\%\) under CS).

As discussed by \citet{cheng2020statistical}, omitting calibration terms can increase estimated variances and partly offset small-sample underestimation. At \(n_s=100\), reported coverage was higher under FO than under PO in 19 of the 20 comparisons. At \(n_s=1600\), both yielded near-nominal coverage in the baseline scenario. In the modified scenario, anchored coverage remained above nominal at \(96.2\%\)--\(97.0\%\) under FO and \(95.8\%\)--\(96.4\%\) under PO.

\begin{sidewaystable}[p]
\centering
\caption[Study~2: relative efficiency and coverage of nominal 95\% confidence intervals.]{Study~2: relative efficiency (RE) and coverage (\%) of nominal 95\% confidence intervals for \(\theta_A\) (anchored) and \(\theta_U\) (unanchored) on the identity scale, with \(n_0=n_1\), source Bernoulli allocation 1:3 and target Bernoulli allocation 1:1. RE is the empirical variance of MAIC divided by that of the indicated estimator. Full, FO, PO and CS report coverage among available intervals from 5,000 replications per scenario. The two target scenarios share source data and fitted augmentations and preserve marginal effects. Oracle, OLS, GAM and RF denote T-MAIC with estimated calibration weights. Oracle uses the true augmentation, OLS and GAM use full-arm fitting, and RF uses five-fold cross-fitting.}
\label{tab:sim03-coverage-re}

\small
\setlength{\tabcolsep}{3.8pt}
\renewcommand{\arraystretch}{1.05}

\begin{tabular*}{\linewidth}{@{\extracolsep{\fill}}
    cl
    rrrrr
    @{\hspace{3\tabcolsep}}
    rrrrr
    @{\hspace{3\tabcolsep}}
    rrrrr
    @{\hspace{3\tabcolsep}}
    rrrrr
@{}}
\hline
& &
\multicolumn{10}{c@{\hspace{3\tabcolsep}}}
{\(m_0(L)=\mu_0+0.90\chi(L)-0.40\psi(L)\)} &
\multicolumn{10}{c}
{\(m_0(L)=\mu_0+0.90\chi(L)+1.20\psi(L)\)} \\
\cmidrule(lr){3-12}\cmidrule(lr){13-22}
& &
\multicolumn{5}{c@{\hspace{3\tabcolsep}}}
{\(\theta_A\)} &
\multicolumn{5}{c@{\hspace{3\tabcolsep}}}
{\(\theta_U\)} &
\multicolumn{5}{c@{\hspace{3\tabcolsep}}}
{\(\theta_A\)} &
\multicolumn{5}{c}{\(\theta_U\)} \\
\(n_s\) & \textbf{Method} &
\textbf{RE} & \textbf{Full} & \textbf{FO} & \textbf{PO} & \textbf{CS} &
\textbf{RE} & \textbf{Full} & \textbf{FO} & \textbf{PO} & \textbf{CS} &
\textbf{RE} & \textbf{Full} & \textbf{FO} & \textbf{PO} & \textbf{CS} &
\textbf{RE} & \textbf{Full} & \textbf{FO} & \textbf{PO} & \textbf{CS} \\
\hline

100  & MAIC   & 1.00 & 92.8 & 93.1 & 92.0 & 95.2 & 1.00 & 91.5 & 91.5 & 90.6 & 93.9 & 1.00 & 92.4 & 94.0 & 93.2 & 96.1 & 1.00 & 91.6 & 92.6 & 91.9 & 94.6 \\
     & Oracle & 1.42 & 93.9 & 93.8 & 93.2 & 96.6 & 1.39 & 93.5 & 92.7 & 92.5 & 95.5 & 1.46 & 94.2 & 95.6 & 95.3 & 97.7 & 1.38 & 93.6 & 94.4 & 94.0 & 96.8 \\
     & OLS    & 1.29 & 92.1 & 91.8 & 91.2 & 95.3 & 1.22 & 90.3 & 89.6 & 89.5 & 93.1 & 1.33 & 92.2 & 94.2 & 93.7 & 96.7 & 1.23 & 91.2 & 92.2 & 91.8 & 95.0 \\
     & GAM    & 1.14 & 90.3 & 90.0 & 89.0 & 93.9 & 1.02 & 87.7 & 87.1 & 86.8 & 91.5 & 1.18 & 90.2 & 92.2 & 91.8 & 95.9 & 1.05 & 89.1 & 89.8 & 89.8 & 93.3 \\
     & RF     & 1.17 & 93.2 & 93.8 & 92.5 & 96.0 & 1.09 & 91.9 & 91.9 & 91.0 & 94.4 & 1.18 & 93.3 & 95.1 & 94.2 & 96.9 & 1.10 & 92.0 & 93.1 & 92.4 & 95.3 \\
\hline

200  & MAIC   & 1.00 & 94.3 & 94.9 & 94.0 & 96.0 & 1.00 & 93.1 & 93.4 & 92.7 & 95.0 & 1.00 & 94.4 & 95.8 & 95.2 & 97.1 & 1.00 & 92.7 & 93.9 & 93.3 & 95.7 \\
     & Oracle & 1.42 & 95.0 & 95.1 & 94.5 & 97.1 & 1.40 & 94.4 & 94.4 & 93.8 & 96.2 & 1.41 & 94.9 & 96.3 & 95.9 & 97.9 & 1.35 & 94.4 & 95.3 & 95.0 & 97.0 \\
     & OLS    & 1.37 & 94.0 & 94.3 & 93.4 & 96.3 & 1.33 & 92.9 & 93.0 & 92.4 & 95.2 & 1.36 & 94.3 & 95.7 & 95.1 & 97.6 & 1.28 & 93.3 & 94.3 & 93.9 & 96.0 \\
     & GAM    & 1.33 & 93.3 & 93.7 & 92.7 & 95.9 & 1.28 & 91.8 & 91.8 & 91.2 & 94.1 & 1.32 & 93.8 & 95.3 & 94.6 & 97.2 & 1.24 & 92.4 & 93.6 & 93.1 & 95.7 \\
     & RF     & 1.25 & 94.7 & 95.2 & 94.1 & 96.8 & 1.19 & 93.2 & 93.5 & 92.8 & 95.3 & 1.25 & 94.6 & 96.3 & 95.6 & 97.7 & 1.18 & 93.6 & 94.8 & 94.1 & 96.4 \\
\hline

400  & MAIC   & 1.00 & 94.6 & 95.0 & 94.2 & 96.3 & 1.00 & 94.4 & 94.6 & 94.0 & 96.0 & 1.00 & 94.6 & 95.8 & 95.3 & 97.0 & 1.00 & 94.8 & 95.6 & 95.1 & 96.6 \\
     & Oracle & 1.43 & 95.0 & 95.3 & 94.5 & 97.3 & 1.41 & 95.0 & 95.2 & 94.5 & 96.9 & 1.44 & 95.0 & 96.9 & 96.1 & 98.3 & 1.38 & 94.9 & 95.8 & 95.5 & 97.5 \\
     & OLS    & 1.41 & 94.7 & 95.1 & 94.3 & 97.0 & 1.38 & 94.3 & 94.7 & 94.0 & 96.3 & 1.41 & 94.6 & 96.5 & 95.8 & 98.2 & 1.35 & 94.3 & 95.5 & 95.1 & 97.1 \\
     & GAM    & 1.40 & 94.5 & 95.0 & 93.8 & 97.0 & 1.36 & 93.8 & 94.1 & 93.6 & 95.9 & 1.40 & 94.4 & 96.5 & 95.8 & 98.1 & 1.34 & 93.7 & 95.1 & 94.5 & 97.0 \\
     & RF     & 1.29 & 94.7 & 95.1 & 94.2 & 97.0 & 1.25 & 94.9 & 95.1 & 94.4 & 96.4 & 1.29 & 94.6 & 96.3 & 95.7 & 97.9 & 1.23 & 94.9 & 95.9 & 95.5 & 97.2 \\
\hline

800  & MAIC   & 1.00 & 94.8 & 95.2 & 94.6 & 96.5 & 1.00 & 94.4 & 94.7 & 94.1 & 95.9 & 1.00 & 94.6 & 96.0 & 95.4 & 97.4 & 1.00 & 94.9 & 95.8 & 95.5 & 96.9 \\
     & Oracle & 1.40 & 94.7 & 95.3 & 94.3 & 96.9 & 1.41 & 94.8 & 95.0 & 94.5 & 96.6 & 1.42 & 95.0 & 97.0 & 96.1 & 98.2 & 1.38 & 95.2 & 96.1 & 95.8 & 97.7 \\
     & OLS    & 1.39 & 94.6 & 95.3 & 94.2 & 96.8 & 1.40 & 94.5 & 94.6 & 94.2 & 96.2 & 1.41 & 94.6 & 96.8 & 96.1 & 98.3 & 1.37 & 95.1 & 96.0 & 95.8 & 97.5 \\
     & GAM    & 1.39 & 94.4 & 95.1 & 94.0 & 96.6 & 1.39 & 94.3 & 94.5 & 94.0 & 96.2 & 1.41 & 94.5 & 96.7 & 95.8 & 98.2 & 1.36 & 95.0 & 95.9 & 95.6 & 97.5 \\
     & RF     & 1.30 & 94.2 & 94.9 & 93.8 & 97.1 & 1.28 & 94.5 & 94.7 & 94.3 & 96.0 & 1.31 & 94.5 & 96.4 & 95.6 & 98.1 & 1.26 & 95.2 & 96.1 & 95.7 & 97.5 \\
\hline

1600 & MAIC   & 1.00 & 95.0 & 95.3 & 94.6 & 96.8 & 1.00 & 94.9 & 95.3 & 94.7 & 96.5 & 1.00 & 95.0 & 96.2 & 95.8 & 97.4 & 1.00 & 94.4 & 95.3 & 95.1 & 96.6 \\
     & Oracle & 1.43 & 95.5 & 95.9 & 95.0 & 97.7 & 1.42 & 94.7 & 95.1 & 94.3 & 96.7 & 1.45 & 95.3 & 97.0 & 96.4 & 98.4 & 1.39 & 95.0 & 96.1 & 95.8 & 97.3 \\
     & OLS    & 1.43 & 95.5 & 95.9 & 94.9 & 97.6 & 1.42 & 94.7 & 95.0 & 94.3 & 96.6 & 1.44 & 95.3 & 96.9 & 96.3 & 98.4 & 1.38 & 95.0 & 96.0 & 95.7 & 97.2 \\
     & GAM    & 1.43 & 95.4 & 95.8 & 94.8 & 97.6 & 1.42 & 94.5 & 94.9 & 94.3 & 96.4 & 1.44 & 95.2 & 96.9 & 96.2 & 98.4 & 1.38 & 95.0 & 96.0 & 95.6 & 97.3 \\
     & RF     & 1.35 & 95.2 & 95.6 & 94.9 & 97.2 & 1.32 & 94.7 & 95.0 & 94.5 & 96.4 & 1.37 & 95.2 & 96.8 & 96.3 & 98.2 & 1.30 & 94.7 & 95.9 & 95.6 & 97.1 \\
\hline

\end{tabular*}
\end{sidewaystable}

\section{Data Application}
\label{s:data_app}

Semaglutide and dulaglutide are glucagon-like peptide-1 receptor agonists used to improve glycemic control in type 2 diabetes. The SUSTAIN FORTE trial \citep{frias2021efficacy} compared once-weekly semaglutide 2~mg with 1~mg, whereas SUSTAIN~7 \citep{pratley2018semaglutide} included semaglutide 1~mg and dulaglutide 1.5~mg. Using IPD from SUSTAIN FORTE and aggregate summaries from SUSTAIN~7, we compared semaglutide 2~mg with dulaglutide 1.5~mg through the common semaglutide 1~mg arm, targeting the population from which participants in the two selected SUSTAIN~7 arms were recruited. The main outcome was the change in glycated hemoglobin (HbA1c) from baseline to week~40 (mmol/mol). The analysis included 933 source and 599 target participants with complete baseline data and week-40 HbA1c. SUSTAIN FORTE used 1:1 randomization stratified by country (Japan or elsewhere), with permuted blocks assumed within strata for inference.

We matched the means of age, sex, baseline body mass index (BMI), baseline HbA1c, and diabetes duration. For T-MAIC, we fitted arm-specific Gaussian generalized additive models with smooth main effects for continuous covariates, a sex effect, and all pairwise interactions. With five-fold cross-fitting, we estimated smoothing parameters by restricted maximum likelihood in each training set. We included the same five covariates in the treatment model for two-stage MAIC \citep{remiro2022two} and matched their target means within each source arm using the entropy-balancing estimator of \citet{chen2023entropy}.

Table~\ref{tab:application_main} reports baseline characteristics and covariate overlap in panel~A and results of the anchored comparison in panel~B. Uncertainty was assessed using the estimated full target covariance matrix (usually unavailable to the analyst, but estimable here from SUSTAIN~7 IPD) and the Cauchy--Schwarz bound. T-MAIC estimated a difference of $-5.31$~mmol/mol, with 95\% confidence intervals of $[-8.07,-2.56]$ under the full covariance specification and $[-8.30,-2.33]$ under the Cauchy--Schwarz bound, both excluding zero and favoring semaglutide 2~mg. Relative to MAIC, its estimated standard error decreased from 1.92 to 1.40 (27.0\%) under the full covariance specification and from 2.01 to 1.52 (24.3\%) under Cauchy--Schwarz. Two-stage MAIC yielded similar precision gains, whereas Chen MAIC gave the smallest estimated standard errors. The latter difference may partly reflect the finite-sample cost of estimating the outcome regressions nonparametrically. The gains achieved by T-MAIC are nevertheless noteworthy, particularly given the limited covariate overlap and an effective sample size of only 69.3 among the 468 participants receiving semaglutide 2~mg.

The primary anchored analysis summarized here illustrates the methods and the results should not establish clinical superiority for semaglutide versus dulaglutide; see \citet{lingvay2022indirect} for the original indirect comparison. Web Appendix~\ref{webapp:data_application} presents the full analysis, including the unanchored comparison, and examines how inference depends on the assumed randomization design and available target covariance information.

\begin{sidewaystable}[p]
\centering
\caption{Panel~A summarizes baseline characteristics as means (SD) or percentages and reports covariate overlap before weighting. Panel~B reports anchored estimates of the difference in mean HbA1c change at week~40 for semaglutide 2~mg versus dulaglutide 1.5~mg, with semaglutide 1~mg as the common comparator.}
\label{tab:application_main}
\small
\linespread{1}\selectfont
\renewcommand{\arraystretch}{1.15}
\setlength{\tabcolsep}{3pt}

\begin{tabular*}{\linewidth}{@{\extracolsep{\fill}}lrrrr@{}}
\toprule
\multicolumn{5}{@{}l@{}}{\textbf{A. Baseline characteristics before weighting}} \\
\midrule
Covariate & \multicolumn{1}{c}{\shortstack{SUSTAIN FORTE\\$n=933$}} & \multicolumn{1}{c}{\shortstack{SUSTAIN~7\\$n=599$}} & SMD & Overlap \\
\midrule
Age (years) & 57.81 (9.93) & 55.65 (10.60) & $0.211$ & 0.93 \\
Female (\%) & 40.2 & 44.4 & $-0.085$ & 0.96 \\
Baseline BMI (kg/m$^2$) & 34.61 (7.02) & 33.33 (6.53) & $0.188$ & 0.92 \\
Baseline HbA1c (mmol/mol) & 73.24 (6.91) & 66.13 (9.84) & $0.836$ & 0.58 \\
Diabetes duration (years) & 9.47 (6.17) & 7.47 (5.65) & $0.339$ & 0.85 \\
\bottomrule
\end{tabular*}

\par\vspace{4pt}
\begingroup
\small
\setlength{\tabcolsep}{1.5pt}
\begin{tabular*}{\linewidth}{@{\extracolsep{\fill}}lrrrrrrrrrr@{}}
\multicolumn{11}{@{}l@{}}{\textbf{B. Anchored difference in HbA1c change at week 40 (mmol/mol)}} \\
\midrule
 & \multicolumn{2}{c}{Source-arm ESS} & \multicolumn{4}{c}{Full} & \multicolumn{4}{c@{}}{CS} \\
\cmidrule(lr){2-3}\cmidrule(lr){4-7}\cmidrule(l){8-11}
Method & \multicolumn{1}{c}{\shortstack{2~mg\\$n=468$}} & \multicolumn{1}{c}{\shortstack{1~mg\\$n=465$}} & \multicolumn{1}{c}{\shortstack{Estimate\\(SE)}} & \multicolumn{1}{c}{95\% CI} & Width & \multicolumn{1}{c}{\shortstack{SE\\reduction}} & \multicolumn{1}{c}{\shortstack{Estimate\\(SE)}} & \multicolumn{1}{c}{95\% CI} & Width & \multicolumn{1}{c}{\shortstack{SE\\reduction}} \\
\midrule
MAIC & 69.3 & 185.9 & $-5.26$ (1.92) & $[-9.02, -1.49]$ & 7.54 & -- & $-5.26$ (2.01) & $[-9.20, -1.32]$ & 7.88 & -- \\
2-stage MAIC & 64.2 & 193.8 & $-5.00$ (1.38) & $[-7.71, -2.30]$ & 5.41 & 28\% & $-5.00$ (1.50) & $[-7.94, -2.07]$ & 5.86 & 26\% \\
Chen MAIC & 100.6 & 134.8 & $-6.16$ (1.16) & $[-8.44, -3.88]$ & 4.56 & 39\% & $-6.16$ (1.22) & $[-8.55, -3.77]$ & 4.78 & 39\% \\
T-MAIC & 69.3 & 185.9 & $-5.31$ (1.40) & $[-8.07, -2.56]$ & 5.50 & 27\% & $-5.31$ (1.52) & $[-8.30, -2.33]$ & 5.97 & 24\% \\
\bottomrule
\end{tabular*}
\endgroup

\par\vspace{5pt}
\begin{minipage}{\linewidth}
\small
\raggedright
\setlength{\parskip}{3pt}
\noindent $\mathrm{SMD}=(\bar{x}_S-\bar{x}_T)/\sqrt{(s_S^2+s_T^2)/2}$. $\mathrm{Overlap}=\int\min\{\widehat f_S(t),\widehat f_T(t)\}\,dt$, using Gaussian kernel densities for continuous covariates and the corresponding sum over empirical category probabilities for sex. Within each source arm, $\mathrm{ESS}=(\sum_i w_i)^2/\sum_i w_i^2$. $\mathrm{Width}=2z_{0.975}\mathrm{SE}$ (mmol/mol). $\text{SE reduction (\%)}=100(1-\mathrm{SE}_{\mathrm{method}}/\mathrm{SE}_{\mathrm{MAIC}})$ under each covariance approach. Under CS, SE denotes its upper bound. \textbf{Abbreviations.} BMI, body mass index; CI, confidence interval; CS, Cauchy--Schwarz; ESS, effective sample size; Full, estimated full target covariance; HbA1c, glycated hemoglobin; SD, standard deviation; SE, standard error; SMD, standardized mean difference.
\end{minipage}
\end{sidewaystable}

\section{Discussion and Conclusion}
\label{s:discussion}

In this paper, we study a class of augmented estimators for population-adjusted indirect comparisons when the source trial uses covariate-adaptive randomization. We derive the efficiency bound in an experiment with target summaries held fixed and show that MAIC augmented with consistently estimated outcome regressions attains it under the stated conditions. The augmentation improves efficiency by removing the first-order contribution of chance covariate imbalance between treatment arms. We also establish randomization universality, which permits variance estimation without explicitly accounting for dependence between treatment assignments. By adapting the calibration procedure of \citet{bannick2025general}, we construct universal augmentations even when the working outcome models are misspecified with respect to the true outcome regression. Their variance estimation requires assignment probabilities and stratum labels, but no further information about the randomization algorithm. Our framework extends earlier MAIC analyses, including \citet{cheng2020statistical}, by explicitly accommodating a broader class of source randomization designs. We also establish conditions for first-order equivalence under Bernoulli randomization with existing estimators that improve efficiency through adjustment for chance treatment-arm imbalance.

Our analysis nevertheless assumes a correctly specified density-ratio model. In practice, neither this specification nor an outcome regression lying in the span of the calibrated functions is assured. Developing bounds on the target treatment effect under weaker assumptions, using the information in the target summaries, is therefore an important direction for future research. Further efficiency gains may come from target moment restrictions beyond those needed to identify the density-ratio parameters \citep*{sheng2026transportable}. In anchored comparisons, the equality linking the transported source contrast to the target outcome means also imposes restrictions at compatibility boundaries. Control variates or constrained estimators could exploit either set to complement adjustment for source-trial randomization. Adapting the robust integration approach of \citet{karlsson2024robust} to incorporate external outcome data when estimating the augmentation could improve finite-sample performance.

\section*{Acknowledgements}
We thank Anders Gorst-Rasmussen (AGR) for co-supervising and supporting the data application. The Agence Nationale de la Recherche supports TTV and MFB through the Chaires de Professeur Junior program (23R09551S MEDIATION). \textbf{Conflict of Interest.} ARA is an employee of Novo Nordisk A/S, which sponsored SUSTAIN FORTE and SUSTAIN 7 and manufactures semaglutide. Novo Nordisk provided the trial data and supports ER and TTV through the DevSTAR Research Collaboration Agreement with Universit\'e Paris-Est Cr\'eteil (25R09121C-DEVSTAR). The remaining authors declare no competing interests. \textbf{AI disclosure.} ChatGPT (OpenAI) assisted with English editing, mathematical proof checking, \LaTeX{} formatting, and coding. The authors reviewed all AI-assisted work and take full responsibility for their original research.

\section*{Data Availability}
The participant-level trial data are subject to controlled access. Researchers may request anonymized data through Vivli ({\urlstyle{same}\url{https://vivli.org/ourmember/novo-nordisk-a-s/}}). Access is subject to review and approval of the research proposal and a signed data use agreement. Simulation code and interactive results are available at {\urlstyle{same}\url{https://github.com/94enrico/TMAIC}}.


\section*{Supplementary Materials}
Web Appendices \ref{app:revised:A}--\ref{webapp:data_application} are provided at the end of this document. See also the \href{https://94enrico.github.io/TMAIC/}{interactive supplement}.

\label{lastpage}
\clearpage
\pdfbookmark[1]{Supplementary Materials}{supplement}
\setcounter{table}{0}
\setcounter{figure}{0}
\renewcommand{\theHtable}{web.\arabic{table}}
\renewcommand{\theHfigure}{web.\arabic{figure}}
\captionsetup[table]{name=Web Table}
\captionsetup[figure]{name=Web Figure}
\renewcommand{\1}{\mathbf 1}
\renewcommand{\indep}{\mathrel{\perp\!\!\!\perp}}
\begin{center}
  {\large\bfseries Supplementary Materials for\\[.4em]Augmenting Matching-Adjusted Indirect Comparisons Under Simple and Covariate-Adaptive Randomization Schemes\par}
  \medskip
  by Enrico Roma, Marie-Félicia Beclin, Antonio Remiro-Azócar,\\
Shu Yang, and Tat-Thang Vo
\end{center}
\noindent This supplement gives complete statements and proofs for the methodological results in the main text. We retain its notation and condition throughout on the fixed design information $D$. Write $N=n_1$, $\Pn f=N^{-1}\sum_{i=1}^N f(O_{1i})$, $\bar\eta=(1,\eta^\top)^\top$, $e_0=(1,0,\ldots,0)^\top$, and $C_h=(0_{K_h\times1},I_{K_h})^\top$. When applied to a function over the source variables or of $L$, $\E_1$ denotes expectation under $P_1$. For observed-data calculations, let $K_x(dy\mid l)$ be the kernel of the outcome (conditioned on $L$) in the source and define the marginal law $\mathbb P_1^\pi(dl,x,dy)=Q_1(dl)\pi_x(G)K_x(dy\mid l)$, with expectation $\E_\pi$. This marginal law supplies inner products without imposing independence on the observed CAR sample. The source experiment remains $\mathbb P_{1,N}=P_1^{\otimes N}R_{1,N}$.
\addtocontents{toc}{\protect\setcounter{tocdepth}{3}}
\titlecontents{section}[0pt]{\addvspace{.38em}\bfseries}{Web Appendix~\thecontentslabel.\enspace}{}{\hfill\contentspage}
{\small\tableofcontents\par}
\clearpage
\appendix
\titleformat{\section}{\normalfont\large\bfseries}{Web Appendix~\thesection.}{0.5em}{}
\numberwithin{equation}{section}
\renewcommand{\theHequation}{web.\Alph{section}.\arabic{equation}}
\section{Randomization Designs and Identification}\label{app:revised:A}

\subsection{Admissible designs and common probability tools}\label{webapp:randomization_designs}

\begin{sassumption}[Source sampling and randomization]\label{ass:source_design}
For each $n_1$, the complete source rows $W_i=(L_i,\{Y_i(x,1)\}_{x=0,1,2})$ are iid with law $P_1$. The prespecified stratum $G_i=G(L_i)$ takes values in a fixed finite set $\mathcal G$, with $p_g=P_1(G=g)>0$. Design information $D$ is fixed. Conditional on the complete rows, the known assignment kernel satisfies
\[
 R_{1,N}(\cdot\mid\mathbf W,D)=R_{1,N}(\cdot\mid\mathbf G,D),\qquad
 \E_R(I_{xi}\mid\mathbf G,D)=\pi_x(G_i),\qquad
 \epsilon\leq\pi_x(g)\leq1-\epsilon,
\]
where $I_{xi}=\1(X_i=x)$, $\pi_1(g)+\pi_2(g)=1$, and $\epsilon>0$. Write $n(g)=\sum_i\1(G_i=g)$ and $n_x(g)=\sum_i I_{xi}\1(G_i=g)$. The balance condition is
\begin{equation}\label{eq:A_balance}
 \max_{x,g}\frac{|n_x(g)-\pi_x(g)n(g)|}{\sqrt{n_1}}=O_p(1).
\end{equation}
Observed outcomes obey $Y_i=Y_i(x,1)$ on $\{X_i=x\}$. The balance condition is equation~(\ref{eq:main_root_n_balance}) of the main text.
\end{sassumption}

Here, $D$ contains only prespecified design information and is not constructed from the sampled covariates or outcomes.

\begin{sassumption}[Independent target release]\label{ass:target_release}
The target experiment is independent of the source experiment. With $n=n_0+n_1$, $n_s/n\to\kappa_s\in(0,1)$, and fixed $K_h$, the released vector $\widehat\zeta=(\widehat\eta^\top,\widehat\mu_0^{(0)},\widehat\mu_2^{(0)})^\top$ satisfies
\[
 \sqrt{n_0}(\widehat\zeta-\zeta)\rightsquigarrow N(0,\Sigma_0),\qquad
 \zeta=(\eta^\top,\mu_0,\mu_2)^\top,
\]
where $\Sigma_0$ is finite and positive semidefinite. This condition does not require all entries of $\Sigma_0$ to be released.
\end{sassumption}

\paragraph{Bernoulli randomization.} Conditional on $(\mathbf G,D)$, draw assignments independently with probabilities $\pi_x(G_i)$. Then $\E_R\{n_1(g)-\pi_1(g)n(g)\mid\mathbf G,D\}=0$ and the conditional variance is $n(g)\pi_1(g)\pi_2(g)$. Since the two treatment imbalances have equal absolute values, Chebyshev's inequality and a union bound give, for every $M>0$,
\[
\begin{aligned}
&\mathbb P_R\left(
\max_{x,g}\frac{|n_x(g)-\pi_x(g)n(g)|}{\sqrt{n_1}}>M
\,\middle|\,\mathbf G,D
\right)\\
&\qquad\leq
\sum_{g\in\mathcal G}
\frac{n(g)\pi_1(g)\pi_2(g)}{M^2n_1}
\leq \frac{1}{4M^2},
\end{aligned}
\]
which proves~\eqref{eq:A_balance}. For each stratum, the normalized imbalance is a sum of conditionally independent centered terms bounded in absolute value by $n_1^{-1/2}$, so the Lindeberg condition holds. Its conditional variance converges in probability to $p_g\pi_1(g)\pi_2(g)$ because $n(g)/n_1\to_p p_g$. The Lindeberg--Feller central limit theorem, applied conditionally on $(\mathbf G,D)$, together with conditional independence across strata, therefore gives the imbalance CLT in main equation~(\ref{eq:imbalance_clt}), with
\[
\Sigma_\Delta=D_\pi:=
\operatorname{diag}_{g\in\mathcal G}
\{p_g\pi_1(g)\pi_2(g)\}.
\]
For assignment probabilities constant across strata, this recovers the simple-randomization case discussed by \citet{supp-bannick2025general}.

\paragraph{Stratified permuted blocks.} Within each stratum, use independently randomized blocks of uniformly bounded sizes, each containing the same fraction $\pi_1(g)$ of treatment 1. Block composition is determined by $G,D$, and each block is a uniform permutation of its prescribed treatment multiset. An incomplete terminal block uses a prefix of such a permutation. Every position therefore has the required marginal probability, including terminal positions. Completed blocks contribute zero imbalance and at most a bounded number of terminal positions remain per stratum. Consequently the imbalance is $O(1)$ and $\Sigma_\Delta=0$. The main example has block size four, two assignments to each arm, and $\pi_1(g)=1/2$. Unequal allocations require block sizes compatible with the prescribed fractions. This construction uses the exact marginal fractions, not sequential probabilities conditional on previous assignments.

\paragraph{Pocock--Simon type minimization.} Consider the squared-score marginal procedure described by \citet[Section~2 and equation~(2.3)]{supp-hu2020theory}. Let $G$ record the joint categories of finitely many categorical balancing factors, each with a fixed number of levels, and assume positive probabilities for all joint strata. The first participant is assigned to either treatment with probability $1/2$. For each subsequent participant, the procedure is: (i) calculate the overall and relevant marginal count differences that would result from assignment to each treatment, (ii) combine their squares using fixed nonnegative weights summing to one, with no additional weight on the joint-stratum imbalance, and (iii) assign the treatment with the smaller score with probability $p_b\in(1/2,1)$, using $1/2$ when the scores coincide.

For example, suppose the balancing factors are sex and age group, with equal weights on the overall imbalance and the two marginal imbalances, and $p_b=0.8$. After six assignments, each treatment has three participants. Treatment~1 contains two men and two younger participants, whereas treatment~2 contains one man and one younger participant. For a new younger man, assignment to treatment~1 would produce count differences of $(1,2,2)$ for the overall, male, and younger categories, respectively. Assignment to treatment~2 would instead produce $(-1,0,0)$. The corresponding scores are
\[
\frac{1^2+2^2+2^2}{3}=3,
\qquad
\frac{(-1)^2+0^2+0^2}{3}=\frac13.
\]
The participant is therefore assigned to treatment~2 with probability $0.8$.

The assignment rule uses baseline covariates only through $G$, satisfying the kernel restriction in Condition~\ref{ass:source_design}. For any given sequence of strata, the procedure treats treatments~1 and~2 symmetrically. Since the first assignment is fair, every possible assignment sequence has the same probability as the sequence obtained by swapping treatments~1 and~2. Consequently,
\[
\E_R(I_{xi}\mid\mathbf G,D)=\frac12,
\qquad x=1,2,
\]
although the assignment probabilities conditional on previous assignments need not equal $1/2$. Under the stated iid sampling conditions, \citet[Theorem~3.2(iv)]{supp-hu2020theory} give $n_1(g)-n_2(g)=O_p(\sqrt{n_1})$ for every joint stratum. Hence
\[
\frac{n_1(g)-n(g)/2}{\sqrt{n_1}}
=
\frac{n_1(g)-n_2(g)}{2\sqrt{n_1}}
=O_p(1).
\]
The treatment~2 imbalance is the negative of the treatment~1 imbalance. Since $\mathcal G$ is fixed and finite, the same bound holds for the maximum over treatments and strata, establishing~\eqref{eq:A_balance}.

\begin{slemma}[Conditional row factorization]\label{lem:conditional_rows}
Under Condition~\ref{ass:source_design}, conditional on $(\mathbf G,\mathbf X,D)$, the complete rows are independent with laws $P_1(dW_i\mid G_i)$. In particular, conditional on $(\mathbf L,\mathbf X,D)$, each outcome residual $Y_i(x,1)-m_x(L_i)$ has mean zero, where $m_x(l)=\E_1\{Y(x,1)\mid L=l\}$.
\end{slemma}
\begin{proof}
Conditional on $\mathbf G,D$, the joint law factors as
\[
 R_{1,N}(d\mathbf x\mid\mathbf G,D)\prod_{i=1}^N P_1(dW_i\mid G_i).
\]
Conditioning additionally on any assignment vector of positive conditional probability cancels the first factor. The same argument conditional on $\mathbf L$ leaves the product of conditional outcome laws. Conditional expectations extend these identities to almost every conditioning value.
\end{proof}

\begin{slemma}[Assignment-weighted laws and empty arms]\label{lem:assignment_lln}
Under Condition~\ref{ass:source_design}, every fixed scalar $f(W)$ with $\E_1|f|<\infty$ satisfies
\begin{equation}\label{eq:A_assignment_lln}
 \Pn\{I_x f(W)/\pi_x(G)\}\to_p\E_1f.
\end{equation}
If $\E_1f^2<\infty$, then $N^{-1/2}\sum_i\{I_{xi}/\pi_x(G_i)-1\}f(W_i)=O_p(1)$. The assertions hold coordinatewise for fixed-dimensional vectors. Moreover $n_x(g)/N\to_p p_g\pi_x(g)$, so each arm--stratum cell and each arm is nonempty with probability tending to one. In particular, if $0<\widehat r_i<\infty$ for every $i$, then, since $\pi_x(G_i)>0$, the denominator $\sum_i I_{xi}\widehat r_i/\pi_x(G_i)$ is zero if and only if treatment arm $x$ is empty.
\end{slemma}
\begin{proof}
Put $\mu_f(g)=\E_1(f\mid G=g)$ and $c_i=I_{xi}/\pi_x(G_i)-1$. For square-integrable $f$, we have
\[
 N^{-1/2}\sum_i c_i f(W_i)
 =N^{-1/2}\sum_i c_i\{f(W_i)-\mu_f(G_i)\}
 +\sum_g\frac{\mu_f(g)}{\pi_x(g)}\frac{n_x(g)-\pi_x(g)n(g)}{\sqrt N}.
\]
The first term is conditionally centered given $(\mathbf G,\mathbf X,D)$. Lemma~\ref{lem:conditional_rows} bounds its conditional variance by $C n_1^{-1}\sum_i\Var_1(f\mid G_i)$, whose expectation is bounded uniformly in $n_1$. Chebyshev's inequality therefore makes the first term $O_p(1)$, while~\eqref{eq:A_balance} gives the same order for the second term. Dividing by $\sqrt{n_1}$ and adding the iid average $\Pn f$ proves~\eqref{eq:A_assignment_lln} for square-integrable $f$. For general integrable $f$, truncate at level $M$. Uniformly in $N$, the expected absolute remainder in the weighted average is at most $\epsilon^{-1}\E_1\{|f|\1(|f|>M)\}$, which tends to zero. The iid truncation remainder is treated identically. Finally $n(g)/N\to_p p_g$ and~\eqref{eq:A_balance} imply the cell-fraction assertion. Positivity of each fitted weight proves the denominator statement. An arbitrary fixed bounded value on the empty-arm event therefore has no effect on convergence in probability or on an asymptotic distribution.
\end{proof}

\subsection{Identification under the two transport assumptions}\label{webapp:identification}

\begin{sproposition}[Observed representation and identification]\label{prop:identification}
Assume source randomization, positivity and consistency as in Condition~\ref{ass:source_design}, covariate overlap $Q_0\ll Q_1$, and $r=dQ_0/dQ_1$. Suppose all means below are integrable, in particular $\E_1\{r|Y(x,1)|\}<\infty$ for the source arms used. Then
\begin{equation}\label{eq:A_observed_mean}
 \nu_x=\E_1\{rY(x,1)\}=\E_0m_x
 =\E_{P_1^{\otimes N}}\left[\E_{R\mid\mathbf W,D}\{r(L_i)I_{xi}Y_i/\pi_x(G_i)\}\right].
\end{equation}
If treatment 1 has the same version in both contexts and $\E_0\{Y(1,0)\mid L\}=m_1(L)$ $Q_0$-almost everywhere, then $\nu_1=\mu_1$ and $\theta=g(\nu_1)-g(\mu_0)$. Alternatively, if treatments 1 and 2 have common versions and $\E_0\{Y(1,0)-Y(2,0)\mid L\}=m_1(L)-m_2(L)$, then
\[
 \delta_{12}:=\nu_1-\nu_2=\mu_1-\mu_2,\qquad
 \theta=g(\mu_2+\delta_{12})-g(\mu_0).
\]
The target means are the quantities consistently represented by Condition~\ref{ass:target_release}. The link is evaluated in its domain, as required in the main text.
\end{sproposition}
\begin{proof}
Consistency and the exact marginal assignment probabilities imply
\[
\E_R\left\{
\frac{I_{xi}Y_i}{\pi_x(G_i)}
\mid\mathbf W,D
\right\}
=
\frac{Y_i(x,1)}{\pi_x(G_i)}
\E_R(I_{xi}\mid\mathbf W,D)
=
Y_i(x,1).
\]
Multiplying by $r(L_i)$ and taking expectation over the sampled source rows proves the observed-data representation in~\eqref{eq:A_observed_mean}. Next, since $r(L)$ is a function of $L$ and $r=dQ_0/dQ_1$,
\[
\begin{aligned}
\nu_x
&=\E_1\{r(L)Y(x,1)\}\\
&=\E_1\left[r(L)\E_1\{Y(x,1)\mid L\}\right]\\
&=\int_{\mathcal L}m_x(l)r(l)\,Q_1(dl)\\
&=\int_{\mathcal L}m_x(l)\,Q_0(dl)\\
&=\E_0\{m_x(L)\}.
\end{aligned}
\]
Under conditional mean transportability,
\[
\nu_1
=\E_0\{m_1(L)\}
=\E_0\left[\E_0\{Y(1,0)\mid L\}\right]
=\mu_1.
\]
Under conditional contrast transportability,
\[
\begin{aligned}
\nu_1-\nu_2
&=\E_0\{m_1(L)-m_2(L)\}\\
&=\E_0\left[\E_0\{Y(1,0)-Y(2,0)\mid L\}\right]\\
&=\mu_1-\mu_2.
\end{aligned}
\]
Substituting $\mu_1=\nu_1$ or $\mu_1=\mu_2+\nu_1-\nu_2$, respectively, into $\theta=g(\mu_1)-g(\mu_0)$ proves the two identification formulas.
\end{proof}
\section{Calibration and Robustness}\label{app:revised:B}

\subsection{Calibration, entropy balancing and extensions}\label{app:calibration}

Note that $H=(1,h^\top)^\top$ has fixed dimension and $r_\beta(l)=\exp\{\beta^\top H(l)\}$. Write $\widehat{\bar\eta}=(1,\widehat\eta^\top)^\top$. Calibration uses only the source covariates and the released target moments. Its defining equations do not involve source treatment assignment indicators.

\begin{sassumption}[Local calibration regularity]\label{ass:calibration_regular}
The true density ratio is $r=r_{\beta_0}$ for a finite $\beta_0$. There is a closed Euclidean ball $\mathcal B$ of positive radius centered at $\beta_0$ such that
\begin{equation}\label{eq:B_calibration_envelope}
 \E_1\sup_{\beta\in\mathcal B}r_\beta(L)(1+\|H(L)\|^2)<\infty,
 \qquad J:=\E_1(rHH^\top)>0.
\end{equation}
Source covariates are iid and $\widehat\eta\to_p\eta=\E_0h$. The parameter domain contains $\mathcal B$.
\end{sassumption}

\begin{sproposition}[Population and sample calibration]
\label{prop:calibration_root}
Under Condition~\ref{ass:calibration_regular}, the following statements hold.

\emph{Population calibration.}
We have $\E_1(rH)=\bar\eta$, $\E_1r=1$, and $Je_0=\bar\eta$, where $e_0=(1,0,\ldots,0)^\top$. The population calibration equation
\[
\E_1(r_\beta H)=\bar\eta
\]
has the unique solution $\beta_0$ among finite coefficient vectors satisfying $\E_1(r_\beta\|H\|)<\infty$.

\emph{Sample calibration.}
With probability tending to one, the sample calibration equation
\[
\Pn(r_\beta H)=\widehat{\bar\eta}
\]
has a unique finite solution $\widehat\beta$, and $\widehat\beta\to_p\beta_0$. On the complementary event, $\widehat\beta$ may be assigned a fixed value without affecting this convergence.

For any fixed sample, when the coefficient space is unrestricted, a finite solution exists if and only if
\begin{equation}\label{eq:B_hull}
\widehat\eta\in
\operatorname{ri}\operatorname{conv}
\{h(L_i):1\leq i\leq n_1\}.
\end{equation}
Here, $\operatorname{conv}$ denotes the convex hull and $\operatorname{ri}$ denotes its relative interior, namely its interior within the smallest affine space containing it.

Whenever a finite solution exists, it is unique if the matrix with rows $H(L_i)^\top$ has full column rank. If this rank condition fails, the coefficients are not unique, but all solutions produce the same fitted weights $r_{\widehat\beta}(L_i)$.
\end{sproposition}
\begin{proof}
\emph{Population calibration.}
Since $r=dQ_0/dQ_1$,
\[
\E_1(rH)=\int H(l)r(l)\,Q_1(dl)
=\int H(l)\,Q_0(dl)=\bar\eta.
\]
The first component gives $\E_1r=1$. Moreover, since $H^\top e_0=1$,
\[
Je_0=\E_1(rHH^\top)e_0=\E_1(rH)=\bar\eta.
\]

To establish uniqueness, let $\beta$ be another solution satisfying $\E_1(r_\beta\|H\|)<\infty$, and put $v=\beta-\beta_0$. Taking the inner product with $v$ of the difference between the two calibration equations gives
\[
0=\E_1\left[
(v^\top H)\{e^{\beta^\top H}-e^{\beta_0^\top H}\}
\right].
\]
This expectation is well defined because
\[
\E_1\left|
(v^\top H)(r_\beta-r_{\beta_0})
\right|
\leq
\|v\|\E_1\{(r_\beta+r_{\beta_0})\|H\|\}<\infty.
\]
The integrand is nonnegative and strictly positive wherever $v^\top H\ne0$. Thus $v^\top H=0$ almost surely, implying $v^\top Jv=\E_1\{r(v^\top H)^2\}=0$. Positive definiteness of $J$ therefore gives $v=0$.

\emph{Sample calibration.}
Define
\[
F_{n_1}(\beta)=\Pn r_\beta-\beta^\top\widehat{\bar\eta}.
\]
Its gradient and Hessian are
\[
\nabla F_{n_1}(\beta)
=\Pn(r_\beta H)-\widehat{\bar\eta},
\qquad
J_{n_1}(\beta)
=\Pn(r_\beta HH^\top).
\]
The envelope in Condition~\ref{ass:calibration_regular}, continuity in $\beta$, and compactness of $\mathcal B$ give the uniform law of large numbers
\[
\sup_{\beta\in\mathcal B}
\left\|
J_{n_1}(\beta)-\E_1(r_\beta HH^\top)
\right\|\to_p0.
\]
The population Hessian is continuous in $\beta$ and equals $J>0$ at $\beta_0$. Hence, for every sufficiently small fixed $\rho>0$, there is a constant $c>0$ such that, with probability tending to one,
\[
\inf_{\|\beta-\beta_0\|\leq\rho}
\lambda_{\min}\{J_{n_1}(\beta)\}\geq c,
\]
with $\lambda$ indicating the smallest eigenvalue of $J_{n_1}(\beta)$. The iid law of large numbers and consistency of $\widehat{\bar\eta}$ also give $\nabla F_{n_1}(\beta_0)=o_p(1)$. 
Consequently, on the boundary $\|\beta-\beta_0\|=\rho$,
\[
\begin{aligned}
(\beta-\beta_0)^\top\nabla F_{n_1}(\beta)
&\geq c\rho^2
-\rho\|\nabla F_{n_1}(\beta_0)\|\\
&>0
\end{aligned}
\]
with probability tending to one. A minimizer of $F_{n_1}$ on this closed ball cannot lie on its boundary, because
moving toward $\beta_0$ would decrease the objective. It is therefore interior and satisfies the sample calibration equation.

Positive definiteness of $J_{n_1}$ at any point implies full column rank of the matrix with rows $H(L_i)^\top$.
Since all exponential weights are positive, this makes $F_{n_1}$ strictly convex on the entire coefficient space.
The solution is therefore unique. Applying the argument for every sufficiently small fixed $\rho$ proves
$\widehat\beta\to_p\beta_0$. Assigning a fixed value on the complementary event does not affect this convergence.

For the characterization in a fixed sample, write $h_i=h(L_i)$ and $\beta=(\beta_I,\alpha^\top)^\top$. The intercept equation requires
\[
e^{\beta_I}
=\{\Pn e^{\alpha^\top h}\}^{-1}.
\]
The remaining equations therefore become
\[
\sum_i q_i(\alpha)h_i=\widehat\eta,
\qquad
q_i(\alpha)
=\frac{e^{\alpha^\top h_i}}
{\sum_j e^{\alpha^\top h_j}}>0,
\qquad
\sum_iq_i(\alpha)=1.
\]
A convex combination assigning strictly positive weight to every sample point lies in the relative interior of their convex hull. This proves necessity
of~\eqref{eq:B_hull}.

Conversely, suppose~\eqref{eq:B_hull} holds. Put $v_i=h_i-\widehat\eta$ and $V=\operatorname{span}\{v_i\}$. If $V\ne\{0\}$, the convex hull of the $v_i$ contains a neighborhood of zero within $V$. Thus there is a constant $c>0$ such that $\max_i u^\top v_i\geq c$ for every unit vector $u\in V$. It follows that, for $\alpha\in V$,
\[
\log\left\{\frac1{n_1}\sum_i e^{\alpha^\top v_i}\right\}
\geq c\|\alpha\|-\log n_1.
\]
This continuous function tends to infinity as $\|\alpha\|\to\infty$ within $V$, so it attains a minimum at a finite value of $\alpha$. Its gradient lies in $V$ and is zero at that minimum, giving $\sum_iq_i(\alpha)v_i=0$ and hence the required balance. The intercept is then determined by normalization. If $V=\{0\}$, all $h_i=\widehat\eta$, and $\beta=0$ already satisfies calibration.

Finally, let $\beta$ and $\widetilde\beta$ be two finite sample solutions. Subtracting their calibration equations
gives
\[
0=
\frac1{n_1}\sum_i
\bigl\{(\beta-\widetilde\beta)^\top H(L_i)\bigr\}
\bigl\{r_\beta(L_i)-r_{\widetilde\beta}(L_i)\bigr\}.
\]
Every summand is nonnegative, so $H(L_i)^\top(\beta-\widetilde\beta)=0$ for every $i$. Thus all solutions yield the same fitted weights. Full column rank implies $\beta=\widetilde\beta$. If full column rank fails, adding any vector in the null space of the sample matrix to a solution leaves all fitted weights unchanged, establishing the
coefficient ambiguity.
\end{proof}

Finite exponential tilts imply $Q_1\ll Q_0$ as well as the overlap $Q_0\ll Q_1$. A target release on a proper face of the empirical hull can have feasible nonnegative balancing weights but no finite exponential solution on every unit in the source population. The preceding local conditions supply existence instead of assuming that a selected numerical solution is consistent. First-order calibration requires the additional second moments stated in Web Appendix~\ref{app:expansion}. The convex formulation follows \citet[Supplementary Appendix~B]{supp-signorovitch2010comparative}. Related existence and consistency results for entropy balancing are established by \citet[Appendix~A, Proposition~1 and Lemma~3]{supp-zhao2017entropy}.

\begin{sproposition}[Exact entropy-balancing equivalence]\label{prop:entropy_equivalence}
Suppose a finite calibration solution exists. Then $q_i^*=\widehat r_i/N$ uniquely minimizes
\[
 \sum_i q_i\log(Nq_i),\qquad q_i\ge0,\quad \sum_iq_i=1,\quad \sum_iq_ih_i=\widehat\eta,
\]
with $0\log0=0$. For positive nonuniform base weights $b_i$, the same conclusion holds for $\sum_iq_i\log(q_i/b_i)$ when $\log b_i$ is included as a known offset in the log-weights.
\end{sproposition}
\begin{proof}
The calibrated weights satisfy the constraints, and their exponential form gives
$\log(Nq_i^*)=\log\widehat r_i=\widehat\beta^\top H_i$.
Let $q$ be any other set of weights satisfying the constraints. Since both sets reproduce the same moments, $\sum_i(q_i-q_i^*)H_i=0$. Therefore,
\[
\begin{aligned}
&\sum_iq_i\log(Nq_i)-\sum_iq_i^*\log(Nq_i^*)\\
&\quad=\sum_iq_i\log(q_i/q_i^*)
+\widehat\beta^\top\sum_i(q_i-q_i^*)H_i\\
&\quad=\sum_iq_i\log(q_i/q_i^*)\ge0.
\end{aligned}
\]
The last expression is the Kullback--Leibler divergence, which is nonnegative and equals zero only when $q=q^*$. Thus $q^*$ is the unique minimizer. For nonuniform base weights, the same argument uses $\log(q_i^*/b_i)=\widehat\beta^\top H_i$.
\end{proof}

\noindent This equivalence is derived by \citet[Section~2, equations~(3)--(6)]{supp-phillippo2020equivalence}.

\paragraph{Distinct tilting and balancing functions.} The main theory uses the same functions to define the exponential weights and the moments to be balanced. These roles can instead be separated, as in the model-based reweighting approach of \citet*{supp-sheng2026transportable}. Let $T(L)\in\mathbb R^d$ define the weights and $H(L)\in\mathbb R^q$ specify the balance equations, with both vectors containing an intercept:
\[
 r_{T,\beta}(L)=e^{\beta^\top T(L)},
 \qquad
 \E_1[r_{T,\beta}H]=\E_0(H).
\]
Assume that $r_{T,\beta_0}=r$, that $\beta_0$ is an interior parameter value, and that a local integrable envelope dominates $r_{T,\beta}\|H\|(1+\|T\|)$. Differentiating the population moments at $\beta_0$ gives
\begin{equation}\label{eq:B_distinct_jacobian}
 M_0=\E_1(rHT^\top).
\end{equation}
If $q\ge d$ and $M_0$ has full column rank, some $d$ balance equations have a nonsingular Jacobian. The inverse function theorem then ensures that $\beta_0$ is their only solution in a sufficiently small neighborhood, establishing local identification.

To understand what is additionally needed for global identification, note that $r_{T,\beta}=r\,e^{(\beta-\beta_0)^\top T}$. Any parameter value satisfying the balance equations therefore obeys
\[
\begin{aligned}
 0
 &=\E_1[r_{T,\beta}H]-\E_0(H)\\
 &=\E_1[(r_{T,\beta}-r)H]\\
 &=\E_1\!\left[rH\{e^{(\beta-\beta_0)^\top T}-1\}\right]\\
 &=\E_0\!\left[H\{e^{(\beta-\beta_0)^\top T}-1\}\right].
\end{aligned}
\]
The last equality follows from $r=dQ_0/dQ_1$. The expression vanishes at $\beta=\beta_0$, but it may also vanish elsewhere. To rule out these additional solutions, we impose the global identification condition
\[
 \E_0\!\left[H\{e^{(\beta-\beta_0)^\top T}-1\}\right]=0
 \quad\Longrightarrow\quad \beta=\beta_0
\]
over the parameter domain. Any exact empirical solution selected from a compact set containing $\beta_0$ is consistent if the empirical balance equations converge uniformly and the population moment errors stay bounded away from zero outside every neighborhood of $\beta_0$. When $q>d$, however, there are more equations than parameters, so exact empirical balance may be impossible. This motivates the GMM approach of minimizing a weighted quadratic form of the empirical moment errors \citep{supp-hansen1982large}, considered below.

The intercept is determined by requiring the weights to have mean one. For $T=(1,t^\top)^\top$ and $H=(1,h^\top)^\top$, substituting this intercept into the remaining balance equations gives Jacobian $\Cov_0(h,t)$ at $\beta_0$. Normalization does not add any equation.

The distinction between $T$ and $H$ also affects the connection with entropy balancing. A positive solution of the empirical balance equations gives the entropy-balancing weights exactly when its log weights, after subtracting any base-weight offset, can be written as a linear combination of the observed $H_i$. This is what the entropy stationarity equations require, and full rank of $M_0$ alone does not guarantee it. Finally, adding an interaction to $H$ requires its target mean. Including it only in $T$ does not, provided the available balance moments identify its coefficient.

\begin{sproposition}[Overidentified calibration]\label{prop:gmm_calibration}
In the preceding extension, let $q>d$ and write $\widehat\Psi_N(\beta)=\Pn(r_{T,\beta}H)-\widehat{\bar\eta}$ for the differences between the weighted source moments and the target summaries. Define $\widehat\beta$ by minimizing $\widehat\Psi_N(\beta)^\top W_N\widehat\Psi_N(\beta)$ over a compact parameter set, where $W_N\to_p W>0$ and $W_N$ is held fixed during minimization. Suppose this criterion converges uniformly to its population counterpart, whose unique, well-separated minimizer is $\beta_0$ with $\Psi(\beta_0)=0$, where $\Psi(\beta)=\E_1(r_{T,\beta}H)-\bar\eta$. Assume that $\widehat\beta$ lies in the interior with probability tending to one, that $M_0$ has full column rank, that Condition~\ref{ass:target_release} holds, and that
\[
 \E_1(r^2\|H\|^2)<\infty,\qquad
 \E_1\sup_{\beta\in\mathcal B_T}r_{T,\beta}\|H\|(1+\|T\|^2)<\infty
\]
for a neighborhood $\mathcal B_T$ of $\beta_0$. Then, with $A_W=(M_0^\top WM_0)^{-1}M_0^\top W$,
\begin{equation}\label{eq:B_gmm_expansion}
 \sqrt N(\widehat\beta-\beta_0)
 =A_W\{C_h\sqrt N(\widehat\eta-\eta)-\sqrt N(\Pn rH-\bar\eta)\}+o_p(1).
\end{equation}
Consequently, $\sqrt N(\widehat\beta-\beta_0)$ is asymptotically normal with mean zero and covariance $A_W[\Var_1(rH)+(\kappa_1/\kappa_0)C_h\Sigma_{\eta\eta}C_h^\top]A_W^\top$.
\end{sproposition}

\begin{proof}
The proof follows the standard GMM argument underlying \citet[Theorems~2.1 and~3.1]{supp-hansen1982large}.

Uniform convergence and separation of the population minimum give $\widehat\beta\to_p\beta_0$. Since the minimizer is interior, it satisfies
\[
 M_N(\widehat\beta)^\top W_N\widehat\Psi_N(\widehat\beta)=0,
 \qquad
 M_N(\beta)=\Pn(r_{T,\beta}HT^\top).
\]
The integrable envelope gives uniform convergence of $M_N$ and its derivatives near $\beta_0$. The source covariate CLT and the independent target-summary CLT also give $\widehat\Psi_N(\beta_0)=O_p(N^{-1/2})$. Expanding the first-order condition around $\beta_0$ therefore yields
\[
 \{M_0^\top WM_0+o_p(1)\}(\widehat\beta-\beta_0)
 =-M_0^\top W\widehat\Psi_N(\beta_0)+o_p(N^{-1/2}).
\]
Here, the additional derivative term involving $M_N$ vanishes because it multiplies $\widehat\Psi_N(\beta)$, which tends uniformly to zero along the segment between $\beta_0$ and $\widehat\beta$. Full column rank makes $M_0^\top WM_0$ invertible. Solving the expansion gives the root-$N$ rate and, using $\widehat\Psi_N(\beta_0)=\Pn rH-\bar\eta-C_h(\widehat\eta-\eta)$, establishes~\eqref{eq:B_gmm_expansion}. Independence makes the source and target covariance contributions additive.
\end{proof}

This GMM estimator generally balances the moments only approximately, including the normalization moment, and therefore differs from exact calibration in equation~(\ref{eq:maic_calibration}). Alternatively, one can normalize the weights first and apply GMM to the remaining moments. Differentiating the normalized moment function $\Pn(e^{\alpha^\top t}h)/\Pn e^{\alpha^\top t}$ then gives source contribution $r(h-\eta)$ and Jacobian $\Cov_0(h,t)$, while the target contribution is $\widehat\eta-\eta$. The same argument applies under the corresponding rank, separation and integrability conditions. These results assume correct specification and do not establish a variance ordering for the final outcome estimators. Under misspecification, the GMM probability limit can depend on $W$, and the expansion above need not apply.

\subsection{Robustness to a misspecified density-ratio model}\label{app:robustness}

\begin{sproposition}[Outcome-span consistency]\label{prop:outcome_span}
Assume Condition~\ref{ass:source_design}, $\widehat\eta\to_p\eta$, and exact sample calibration $\Pn(\widehat rH)=\widehat{\bar\eta}$ with probability tending to one. Suppose the fitted weights approach a deterministic finite function $r^\dagger(L)\ge0$, which may differ from the true density ratio $r$, under the following conditions:
\begin{gather}
 \E_1[r^\dagger\{1+\|H\|+|Y(1,1)|+|Y(2,1)|\}]<\infty,\label{eq:B_robust_moments}\\
 \Pn\bigl[|\widehat r-r^\dagger|\{1+\|H\|+|Y(1,1)|+|Y(2,1)|\}\bigr]=o_p(1).\label{eq:B_weight_replacement}
\end{gather}
Then the limiting weights reproduce the target moments, $\E_1(r^\dagger H)=\bar\eta$, and, for $x=1,2$,
\[
 \widehat\nu_x^{\mathrm{MAIC}}\to_p\E_1(r^\dagger m_x),\qquad
 \widehat\nu_1^{\mathrm{MAIC}}-\widehat\nu_2^{\mathrm{MAIC}}
 \to_p\E_1\{r^\dagger(m_1-m_2)\}.
\]
The arm mean is therefore consistent for $\nu_x$ if either $r^\dagger=r$ or $m_x$ is a linear combination of the functions in $H$. For consistency of the contrast $\delta_{12}$, it is sufficient that either $r^\dagger=r$ or $m_1-m_2$ is such a linear combination, even if neither arm regression is individually in $\operatorname{span}(H)$.
\end{sproposition}

\begin{proof}
Condition~\eqref{eq:B_weight_replacement} allows us to replace the fitted weights in the calibration equations:
\[
 \Pn(r^\dagger H)
 =\Pn(\widehat rH)+o_p(1)
 =\widehat{\bar\eta}+o_p(1)
 \to_p\bar\eta.
\]
By integrability and the iid law of large numbers, the left-hand side also converges to $\E_1(r^\dagger H)$. Hence $\E_1(r^\dagger H)=\bar\eta$, including $\E_1r^\dagger=1$.

Since $I_x/\pi_x\leq\epsilon^{-1}$, condition~\eqref{eq:B_weight_replacement} also makes the change from $\widehat r$ to $r^\dagger$ negligible in each arm's weighted numerator and denominator. Applying Lemma~\ref{lem:assignment_lln} to $r^\dagger$ and $r^\dagger Y(x,1)$ gives
\[
 \Pn(\widehat rI_x/\pi_x)\to_p1,\qquad
 \Pn(\widehat rI_xY/\pi_x)
 \to_p\E_1\{r^\dagger Y(x,1)\}
 =\E_1(r^\dagger m_x).
\]
Taking ratios and then their difference proves the stated limits.

If $r^\dagger=r$, change of measure gives the desired means. If instead $m_x=\gamma_x^\top H$, the limiting balance equations give
\[
 \E_1(r^\dagger m_x)
 =\gamma_x^\top\bar\eta
 =\E_0m_x
 =\nu_x.
\]
When only $m_1-m_2=\gamma_{12}^\top H$, the same calculation gives the correct contrast without requiring either arm mean to be consistently estimated. Under the corresponding transport assumptions in Proposition~\ref{prop:identification}, consistent target arm releases and continuity of $g$ then give consistency of the unanchored effect when $\nu_1$ is consistently estimated, and of the anchored effect when $\delta_{12}$ is consistently estimated.
\end{proof}

For a finite-dimensional tilt, condition~\eqref{eq:B_weight_replacement} follows if $\widehat\beta\to_p\beta^\dagger$ and the tilt, multiplied by the bracketed term in that condition, has an integrable envelope near $\beta^\dagger$. Continuity and the iid law of large numbers then justify replacing $\widehat r$ by $r^\dagger=r_{\beta^\dagger}$.

This robustness to density-ratio misspecification parallels \citet[Theorem~1]{supp-zhao2017entropy}. Here the argument accommodates transport to a target population, dependent treatment assignments, and separate arm denominators. It also shows that consistency of a contrast requires less than consistency of both arm means. Persistent calibration errors, as can occur under misspecified GMM, may leave bias even when the relevant outcome function belongs to $\operatorname{span}(H)$. These results establish consistency alone, without implying a $\sqrt N$ rate or efficiency.

\section{Control Variates and Population-MAIC}\label{app:revised:C}

\subsection{Complete statement and proof of Lemma~\ref{lem:oracle_augmentation} in the main text}\label{app:oracle_augmentation}

\begin{slemma}[Oracle augmentation]\label{lem:oracle_complete}
For any finite $N$, assume the iid source sampling, kernel restriction and marginal assignment probabilities specified in Condition~\ref{ass:source_design}, with $\epsilon\leq\pi_x(g)\leq1-\epsilon$. Suppose consistency, covariate overlap $Q_0\ll Q_1$, and $r=dQ_0/dQ_1$. Fix $x\in\{1,2\}$ and a fixed measurable augmentation function $a_x$ satisfying
\[
 \E_1[\{rY(x,1)\}^2]<\infty,
 \qquad
 \E_1[(ra_x)^2]<\infty.
\]
Define $m_x(l)=\E_1\{Y(x,1)\mid L=l\}$ wherever $r(l)>0$, and set $m_x(l)=0$ otherwise. Let $\nu_x=\E_1\{rY(x,1)\}$ and
\[
 U_{xi}(a_x)
 =r(L_i)\left[
 \frac{I_{xi}}{\pi_x(G_i)}\{Y_i-a_x(L_i)\}
 +a_x(L_i)\right],
 \qquad
 \overline U_x(a_x)=N^{-1}\sum_iU_{xi}(a_x).
\]
Then $\E_{\mathbb P_{1,N}}\overline U_x(a_x)=\nu_x$ and
\begin{equation}\label{eq:C_oracle_gap}
 \Var_{\mathbb P_{1,N}}\{\overline U_x(a_x)\}
 =
 \Var_{\mathbb P_{1,N}}\{\overline U_x(m_x)\}
 +
 \E_{\mathbb P_{1,N}}
 [\{\overline U_x(a_x)-\overline U_x(m_x)\}^2].
\end{equation}
Thus $m_x$ minimizes the variance among all fixed augmentation functions satisfying the stated moment conditions.

To express the variance difference in terms of the randomization design, let
$d_i=r(L_i)\{a_x(L_i)-m_x(L_i)\}$, $d=(d_1,\ldots,d_N)^\top$, and
\[
 \Gamma_{x,ij}
 =\Cov_R\left\{
 \frac{I_{xi}}{\pi_x(G_i)},
 \frac{I_{xj}}{\pi_x(G_j)}
 \,\middle|\,\mathbf L,D\right\}.
\]
The variance difference is $N^{-2}\E(d^\top\Gamma_xd)$.
It is zero if and only if $\Gamma_xd=0$ for almost every source covariate sample. Equivalently, conditional on such a sample, the randomization gives
\[
 \sum_i\left\{\frac{I_{xi}}{\pi_x(G_i)}-1\right\}d_i=0
\]
with probability one.
\end{slemma}

\begin{proof}
Given the complete source rows, $\E_R(I_{xi}/\pi_x(G_i)\mid\mathbf W,D)=1$. Consistency therefore gives
\[
\begin{aligned}
 \E_R\{U_{xi}(a_x)\mid\mathbf W,D\}
 &=r(L_i)\{Y_i(x,1)-a_x(L_i)+a_x(L_i)\}\\
 &=r(L_i)Y_i(x,1).
\end{aligned}
\]
Averaging over the source sampling distribution proves unbiasedness,
\[
\begin{aligned}
 \E_{\mathbb P_{1,N}}\overline U_x(a_x)
 &=
 \frac1N\sum_i
 \E_{P_1^{\otimes N}}
 \left[\E_R\{U_{xi}(a_x)\mid\mathbf W,D\}\right]\\
 &=\frac1N\sum_i\E_1\{rY(x,1)\}
 =\nu_x.
\end{aligned}
\]

We first check that the variances used below are finite.
Since $rm_x=\E_1\{rY(x,1)\mid L\}$, conditional Jensen's inequality gives
\[
 (rm_x)^2
 \leq \E_1[\{rY(x,1)\}^2\mid L],
 \qquad
 \E_1[(rm_x)^2]
 \leq \E_1[\{rY(x,1)\}^2]<\infty.
\]
Also, $I_x/\pi_x\leq\epsilon^{-1}$ and
$|1-I_x/\pi_x|\leq\epsilon^{-1}$. Writing
$U_x(a_x)=rI_xY(x,1)/\pi_x+r(1-I_x/\pi_x)a_x$ therefore yields
\[
 \E\{U_{xi}(a_x)^2\}
 \leq
 \frac{2}{\epsilon^2}
 \left\{\E_1[\{rY(x,1)\}^2]+\E_1[(ra_x)^2]\right\}
 <\infty.
\]
The same bound applies with $a_x=m_x$.

Separate the oracle estimator into its conditional-mean and residual as
\[
 \overline U_x(m_x)=M_N+Z_N,
 \qquad
 M_N=\Pn(rm_x),
 \qquad
 Z_N=\Pn\{rI_x(Y(x,1)-m_x)/\pi_x\}.
\]
The change produced by using $a_x$ instead of $m_x$ is
\[
 T_N
 :=\overline U_x(a_x)-\overline U_x(m_x)
 =-\frac1N\sum_i
 \left\{\frac{I_{xi}}{\pi_x(G_i)}-1\right\}d_i.
\]
Here $M_N$ depends only on the covariates, while $T_N$ depends only on the covariates and assignments. Conditional on $\mathbf L,D$, the coefficients $d_i$ are fixed and each $I_{xi}/\pi_x(G_i)$ has mean one. Hence
\[
 \E_R(T_N\mid\mathbf L,D)=0,
 \qquad
 \E(M_NT_N)
 =\E\{M_N\E_R(T_N\mid\mathbf L,D)\}=0.
\]
In particular, $\E T_N=0$. Next condition on both the covariates and assignments.
Lemma~\ref{lem:conditional_rows} gives
\[
 \E\left[
 r(L_i)\{Y_i(x,1)-m_x(L_i)\}
 \,\middle|\,\mathbf L,\mathbf X,D
 \right]=0.
\]
Consequently,
\[
 \E(Z_N\mid\mathbf L,\mathbf X,D)=0,
 \qquad
 \E(Z_NT_N)
 =\E\{T_N\E(Z_N\mid\mathbf L,\mathbf X,D)\}=0,
\]
because $T_N$ is fixed under this conditioning.
These calculations apply to the full sample sums, including when assignments are dependent. Together they imply
$\Cov\{\overline U_x(m_x),T_N\}=0$. Thus
\[
\begin{aligned}
 \Var\{\overline U_x(a_x)\}
 &=
 \Var\{\overline U_x(m_x)\}
 +\Var(T_N)
 +2\Cov\{\overline U_x(m_x),T_N\}\\
 &=
 \Var\{\overline U_x(m_x)\}+\E(T_N^2),
\end{aligned}
\]
which proves~\eqref{eq:C_oracle_gap}.

Conditional on $\mathbf L,D$, $T_N$ is a linear combination of the assignment indicators with fixed coefficients. Since its conditional mean is zero,
\[
\begin{aligned}
 \E(T_N^2\mid\mathbf L,D)
 &=\Var_R(T_N\mid\mathbf L,D)\\
 &=\frac1{N^2}\sum_{i,j}d_i\Gamma_{x,ij}d_j
 =\frac1{N^2}d^\top\Gamma_xd.
\end{aligned}
\]
Taking expectations gives
\[
 \E(T_N^2)=N^{-2}\E(d^\top\Gamma_xd).
\]
Since $d^\top\Gamma_xd=N^2\Var_R(T_N\mid\mathbf L,D)\geq0$, its expectation is zero if and only if the conditional variance is zero for almost every covariate sample. In that case, $T_N$ does not vary with the treatment assignments and has zero conditional covariance with each $I_{xj}/\pi_x(G_j)$. From the definition of $T_N$,
\[
 \Cov_R\left\{\frac{I_{xj}}{\pi_x(G_j)},T_N
 \,\middle|\,\mathbf L,D\right\}
 =-\frac1N(\Gamma_xd)_j.
\]
Thus zero conditional variance implies $\Gamma_xd=0$. Conversely, $\Gamma_xd=0$ immediately gives $d^\top\Gamma_xd=0$. Finally, because $\E_R(T_N\mid\mathbf L,D)=0$, its constant value must be zero. Equality of the two variances therefore means that the randomization cancels the augmentation difference exactly, with conditional probability one.
\end{proof}

\paragraph{Examples of the equality condition.}
The following examples illustrate how the randomization design determines whether an augmentation has the same variance as the oracle. Write
$T_N=\overline U_x(a_x)-\overline U_x(m_x)$.

Under Bernoulli randomization, conditional independence gives
$\Gamma_{x,ij}=0$ for $i\ne j$, while
\[
 \Gamma_{x,ii}
 =\frac{\pi_x(G_i)\{1-\pi_x(G_i)\}}{\pi_x(G_i)^2}
 =\frac{1-\pi_x(G_i)}{\pi_x(G_i)}.
\]
Therefore, by iid source sampling,
\[
 \E(T_N^2)
 =\frac1{N^2}\sum_i
 \E\left[\frac{1-\pi_x(G_i)}{\pi_x(G_i)}d_i^2\right]
 =\frac1N\E_1\left[
 \frac{1-\pi_x(G)}{\pi_x(G)}r^2(a_x-m_x)^2
 \right].
\]
The multiplier is strictly positive, so equality of the variances requires $r(a_x-m_x)=0$ almost surely.

For a completed permuted block $B$ within stratum $g$, the treatment count is fixed at $n_x(B)=\pi_x(g)|B|$. If $d_i=c$ throughout that block, its contribution to $T_N$ is zero because
\[
 \sum_{i\in B}
 \left\{\frac{I_{xi}}{\pi_x(g)}-1\right\}d_i
 =
 c\left\{\frac{n_x(B)}{\pi_x(g)}-|B|\right\}
 =0.
\]
With uniformly permuted assignments, the sum is zero for every allocation if and only if all $d_i$ within the completed block are equal. To see this, compare two allocations that exchange the treatments of two participants: the sum can remain unchanged only if their $d_i$ values agree. In an incomplete final block, treatment counts can still vary, so its covariance contribution must be retained in $\Gamma_x$.

\subsection{Linear T-MAIC and population-membership control variates}\label{app:pmaic}

Let $\gamma_x$ be any coefficient, possibly estimated from the data, and consider the linear augmentation $\widehat a_x(l)=\gamma_x^\top H(l)$. Exact calibration makes its weighted source mean equal to $\gamma_x^\top\widehat{\bar\eta}$. Thus, whenever the calibration solution is finite and the arm denominator is positive, T-MAIC in equation~(\ref{eq:tmaic_hajek}) becomes
\begin{equation}\label{eq:C_pmaic}
 \widehat\nu_x^{\mathrm P}(\gamma_x)=\frac{\sum_i\widehat r_iI_{xi}\{Y_i-\gamma_x^\top H_i\}/\pi_x(G_i)}{\sum_i\widehat r_iI_{xi}/\pi_x(G_i)}+\gamma_x^\top\widehat{\bar\eta}.
\end{equation}
This is the arm-normalized P-MAIC estimator. Equivalently, P-MAIC subtracts from H\'ajek MAIC the adjustment
\[
 \gamma_x^\top\left\{\frac{\sum_i\widehat r_iI_{xi}H_i/\pi_x(G_i)}{\sum_i\widehat r_iI_{xi}/\pi_x(G_i)}-\widehat{\bar\eta}\right\},
\]
which corrects the remaining covariate imbalance within arm $x$. Setting $\gamma_x=0$ recovers H\'ajek MAIC. Changing the intercept of the augmentation leaves the estimate unchanged, because the same constant is subtracted in the first term of~\eqref{eq:C_pmaic} and added back in the second. Calibration sets the total weight across all source participants to $N$. The denominator in~\eqref{eq:C_pmaic}, however, sums the weights $\widehat r_i/\pi_x(G_i)$ among participants assigned to arm $x$, and this sum does not generally equal $N$.

\paragraph{Population-membership interpretation.} To derive the adjustment from population membership, consider an auxiliary mixture of the source and target populations. Let $S\in\{0,1\}$ indicate population membership, with $\Pr(S=s)=\tau_s>0$, $\tau_0+\tau_1=1$, and $L\mid S=s\sim Q_s$. These mixture probabilities are arbitrary and can differ from the sampling fractions $\kappa_s$. Bayes' rule gives
\[
 \frac{\Pr(S=0\mid L)}{\Pr(S=1\mid L)}=\frac{\tau_0}{\tau_1}r(L).
\]
Within the source component, the marginal probability of treatment $x$ is $\pi_x(G)$. For a fixed $\gamma_x$, the two terms in braces below have the same conditional expectation given $L$, so
\[
 V_x=\left\{\frac{Sr(L)I_x}{\tau_1\pi_x(G)}-\frac{1-S}{\tau_0}\right\}\gamma_x^\top H(L)
\]
has conditional mean zero. Subtracting $V_x$ from $SrI_xY/(\tau_1\pi_x)$ therefore leaves its expectation unchanged and yields
\[
 \nu_x=\E_\pi\{rI_x(Y-\gamma_x^\top H)/\pi_x\}+\gamma_x^\top\bar\eta.
\]
To estimate this expression, we need only the source IPD and the released target means. Within arm $x$, we average the residuals $Y_i-\gamma_x^\top H_i$ using weights $\widehat r_i/\pi_x(G_i)$, dividing their weighted sum by the sum of these weights. Adding $\gamma_x^\top\widehat{\bar\eta}$ gives~\eqref{eq:C_pmaic}. As usual for H\'ajek estimators, the random denominator means that exact finite-sample unbiasedness is not guaranteed.

\paragraph{Estimating the coefficient from source data.} We can estimate $\gamma_x$ using the source IPD and the calibration weights, which depend on the released target means. Under Conditions~\ref{ass:source_design} and~\ref{ass:calibration_regular}, suppose additionally that
\[
 \E_1\sup_{\beta\in\mathcal B}r_\beta\{\|H\|^2+\|H\|(|Y(1,1)|+|Y(2,1)|)\}<\infty.
\]
Define $\widehat J=\Pn(\widehat rHH^\top)$ and $\widehat M_x=\Pn(\widehat rH I_xY/\pi_x)$. When $\widehat J$ is invertible, the coefficient estimate satisfies
\[
 \widehat\gamma_x=\widehat J^{-1}\widehat M_x\;\to_p\;\gamma_x^\star:=J^{-1}\E_1(rHm_x).
\]
If $\widehat J$ is singular, the inverse formula is unavailable, and we may set $\widehat\gamma_x=0$ to define the estimator on those samples. Since $\widehat J\to_p J$ and $J$ is positive definite, the probability of this event tends to zero, so this convention does not affect the probability limit.

To justify the convergence, Proposition~\ref{prop:calibration_root} and the local envelope give $\widehat J\to_p J$ and allow $\widehat r$ to be replaced by $r$ in $\widehat M_x$ with an $o_p(1)$ error. Lemma~\ref{lem:assignment_lln} then gives $\widehat M_x\to_p\E_1(rHm_x)$, and continuity of inversion establishes the result.

By change of measure, $J=\E_0(HH^\top)$ and $\E_1(rHm_x)=\E_0(Hm_x)$. Hence, if $\E_0m_x^2<\infty$, $\gamma_x^\star$ minimizes $\E_0[(m_x-\gamma^\top H)^2]$. Thus, $\gamma_x^{\star\top}H$ is the best linear approximation to the source regression $m_x$ in mean squared error under the target covariate distribution. This approximation property does not by itself establish that the coefficient minimizes the variance of P-MAIC.

For asymptotic inference, P-MAIC is T-MAIC with the estimated augmentation $\widehat a_x(l)=\widehat\gamma_x^\top H(l)$. Web Appendix~\ref{app:replacement} gives sufficient conditions under which this fitted augmentation can be replaced by its limit $a_x(l)=\gamma_x^{\star\top}H(l)$ in the first-order expansion.

\section{Expansion, Augmentation Fitting and Randomization Universality}\label{app:revised:D}

\subsection{Calibration and fixed-augmentation expansion}\label{app:expansion}

Write $N=n_1$, $\Pn f=N^{-1}\sum_{i=1}^Nf_i$, $\bar\eta=(1,\eta^\top)^\top$, $C_h=(0,I_{K_h})^\top$, and $e_0=(1,0,\ldots,0)^\top$. For a complete-row function $z$, define $\mathbb G_Nz=\sqrt N(\Pn z-\E_1z)$ and the assignment process
\[
 \mathcal A_{N,x}(z)=N^{-1/2}\sum_i\{I_{1xi}/\pi_x(G_i)-1\}z_i.
\]
For a random fitted function these expressions denote its actual evaluated sums, without asserting conditional zero mean. We suppress source subscripts on $L_i,G_i,X_i,Y_i$. Throughout this appendix, Conditions~\ref{ass:source_design} and~\ref{ass:target_release} hold, the density ratio is correctly specified, and all dimensions and the number of strata are fixed. The results also cover exactly known target quantities, in which case there is no target estimation error and the corresponding term in the expansion is zero.

\begin{sassumption}[Calibration and fixed-row moments]\label{cond:D-moments}
The selected finite calibration solution exists with probability tending to one and satisfies $\widehat\beta\to_p\beta_0$, as ensured by Proposition~\ref{prop:calibration_root}. The matrix $J=\E_1(rHH^\top)$ is nonsingular and $\E_1\|rH\|^2<\infty$. For the deterministic augmentation limits $a_1,a_2$, put $F_a=1+|Y(1,1)|+|Y(2,1)|+|a_1(L)|+|a_2(L)|$. There is a compact convex neighborhood $\mathcal B$ of $\beta_0$, with $\beta_0$ in its interior, such that
\begin{equation}\label{eq:D-moments}
 \E_1(r^2F_a^2)<\infty,
 \qquad
 \E_1\!\left[\sup_{\beta\in\mathcal B}r(L;\beta)(1+\|H(L)\|^2)F_a\right]<\infty.
\end{equation}
\end{sassumption}

\begin{slemma}[Calibration expansion]\label{lem:D-calibration}
Under Condition~\ref{cond:D-moments},
\begin{equation}\label{eq:D-beta}
 \sqrt N(\widehat\beta-\beta_0)
 =J^{-1}\{C_h\sqrt N(\widehat\eta-\eta)-\mathbb G_N(rH)\}+o_p(1).
\end{equation}
Moreover $Je_0=\bar\eta$, $\bar\eta^\top J^{-1}=e_0^\top$, $B_x\bar\eta=\nu_x$, and $B_h=BC_h$, where $B_x=\E_1\{rY(x,1)H^\top\}J^{-1}$.
\end{slemma}
\begin{proof}
Since $\widehat\beta\to_p\beta_0$ and $\mathcal B$ is a convex neighborhood of $\beta_0$, the segment joining $\beta_0$ and $\widehat\beta$ lies in $\mathcal B$ with probability tending to one. On this event, Taylor expansion of the calibration equation $\Pn(r_{\widehat\beta}H)=\widehat{\bar\eta}$ gives
\[
 0=\Pn(rH)-\bar\eta-C_h(\widehat\eta-\eta)+\widetilde J_N(\widehat\beta-\beta_0),
 \qquad
 \widetilde J_N=\int_0^1\Pn[r_{\beta_0+t(\widehat\beta-\beta_0)}HH^\top]\,dt.
\]
Continuity in $\beta$ and the integrable local envelope give a uniform law of large numbers for $\Pn(r_\beta HH^\top)$ on $\mathcal B$. Together with $\widehat\beta\to_p\beta_0$, this implies $\widetilde J_N\to_p J$. Since $J$ is nonsingular, $\widetilde J_N^{-1}=J^{-1}+o_p(1)$. Rearranging the calibration equation and multiplying by $\sqrt N$ therefore yields
\[
 \sqrt N(\widehat\beta-\beta_0)
 =\widetilde J_N^{-1}\{C_h\sqrt N(\widehat\eta-\eta)-\mathbb G_N(rH)\}
 =O_p(1),
\]
where the last equality follows because both terms in braces are $O_p(1)$ by the source and target central limit theorems. Replacing $\widetilde J_N^{-1}$ by $J^{-1}$ changes the expression by $o_p(1)O_p(1)=o_p(1)$, proving~\eqref{eq:D-beta}.

For the remaining identities, $H^\top e_0=1$ gives $Je_0=\E_1[rH(H^\top e_0)]=\bar\eta$. Hence $J^{-1}\bar\eta=e_0$ and, by symmetry of $J$, $\bar\eta^\top J^{-1}=e_0^\top$. Consequently,
\[
 B_x\bar\eta=\E_1\{rY(x,1)H^\top\}e_0=\E_1\{rY(x,1)\}=\nu_x.
\]
Finally, multiplication by $C_h$ selects the columns of $B$ corresponding to $h$, giving $B_h=BC_h$. The expansion uses the same estimating-equation argument as \citet*[Theorem~2.1 and Appendix~D.1]{supp-cheng2020statistical} for MAIC with estimated target means, retaining the intercept in $\beta$ here.
\end{proof}

\begin{slemma}[Complete statement of Lemma~\ref{lem:tmaic_first_order_expansion} in the main text]\label{thm:D-main-expansion}
Assume the common sampling, design and target conditions and Condition~\ref{cond:D-moments}. For each arm, let $a_x$ be a fixed augmentation function and suppose that its fitted counterpart $\widehat a_x$ satisfies criterion~\eqref{eq:D-replacement-criterion}. The regimes in Sections~\ref{app:replacement} and~\ref{app:cross_fitting} provide sufficient conditions.

Write $\widehat{\boldsymbol\nu}^{\mathrm H}(\boldsymbol a)$ for the estimator using the same fitted weights and the fixed functions $a_x$. With $b_x=\E_1[r\{Y(x,1)-a_x(L)\}]$, the estimator in main equation~(\ref{eq:tmaic_hajek}) satisfies
\begin{align}
 \widehat{\boldsymbol\nu}^{\mathrm H}
 -\widehat{\boldsymbol\nu}^{\mathrm H}(\boldsymbol a)
 &=o_p(N^{-1/2}),
 \label{eq:D-main-replacement}\\
 \widehat{\boldsymbol\nu}^{\mathrm H}-\boldsymbol\nu
 &=\Pn\boldsymbol\varphi^{\mathrm H}(\boldsymbol a)
   +B_h(\widehat\eta-\eta)+o_p(N^{-1/2}),
 \label{eq:D-main-expansion}\\
 \varphi_x^{\mathrm H}(O;a_x)
 &=r(L)\left[
 \frac{\1(X=x)}{\pi_x(G)}\{Y-a_x(L)-b_x\}
 +a_x(L)+b_x-B_xH(L)
 \right].
 \label{eq:D-observed-row}
\end{align}
\end{slemma}

\begin{proof}
We work on the event that a finite calibration solution exists and both treatment arms are nonempty. Its probability tends to one by Condition~\ref{cond:D-moments} and Lemma~\ref{lem:assignment_lln}. Defining the estimator arbitrarily at a fixed value outside this event does not affect the expansions in probability.

\emph{1. Fixed augmentations and true weights.}
Keep $a_x$ fixed and define
\[
 \begin{aligned}
 N_x(\beta)&=\Pn\{r_\beta I_x(Y-a_x)/\pi_x\},
 &D_x(\beta)&=\Pn(r_\beta I_x/\pi_x),\\
 A_x(\beta)&=\Pn(r_\beta a_x),
 &R(\beta)&=\Pn r_\beta.
 \end{aligned}
\]
Consider
\[
 T_x(\beta)=\frac{N_x(\beta)}{D_x(\beta)}
            +\frac{A_x(\beta)}{R(\beta)}.
\]
At $\widehat\beta$, the intercept calibration equation gives $R(\widehat\beta)=1$, so $T_x(\widehat\beta)=\widehat\nu_x^{\mathrm H}(a_x)$. We retain the second denominator because $R(\beta_0)=\Pn r$ need not equal one in a realized sample.

Put $\alpha_x=\E_1(ra_x)$, so that $b_x+\alpha_x=\nu_x$. Using $I_{xi}Y_i=I_{xi}Y_i(x,1)$, the definitions of $\mathbb G_N$ and $\mathcal A_{N,x}$ give
\[
 \begin{aligned}
 \sqrt N\{N_x(\beta_0)-b_x\}
 &=\mathbb G_N\{r(Y(x,1)-a_x)\}
   +\mathcal A_{N,x}\{r(Y(x,1)-a_x)\},\\
 \sqrt N\{D_x(\beta_0)-1\}
 &=\mathbb G_Nr+\mathcal A_{N,x}(r),\\
 \sqrt N\{A_x(\beta_0)-\alpha_x\}
 &=\mathbb G_N(ra_x),\\
 \sqrt N\{R(\beta_0)-1\}
 &=\mathbb G_Nr.
 \end{aligned}
\]
Each right-hand side is $O_p(1)$: the $\mathcal A_{N,x}$ terms are controlled by Lemma~\ref{lem:assignment_lln}, and the $\mathbb G_N$ terms by the iid source sampling and second moments in Condition~\ref{cond:D-moments}. Thus the four quantities converge to $(b_x,1,\alpha_x,1)$, with errors of order $O_p(N^{-1/2})$.

Expanding the two ratios separately gives
\[
 \begin{aligned}
 \sqrt N\left\{\frac{N_x(\beta_0)}{D_x(\beta_0)}-b_x\right\}
 &=\sqrt N\{N_x(\beta_0)-b_x\}
   -b_x\sqrt N\{D_x(\beta_0)-1\}+o_p(1),\\
 \sqrt N\left\{\frac{A_x(\beta_0)}{R(\beta_0)}-\alpha_x\right\}
 &=\sqrt N\{A_x(\beta_0)-\alpha_x\}
   -\alpha_x\sqrt N\{R(\beta_0)-1\}+o_p(1).
 \end{aligned}
\]
The remainders are $o_p(1)$ because the second derivatives of the ratio map are bounded near denominators equal to one.

Substituting the four expressions above, the arm denominator contributes $-b_x\{\mathbb G_Nr+\mathcal A_{N,x}(r)\}$, and the full-source denominator contributes $-\alpha_x\mathbb G_Nr$. Since $b_x+\alpha_x=\nu_x$, collecting terms yields
\begin{equation}\label{eq:D-true-weight}
 \sqrt N\{T_x(\beta_0)-\nu_x\}
 =\mathbb G_N\{r(Y(x,1)-\nu_x)\}
  +\mathcal A_{N,x}[r\{Y(x,1)-a_x-b_x\}]
  +o_p(1).
\end{equation}

\emph{2. Effect of estimating the calibration weights.}
Lemma~\ref{lem:D-calibration} gives $\widehat\beta-\beta_0=O_p(N^{-1/2})$. To expand $T_x(\widehat\beta)$ around $T_x(\beta_0)$, we need its derivative along the segment joining these two coefficient vectors.

Write derivatives as row vectors. Lemma~\ref{lem:assignment_lln} and the iid law of large numbers give
\[
 \begin{aligned}
 \dot N_x(\beta_0)
 &\to_p \E_1[r\{Y(x,1)-a_x\}H^\top],\\
 \dot D_x(\beta_0)&\to_p\bar\eta^\top,\\
 \dot A_x(\beta_0)&\to_p\E_1(ra_xH^\top),\\
 \dot R(\beta_0)&\to_p\bar\eta^\top.
 \end{aligned}
\]
These limits also hold uniformly along the segment from $\beta_0$ to $\widehat\beta$. For example, the mean value theorem gives
\[
 \sup_{\beta\in[\beta_0,\widehat\beta]}
 \|\dot N_x(\beta)-\dot N_x(\beta_0)\|
 \leq
 \epsilon^{-1}\|\widehat\beta-\beta_0\|
 \Pn\left[
 \sup_{\gamma\in\mathcal B}
 r_\gamma\|H\|^2F_a
 \right]
 =o_p(1).
\]
The empirical average on the right is $O_p(1)$ by~\eqref{eq:D-moments}. The other derivatives satisfy the same type of bound. Bounds on the first derivatives likewise show that $N_x,D_x,A_x,R$ retain their respective limits along this segment.

Differentiating both ratios,
\[
 \dot T_x(\beta)
 =\frac{\dot N_x(\beta)}{D_x(\beta)}
  -\frac{N_x(\beta)\dot D_x(\beta)}{D_x(\beta)^2}
  +\frac{\dot A_x(\beta)}{R(\beta)}
  -\frac{A_x(\beta)\dot R(\beta)}{R(\beta)^2}.
\]
Its limit along the segment is therefore
\[
 \begin{aligned}
 &\E_1[r\{Y(x,1)-a_x\}H^\top]
   -b_x\bar\eta^\top
   +\E_1(ra_xH^\top)
   -\alpha_x\bar\eta^\top\\
 &\qquad=\E_1\{rY(x,1)H^\top\}
          -\nu_x\bar\eta^\top.
 \end{aligned}
\]
This displays the cancellation of the terms involving $a_x$.

Taylor expansion along the segment, followed by the calibration expansion~\eqref{eq:D-beta}, now gives
\[
 \begin{aligned}
 \sqrt N\{T_x(\widehat\beta)-T_x(\beta_0)\}
 &=
 \left[\E_1\{rY(x,1)H^\top\}
       -\nu_x\bar\eta^\top\right]
 \sqrt N(\widehat\beta-\beta_0)+o_p(1)\\
 &=(B_x-\nu_xe_0^\top)
 \left\{
 C_h\sqrt N(\widehat\eta-\eta)
 -\mathbb G_N(rH)
 \right\}+o_p(1),
 \end{aligned}
\]
where we used
$B_x=\E_1\{rY(x,1)H^\top\}J^{-1}$
and $\bar\eta^\top J^{-1}=e_0^\top$.

Add this expression to~\eqref{eq:D-true-weight}. Since $e_0^\top C_h=0$, the target contribution is $B_xC_h\sqrt N(\widehat\eta-\eta)$. For the source contribution,
\[
 \begin{aligned}
 &\mathbb G_N\{r(Y(x,1)-\nu_x)\}
 -(B_x-\nu_xe_0^\top)\mathbb G_N(rH)\\
 &\qquad=\mathbb G_N\{r(Y(x,1)-B_xH)\}\\
 &\qquad=\frac1{\sqrt N}\sum_i
 r_i\{Y_i(x,1)-B_xH_i\}.
 \end{aligned}
\]
The last equality uses
$\E_1\{r(Y(x,1)-B_xH)\}=\nu_x-B_x\bar\eta=0$.
Finally, for each participant,
\[
 \begin{aligned}
 &r_i\{Y_i(x,1)-B_xH_i\}
 +\left(\frac{I_{xi}}{\pi_x(G_i)}-1\right)
  r_i\{Y_i(x,1)-a_x(L_i)-b_x\}\\
 &\qquad=
 r_i\left[
 \frac{I_{xi}}{\pi_x(G_i)}
 \{Y_i-a_x(L_i)-b_x\}
 +a_x(L_i)+b_x-B_xH_i
 \right]\\
 &\qquad=\varphi_x^{\mathrm H}(O_i;a_x).
 \end{aligned}
\]
We have therefore proved the fixed-augmentation expansion
\[
 \widehat\nu_x^{\mathrm H}(a_x)-\nu_x
 =\Pn\varphi_x^{\mathrm H}(a_x)
  +B_xC_h(\widehat\eta-\eta)
  +o_p(N^{-1/2}).
\]

\emph{3. Replacing the fixed augmentations by their fitted counterparts.}
This last step requires control of the fitted arm denominator $\widehat D_x=D_x(\widehat\beta)$. The derivatives of $D_x$ and $R$ both converge to $\bar\eta^\top$ along the segment considered above. Their difference consequently converges to zero. Since $R(\widehat\beta)=1$ and $\widehat\beta-\beta_0=O_p(N^{-1/2})$,
\begin{equation}\label{eq:D-denominator}
 \begin{aligned}
 \widehat D_x-1
 &=D_x(\widehat\beta)-R(\widehat\beta)\\
 &=D_x(\beta_0)-R(\beta_0)+o_p(N^{-1/2})\\
 &=N^{-1/2}\mathcal A_{N,x}(r)+o_p(N^{-1/2}).
 \end{aligned}
\end{equation}
In particular, $\widehat D_x-1=O_p(N^{-1/2})$.

Put $d_x=\widehat a_x-a_x$. The exact identity in Lemma~\ref{lem:D-replacement} gives
\[
 \begin{aligned}
 \sqrt N\{
 \widehat\nu_x^{\mathrm H}
 -\widehat\nu_x^{\mathrm H}(a_x)\}
 &=-\widehat D_x^{-1}
   \mathcal A_{N,x}(\widehat r d_x)\\
 &\quad+
 \frac{\sqrt N(\widehat D_x-1)}{\widehat D_x}
 \Pn(\widehat r d_x).
 \end{aligned}
\]
Both terms are $o_p(1)$ by criterion~\eqref{eq:D-replacement-criterion}, because $\widehat D_x^{-1}\to_p1$ and $\sqrt N(\widehat D_x-1)=O_p(1)$. This proves~\eqref{eq:D-main-replacement}. Combining it with the fixed-augmentation expansion for each arm, and using $B_h=BC_h$, proves~\eqref{eq:D-main-expansion}.
\end{proof}

\subsection{Augmentation replacement: parametric and full-sample fitting}\label{app:replacement}

\begin{slemma}[Exact replacement identity]\label{lem:D-replacement}
Let $d_x=\widehat a_x-a_x$ and retain the same fitted calibration weights in both estimators. On the positive-denominator event,
\begin{equation}\label{eq:D-exact-replacement}
 \widehat\nu_x^{\mathrm H}(\widehat a_x)-\widehat\nu_x^{\mathrm H}(a_x)
 =-\widehat D_x^{-1}N^{-1/2}\mathcal A_{N,x}(\widehat r d_x)
  +\frac{\widehat D_x-1}{\widehat D_x}\Pn(\widehat r d_x).
\end{equation}
Consequently, under \eqref{eq:D-denominator}, sufficient replacement conditions are
\begin{equation}\label{eq:D-replacement-criterion}
 \mathcal A_{N,x}(\widehat r d_x)=o_p(1),\qquad
 \Pn(\widehat r d_x)=o_p(1).
\end{equation}
These formulas also hold for row-specific cross-fitted evaluations.
\end{slemma}
\begin{proof}
Since $\Pn\widehat r=1$, subtracting the two estimators gives
\[
 \widehat\nu_x^{\mathrm H}(\widehat a_x)
 -\widehat\nu_x^{\mathrm H}(a_x)
 =-\widehat D_x^{-1}\Pn(\widehat r I_xd_x/\pi_x)
  +\Pn(\widehat r d_x).
\]
Adding and subtracting $\widehat D_x^{-1}\Pn(\widehat r d_x)$ and using
\[
 \Pn\{\widehat r(I_x/\pi_x-1)d_x\}
 =N^{-1/2}\mathcal A_{N,x}(\widehat r d_x)
\]
proves~\eqref{eq:D-exact-replacement}.

By~\eqref{eq:D-denominator}, $\widehat D_x\to_p1$ and $\sqrt N(\widehat D_x-1)=O_p(1)$. Multiplying the identity by $\sqrt N$ therefore gives
\[
 \begin{aligned}
 \sqrt N\{
 \widehat\nu_x^{\mathrm H}(\widehat a_x)
 -\widehat\nu_x^{\mathrm H}(a_x)\}
 &=-\widehat D_x^{-1}\mathcal A_{N,x}(\widehat r d_x)\\
 &\quad+
 \frac{\sqrt N(\widehat D_x-1)}{\widehat D_x}
 \Pn(\widehat r d_x).
 \end{aligned}
\]
Under~\eqref{eq:D-replacement-criterion}, each term on the right is the product of an $O_p(1)$ factor and an $o_p(1)$ factor. Hence
\[
 \widehat\nu_x^{\mathrm H}(\widehat a_x)
 -\widehat\nu_x^{\mathrm H}(a_x)
 =o_p(N^{-1/2}).
\]
The same calculation applies to row-specific cross-fitted evaluations.
\end{proof}

\paragraph{Smooth parametric fitting.}
Suppose $a_x(L)=a_x(L;\gamma_x)$ and $\widehat a_x(L)=a_x(L;\widehat\gamma_x)$, where the parameter dimension is fixed and $\widehat\gamma_x-\gamma_x=O_p(N^{-1/2})$. Assume that $a_x(L;\gamma)$ is twice continuously differentiable in a convex neighborhood $\mathcal U_x$ of $\gamma_x$, with
\[
 \sup_{\gamma\in\mathcal U_x}
 \|\dot a_x(L;\gamma)\|\leq F_{1x}(L),
 \qquad
 \sup_{\gamma\in\mathcal U_x}
 \|\ddot a_x(L;\gamma)\|\leq F_{2x}(L).
\]
Here $\dot a_x$ and $\ddot a_x$ denote the gradient and Hessian with respect to $\gamma$. Require
\begin{equation}\label{eq:D-parametric-moments}
 \E_1(r^2F_{1x}^2)<\infty,
 \qquad
 \E_1\!\left[
 \sup_{\beta\in\mathcal B}
 r_\beta\{(1+\|H\|)F_{1x}+F_{2x}\}
 \right]<\infty.
\end{equation}
For a fit satisfying an estimating equation $\widehat\Psi_x(\widehat\gamma_x)=0$, the assumed parameter rate follows from consistency, $\widehat\Psi_x(\gamma_x)=O_p(N^{-1/2})$, and convergence of the integrated Jacobian between $\gamma_x$ and $\widehat\gamma_x$ to a nonsingular matrix, by Taylor expansion of the estimating equation.

We first verify the condition involving $\mathcal A_{N,x}$. Write $\dot a_x(L)=\dot a_x(L;\gamma_x)$. Taylor expansion gives
\[
 d_x(L)
 =\dot a_x(L)^\top(\widehat\gamma_x-\gamma_x)+R_x(L),
 \qquad
 |R_x(L)|
 \leq C\|\widehat\gamma_x-\gamma_x\|^2F_{2x}(L).
\]
To control the linear term, decompose
\[
 \mathcal A_{N,x}(\widehat r\dot a_x)
 =\mathcal A_{N,x}(r\dot a_x)
  +\mathcal A_{N,x}\{(\widehat r-r)\dot a_x\}.
\]
The first term is $O_p(1)$ by Lemma~\ref{lem:assignment_lln} and $\E_1(r^2F_{1x}^2)<\infty$. For the second term, the mean value theorem applied to $r_\beta$ gives
\[
 \left\|
 \mathcal A_{N,x}\{(\widehat r-r)\dot a_x\}
 \right\|
 \leq
 C\sqrt N\|\widehat\beta-\beta_0\|
 \Pn\left[
 \sup_{\beta\in\mathcal B}
 r_\beta\|H\|F_{1x}
 \right]
 =O_p(1).
\]
Here $\sqrt N(\widehat\beta-\beta_0)=O_p(1)$ by Lemma~\ref{lem:D-calibration}, and the empirical average is $O_p(1)$ by~\eqref{eq:D-parametric-moments}. Consequently,
\[
 (\widehat\gamma_x-\gamma_x)^\top
 \mathcal A_{N,x}(\widehat r\dot a_x)
 =O_p(N^{-1/2}).
\]
The Taylor remainder satisfies
\[
 \left|\mathcal A_{N,x}(\widehat rR_x)\right|
 \leq
 C\sqrt N\|\widehat\gamma_x-\gamma_x\|^2
 \Pn\left[
 \sup_{\beta\in\mathcal B}r_\beta F_{2x}
 \right]
 =O_p(N^{-1/2}).
\]
Combining the linear term and remainder therefore proves
$\mathcal A_{N,x}(\widehat r d_x)=o_p(1)$.

For the second replacement condition, the mean value theorem gives
$|d_x(L)|\leq\|\widehat\gamma_x-\gamma_x\|F_{1x}(L)$, and hence
\[
 \left|\Pn(\widehat r d_x)\right|
 \leq
 \|\widehat\gamma_x-\gamma_x\|
 \Pn\left[
 \sup_{\beta\in\mathcal B}r_\beta F_{1x}
 \right]
 =O_p(N^{-1/2})=o_p(1).
\]
Thus both conditions in~\eqref{eq:D-replacement-criterion} hold.

\paragraph{Weighted classes for full-sample fitting.}
Let $P_g$ denote the complete-row law conditional on $G=g$. Choose a deterministic pointwise measurable class $\mathcal K_x$ containing zero and
\[
 \{r_\beta(a-a_x):\beta\in\mathcal B, a\in\mathcal A_x\},
\]
where $\PP(\widehat a_x\in\mathcal A_x)\to1$. Require, for every $g$, that $\mathcal K_x$ is $P_g$-Donsker with a square-integrable envelope and that $\{f^2:f\in\mathcal K_x\}$ is $P_g$-Glivenko--Cantelli. Explicitly, the latter requirement is uniform convergence of empirical second moments to their $P_g$ values. Also require
\begin{equation}\label{eq:D-class-risk}
 \max_g\|\widehat r(\widehat a_x-a_x)\|_{P_g,2}=o_p(1),
\end{equation}
where the norm integrates a fresh stratum draw with the realized functions held fixed. For example, \eqref{eq:D-class-risk} follows from $\max_gP_g\{\omega^2(\widehat a_x-a_x)^2\}=o_p(1)$ if a deterministic $\omega$ dominates $\sup_{\beta\in\mathcal B}r_\beta$.

These conditions concern the weighted classes and the actual CAR process. For deterministic $f$, with $\mathbb G_{n_a(g),g}^{(a)}$ denoting the empirical process in arm--stratum cell $(a,g)$, the exact decomposition is
\begin{align}\label{eq:D-cell-process}
 \mathcal A_{N,x}(f)
 &=\sum_g\frac{n_x(g)-\pi_x(g)n(g)}{\pi_x(g)\sqrt N}\,P_gf\\
 &\quad+\sum_g\sum_{a=1}^2\{\1(a=x)/\pi_x(g)-1\}
       \sqrt{n_a(g)/N}\,\mathbb G_{n_a(g),g}^{(a)}f.\notag
\end{align}
Conditional on $(\mathbf X,\mathbf G,D)$, Lemma~\ref{lem:conditional_rows} makes each cell sample iid with law $P_g$, and its size diverges in probability. The Donsker local equicontinuity result of \citet[Lemma~19.24, p.~280]{supp-vanderVaart1998} therefore applies within each cell. More precisely, the supremum over the deterministic class restricted to $\max_g\|f\|_{P_g,2}\le\delta$ has a probability bound tending to zero as $\delta\downarrow0$. The bound is preserved by conditioning on the cell size and then removing that conditioning. It can consequently be evaluated at the fitted function even though that function uses the full sample. The finite number of cells and bounded coefficients control the second line of \eqref{eq:D-cell-process}, while root-$N$ imbalance and \eqref{eq:D-class-risk} control the first. This proves the first replacement condition. The corresponding cell decomposition of $\Pn f$ proves the second. The uniform law for the squared class gives $\Pn[\widehat r^2(\widehat a_x-a_x)^2]=o_p(1)$. Multiplying the class by a stratum indicator preserves all these conclusions. This conditional-cell step supplies the CAR adaptation. The analogous unweighted CAR argument appears in \citet[Theorem~1 and Supplementary Material, Sections~B.3 and~C.1]{supp-bannick2025general}.

\subsection{Individual-level cross-fitting}\label{app:cross_fitting}

Partition the participants into a fixed number $K$ of validation folds $\mathcal I_k$. Use independent common-probability labels with probabilities $q_k>0$, or a uniformly random partition with prescribed sizes $N_k/N\to q_k>0$, independent of both trials and the assignments. For fold $k$, $\mathcal T_k$ collects the information available to train and tune the augmentation model. This may include observations from the training folds, fold labels, independent target summaries, fixed design information, and random draws generated independently of the data. Validation covariates and outcomes, and any quantities computed from them, are excluded. In particular, calibration weights estimated from the full source sample cannot be used to train or tune the augmentation model. These weights may still be used in the final estimator. Otherwise, a procedure that supplies such information needs a separate stability argument. Write $d_{xk}=\widehat a_{x,-k}-a_x$ and evaluate $d_{xi}=d_{xk}(L_i)$ on fold $k$.

\begin{sassumption}[Weighted cross-fitting and local tilt stability]\label{cond:D-crossfit}
Conditional on the training information $\mathcal T_k$, treat $d_{xk}$ as a fixed function of $L$. All expectations below integrate over $Q_1(\cdot\mid G=g)$, the source covariate distribution within stratum $g$.

For each arm $x$, require the weighted mean squared error to vanish in every fold and stratum, i.e.
\begin{equation}\label{eq:D-crossfit-risk}
 \max_{k,g}
 \E_1\!\left[
 r^2(1+\|H\|^2)d_{xk}^2
 \mid G=g,\mathcal T_k
 \right]
 =o_p(1).
\end{equation}
To control the remainder from estimating the exponential weights, define, for every fixed $M>0$,
\[
 T_{N,M}(l)
 =\sqrt N\,r(l)\left\{
 e^{M\|H(l)\|/\sqrt N}
 -1-\frac{M\|H(l)\|}{\sqrt N}
 \right\},
\]
and assume
\begin{equation}\label{eq:D-crossfit-tilt}
 \max_{k,g}
 \E_1\!\left[
 T_{N,M}|d_{xk}|
 \mid G=g,\mathcal T_k
 \right]
 =o_p(1).
\end{equation}
The bound
\[
 0\leq T_{N,M}(l)
 \leq
 \frac{M^2}{2\sqrt N}\,
 r(l)\|H(l)\|^2
 e^{M\|H(l)\|/\sqrt N}
\]
shows that~\eqref{eq:D-crossfit-tilt} holds whenever
\[
 \frac1{\sqrt N}\max_{k,g}
 \E_1\!\left[
 r\|H\|^2e^{M\|H\|/\sqrt N}|d_{xk}|
 \mid G=g,\mathcal T_k
 \right]
 =o_p(1)
\]
for every fixed $M>0$. We do not assume that the models fitted in different folds are independent.
\end{sassumption}

\begin{slemma}[Individual-fold replacement under CAR]\label{lem:D-crossfit}
For each observation $i\in\mathcal I_k$, use the augmentation fitted without fold $k$, so that $d_{xi}=\widehat a_{x,-k}(L_i)-a_x(L_i)$. Under Condition~\ref{cond:D-moments}, the stated training and partition rules, and Condition~\ref{cond:D-crossfit}, these errors satisfy criterion~\eqref{eq:D-replacement-criterion}. In addition,
\begin{equation}\label{eq:D-crossfit-L2}
 \Pn(\widehat r^2d_x^2)=o_p(1).
\end{equation}
Both conclusions also hold within any fixed stratum $g$, that is, with $d_{xi}$ replaced by $d_{xi}\mathbf{1}\{G_i=g\}$.
\end{slemma}

\begin{proof}
Let $n_k(g)$ and $n_{xk}(g)$ count participants in fold $k$ and stratum $g$, respectively overall and in treatment arm $x$. Conditional on all assignments and strata, these counts are binomial when participants receive independent fold labels, and hypergeometric when the partition is drawn uniformly with sizes fixed in advance. Write $q_{k,N}=q_k$ in the first case and $q_{k,N}=N_k/N$ in the second. In both cases, the conditional means are $q_{k,N}n(g)$ and $q_{k,N}n_x(g)$, and the variances are bounded by a constant times $N$. Consequently,
\[
 n_{xk}(g)-q_{k,N}n_x(g)=O_p(\sqrt N),
 \qquad
 n_k(g)-q_{k,N}n(g)=O_p(\sqrt N).
\]
The global balance condition~\eqref{eq:A_balance} controls the last term in the decomposition
\[
\begin{aligned}
 n_{xk}(g)-\pi_x(g)n_k(g)
 ={}&\{n_{xk}(g)-q_{k,N}n_x(g)\}\\
 &-\pi_x(g)\{n_k(g)-q_{k,N}n(g)\}\\
 &+q_{k,N}\{n_x(g)-\pi_x(g)n(g)\}.
\end{aligned}
\]
All three terms are $O_p(\sqrt N)$. Since there are finitely many arms, strata and folds,
\begin{equation}\label{eq:D-fold-balance}
 \max_{x,g,k}|n_{xk}(g)-\pi_x(g)n_k(g)|=O_p(\sqrt N).
\end{equation}
The iid stratum frequencies also give $n_{xk}(g)/N\to_p q_k\pi_x(g)\Pr_1(G=g)>0$, so every arm and stratum is represented by a positive limiting fraction of participants in each fold.

For a fixed fold $k$, condition on $\mathcal C_k=\mathcal T_k\vee\sigma(\mathbf X,\mathbf G,\mathcal I_1,\ldots,\mathcal I_K,D)$. By Lemma~\ref{lem:conditional_rows} and the training rules, the validation covariates and potential outcomes remain independent across participants, with laws $P_{G_i}$. Indeed, once the strata are fixed, assignment depends on no other components of these observations, and training uses only observations outside the validation fold and independent external information. The fitted function and the coefficients $I_{xi}/\pi_x(G_i)-1$ are therefore fixed under this conditioning. For $z_k=rd_{xk}$, define
\[
 \mathcal A_{N,x,k}(z_k)
 =N^{-1/2}\sum_{i\in\mathcal I_k}
 \{I_{xi}/\pi_x(G_i)-1\}z_k(L_i).
\]
Its conditional mean and variance satisfy
\[
\begin{aligned}
 \E\{\mathcal A_{N,x,k}(z_k)\mid\mathcal C_k\}
 &=N^{-1/2}\sum_g
 \{n_{xk}(g)/\pi_x(g)-n_k(g)\}P_gz_k=o_p(1),\\
 \Var\{\mathcal A_{N,x,k}(z_k)\mid\mathcal C_k\}
 &\le \frac{C}{N}\sum_{i\in\mathcal I_k}P_{G_i}z_k^2=o_p(1).
\end{aligned}
\]
For the mean, use~\eqref{eq:D-fold-balance} and $|P_gz_k|\le(P_gz_k^2)^{1/2}=o_p(1)$ from~\eqref{eq:D-crossfit-risk}. The variance bound follows from conditional independence, positivity and the same risk condition. Chebyshev's inequality then makes the conditional probability of any fixed deviation tend to zero in probability. These probabilities are bounded by one, so their expectations also tend to zero, establishing unconditional convergence.

The same calculation applies to each coordinate of $rHd_{xk}$. Applying Markov's inequality to the nonnegative fold averages, again conditional on $\mathcal C_k$, also controls their empirical squared errors. Summing over the fixed number of folds gives
\[
\begin{aligned}
 \mathcal A_{N,x}(rd_x)&=o_p(1),
 &\mathcal A_{N,x}(rHd_x)&=o_p(1),\\
 \Pn[r^2(1+\|H\|^2)d_x^2]&=o_p(1).
\end{aligned}
\]
This finite sum does not require independence between folds.

We next replace $r$ by $\widehat r$. Put $v=\widehat\beta-\beta_0$ and $R_N=\widehat r-r-rH^\top v$. Since $\widehat r=r\exp(H^\top v)$, the inequality $|e^u-1-u|\le e^{|u|}-1-|u|$ gives, on $\sqrt N\|v\|\le M$,
\begin{equation}\label{eq:D-tilt-remainder}
 \sqrt N\,|R_N|\le T_{N,M}.
\end{equation}
Applying the same conditional Markov argument to~\eqref{eq:D-crossfit-tilt} yields $\Pn(T_{N,M}|d_x|)=o_p(1)$. Positivity therefore gives
\[
 |\mathcal A_{N,x}(R_Nd_x)|
 \le C\sqrt N\,\Pn|R_Nd_x|
 \le C\Pn(T_{N,M}|d_x|)=o_p(1).
\]
It follows that
\[
 \mathcal A_{N,x}(\widehat r d_x)
 =\mathcal A_{N,x}(rd_x)
 +v^\top\mathcal A_{N,x}(rHd_x)
 +\mathcal A_{N,x}(R_Nd_x)
 =o_p(1).
\]

For the empirical squared error, \eqref{eq:D-tilt-remainder} gives
\[
 \Pn(R_N^2d_x^2)
 \le N^{-2}\sum_i\{T_{N,M}(L_i)|d_{xi}|\}^2
 \le\{\Pn(T_{N,M}|d_x|)\}^2=o_p(1).
\]
Using $\widehat r=r+rH^\top v+R_N$, we obtain
\[
 \Pn(\widehat r^2d_x^2)
 \le 3\Pn(r^2d_x^2)
 +3\|v\|^2\Pn(r^2\|H\|^2d_x^2)
 +3\Pn(R_N^2d_x^2)
 =o_p(1).
\]
This proves~\eqref{eq:D-crossfit-L2} and, by Cauchy--Schwarz, also gives $|\Pn(\widehat r d_x)|\le\{\Pn(\widehat r^2d_x^2)\}^{1/2}=o_p(1)$, completing the replacement criterion. These bounds were established on $\sqrt N\|v\|\le M$. Lemma~\ref{lem:D-calibration} gives $\sqrt N\|v\|=O_p(1)$, so the probability of the complementary event can be made arbitrarily small by choosing $M$ sufficiently large.

Finally, replacing $d_{xi}$ by $d_{xi}\mathbf{1}\{G_i=g\}$ preserves the argument: the indicator is fixed after conditioning, the conditional moment bounds cannot increase, and~\eqref{eq:D-fold-balance} holds for each stratum.
\end{proof}

The conditional cross-fitting argument follows \citet[Theorem~2]{supp-bannick2025general} and the standard sample-splitting approach of \citet{supp-chernozhukov2018double}. Here it is applied to the weighted errors $rd_{xk}$ and $rHd_{xk}$ under~\eqref{eq:D-crossfit-risk}, then extended to the estimated calibration weights using~\eqref{eq:D-crossfit-tilt}. This additional control matters because $\widehat r/r=\exp\{H^\top(\widehat\beta-\beta_0)\}$ can be large where $\|H\|$ is large, even when $\widehat\beta$ is close to $\beta_0$. For partition rules other than those specified above, the fold-balance property~\eqref{eq:D-fold-balance} must be verified separately.

\subsection{Limit laws and randomization universality}\label{webapp:universal_applicability}

Recall that $\mathbb P_1^\pi$ and $\E_\pi$, defined at the beginning of the appendix, describe the distribution of a single observed source participant. Assignments across participants may nevertheless be dependent. The following lemma establishes when moments under this marginal law also determine the limiting covariance of sample sums.

For results involving the limiting distribution of treatment imbalances, we impose the additional condition
\begin{equation}\label{eq:D-imbalance-clt}
 (\mathsf B_\pi)\qquad
 \mathcal L_R(\boldsymbol\Delta_N\mid\mathbf G,D)
 \rightsquigarrow_p N(0,\Sigma_\Delta),
 \qquad
 \boldsymbol\Delta_N
 =N^{-1/2}\{n_1(g)-\pi_1(g)n(g)\}_g.
\end{equation}
Here $\Sigma_\Delta$ is fixed and positive semidefinite. It may be singular and may include correlations between strata. This is equation~(\ref{eq:imbalance_clt}) of the main text. It strengthens the balance assumption in the sense that root-$N$ balance gives only $\boldsymbol\Delta_N=O_p(1)$, whereas $(\mathsf B_\pi)$ specifies its conditional limiting distribution.

The proof below follows the conditional central limit argument used by \citet[Theorems~1 and~3]{supp-bannick2025general} for covariate-adjusted estimators under CAR, adapted here to general vector contributions and stratum-specific assignment probabilities.

\begin{slemma}[Central limit theorem with common stratum means]\label{lem:D-centered-row-clt}
Let $U_x(W)=U_x\{L,Y(x,1)\}$, $x=1,2$, be fixed vector-valued functions of the same dimension, observable in the corresponding arm and with finite second moments. Suppose
\[
 \E_1(U_1\mid G)=\E_1(U_2\mid G)=s(G),
 \qquad \E_1s(G)=0.
\]
Under Condition~\ref{ass:source_design},
\begin{equation}\label{eq:D-centered-row-clt}
 N^{-1/2}\sum_i U_{X_i}(W_i)
 \rightsquigarrow N\{0,\E_\pi(U_XU_X^\top)\}.
\end{equation}
If $(\mathsf B_\pi)$ also holds, this sum and $\boldsymbol\Delta_N$ converge jointly to independent centered normal vectors with covariance matrices $\E_\pi(U_XU_X^\top)$ and $\Sigma_\Delta$, respectively.
\end{slemma}

\begin{proof}
Separate each contribution into its stratum mean and a residual:
\[
 R_i=U_{X_i}(W_i)-s(G_i),\qquad
 C_N=N^{-1/2}\sum_iR_i,\qquad
 S_N=N^{-1/2}\sum_i s(G_i).
\]
The sum of interest is $C_N+S_N$. Conditional on $(\mathbf X,\mathbf G,D)$, Lemma~\ref{lem:conditional_rows} makes the residuals independent and centered. Since $n_x(g)/N\to_p p_g\pi_x(g)$,
\[
 \Var(C_N\mid\mathbf X,\mathbf G,D)
 =\sum_{g,x}\frac{n_x(g)}N\Var_1(U_x\mid G=g)
 \to_p
 V_c:=\sum_{g,x}p_g\pi_x(g)\Var_1(U_x\mid G=g).
\]

For any $\delta>0$, the conditional Lindeberg sum satisfies
\[
\begin{aligned}
 &\frac1N\sum_i
 \E\!\left[
   \|R_i\|^2\1\{\|R_i\|>\delta\sqrt N\}
   \mid\mathbf X,\mathbf G,D
 \right]\\
 &\quad\leq
 \sum_{g,x}\E_1\!\left[
   \|U_x-s(g)\|^2
   \1\{\|U_x-s(g)\|>\delta\sqrt N\}
   \mid G=g
 \right]
 \longrightarrow_p0.
\end{aligned}
\]
Each expectation tends to zero by dominated convergence, since the threshold tends to infinity and the squared residual is integrable. There are only finitely many arms and strata. Applying the Lindeberg--Feller theorem conditionally on $(\mathbf X,\mathbf G,D)$ to every fixed linear combination $t^\top C_N$ therefore gives
\[
 \E\!\left[e^{\mathrm i t^\top C_N}
       \mid\mathbf X,\mathbf G,D\right]
 \to_p e^{-t^\top V_ct/2},
\]
where the right-hand side is the characteristic function of the centered normal distribution $N(0,V_c)$ evaluated at $t$.

The iid central limit theorem gives $S_N\rightsquigarrow N(0,V_s)$, where $V_s=\Var_1\{s(G)\}$. To establish joint convergence, note that the preceding conditional characteristic functions converge in probability and are bounded by one, so their convergence also holds in $L^1$. Taking expectations therefore gives
\[
\begin{aligned}
 \E e^{\mathrm i t^\top C_N+\mathrm i u^\top S_N}
 &=\E\!\left[
   e^{\mathrm i u^\top S_N}
   \E\{e^{\mathrm i t^\top C_N}\mid\mathbf X,\mathbf G,D\}
 \right]\\
 &=e^{-t^\top V_ct/2}\E e^{\mathrm i u^\top S_N}+o(1)\\
 &\longrightarrow
 e^{-\{t^\top V_ct+u^\top V_su\}/2}.
\end{aligned}
\]
This is the product of two normal characteristic functions, so the limits of $C_N$ and $S_N$ are independent. Their covariance matrices add to
\[
\begin{aligned}
 V_c+V_s
 &=\sum_{g,x}p_g\pi_x(g)
   \left[\Var_1(U_x\mid G=g)+s(g)s(g)^\top\right]\\
 &=\E_\pi(U_XU_X^\top),
\end{aligned}
\]
which proves~\eqref{eq:D-centered-row-clt}.

If $(\mathsf B_\pi)$ holds, condition first on $(\mathbf X,\mathbf G,D)$ and then on $(\mathbf G,D)$ to obtain
\[
\begin{aligned}
 &\E e^{\mathrm i t^\top C_N+\mathrm i u^\top S_N
             +\mathrm i v^\top\boldsymbol\Delta_N}\\
 &\quad=
 e^{-t^\top V_ct/2}
 \E\!\left[
   e^{\mathrm i u^\top S_N}
   \E_R\{e^{\mathrm i v^\top\boldsymbol\Delta_N}
          \mid\mathbf G,D\}
 \right]+o(1)\\
 &\quad\longrightarrow
 e^{-\{t^\top V_ct+u^\top V_su
                 +v^\top\Sigma_\Delta v\}/2}.
\end{aligned}
\]
The factorization proves that the three limiting vectors are independent. In particular, the limit of $C_N+S_N$ is independent of the imbalance limit.
\end{proof}

For fixed augmentations satisfying Condition~\ref{cond:D-moments}, we now separate the contribution obtained with $a_x=m_x$ from the additional term due to using $a_x$. Define
\begin{equation}\label{eq:D-oracle-row}
 \phi_x(O)
 =r(L)\left[
   \frac{I_x}{\pi_x(G)}\{Y-m_x(L)\}
   +m_x(L)-B_xH(L)
 \right],
 \qquad
 \Omega_{\mathrm{src}}=\Var_\pi(\boldsymbol\phi).
\end{equation}
Section~\ref{app:source_efficiency} gives the conditions under which $\boldsymbol\phi$ is the efficient source influence function. Put
\begin{equation}\label{eq:D-v-loading}
 \boldsymbol v(L)=r(L)
 \begin{pmatrix}
  \{m_1(L)-a_1(L)-b_1\}/\pi_1(G)\\
  -\{m_2(L)-a_2(L)-b_2\}/\pi_2(G)
 \end{pmatrix},
 \qquad
 \Lambda_{\cdot g}=\E_1(\boldsymbol v\mid G=g).
\end{equation}
Direct subtraction gives
\[
 \boldsymbol\varphi^{\mathrm H}
 =\boldsymbol\phi+\{I_1-\pi_1(G)\}\boldsymbol v(L).
\]
These two terms are uncorrelated under $\mathbb P_1^\pi$. To see this, the outcome residual has conditional mean zero in its assigned arm, so
\[
 \E_\pi\{\phi_x(O)\mid L,X\}
 =r(L)\{m_x(L)-B_xH(L)\}.
\]
Consequently,
\[
\begin{aligned}
 &\E_\pi\!\left[
   \phi_x(O)\{I_1-\pi_1(G)\}\boldsymbol v(L)^\top
   \mid L
 \right]\\
 &\quad=
 r(L)\{m_x(L)-B_xH(L)\}\boldsymbol v(L)^\top
 \E_\pi\{I_1-\pi_1(G)\mid L\}
 =0.
\end{aligned}
\]
Since $\E_\pi[\{I_1-\pi_1(G)\}\boldsymbol v(L)]=0$, this proves the claimed zero covariance.

\begin{scorollary}[Complete statement of Corollary~\ref{cor:tmaic_imbalance_clt} in the main text]\label{cor:D-main-normality}
Under the conditions of Lemma~\ref{thm:D-main-expansion} and $(\mathsf B_\pi)$,
\begin{equation}\label{eq:D-generic-covariance}
 \Omega_{\mathsf B}^{\mathrm H}(\boldsymbol a)
 =\Omega_{\mathrm{src}}
  +\E_1[\pi_1(G)\pi_2(G)\Var_1\{\boldsymbol v(L)\mid G\}]
  +\Lambda\Sigma_\Delta\Lambda^\top,
\end{equation}
and
\begin{equation}\label{eq:D-main-normality}
 \sqrt{n_1}(\widehat{\boldsymbol\nu}^{\mathrm H}-\boldsymbol\nu)
 \rightsquigarrow N\!\left\{0,
  \Omega_{\mathsf B}^{\mathrm H}(\boldsymbol a)
  +\frac{\kappa_1}{\kappa_0}B_h\Sigma_{\eta\eta}B_h^\top\right\}.
\end{equation}
Here $\Sigma_{\eta\eta}$ denotes the block of the released target covariance corresponding to $\widehat\eta$. Equation~\eqref{eq:D-generic-covariance} is equation~(\ref{eq:generic_source_covariance}) of the main text.
\end{scorollary}
\begin{proof}
Define
\[
\begin{aligned}
 U(O)
 &=\boldsymbol\varphi^{\mathrm H}(O;\boldsymbol a)
   -(I_1-\pi_1(G))\E_1(\boldsymbol v\mid G)\\
 &=\boldsymbol\phi(O)
   +(I_1-\pi_1(G))\{\boldsymbol v-\E_1(\boldsymbol v\mid G)\}.
\end{aligned}
\]
Since $\E_1\{Y(x,1)-m_x(L)\mid L\}=0$ and $\E_1\{\boldsymbol v-\E_1(\boldsymbol v\mid G)\mid G\}=0$, the conditional mean of $U$ given $(G,X)$ is $\E_1[r\{\boldsymbol m-BH\}\mid G]$, the same in both arms. Its unconditional mean is $\E_\pi U=\E_1(r\boldsymbol m)-B\E_1(rH)=\boldsymbol\nu-B\bar\eta=0$. Condition~\ref{cond:D-moments} and Jensen's inequality give $\E_\pi\|U\|^2<\infty$, verifying the remaining moment requirement of Lemma~\ref{lem:D-centered-row-clt}. Applying that lemma under $(\mathsf B_\pi)$ gives independent centered Gaussian limits for the two terms in the decomposition of the source sum,
\[
 N^{-1/2}\sum_i\boldsymbol\varphi_i^{\mathrm H}
 =N^{-1/2}\sum_iU_i+\Lambda\boldsymbol\Delta_N.
\]
Outcome centering and $\E_R(I_1-\pi_1\mid L)=0$ make the two terms defining $U$ uncorrelated. Since $\E_R\{(I_1-\pi_1)^2\mid L\}=\pi_1\pi_2^2+\pi_2\pi_1^2=\pi_1\pi_2$, its covariance is
\[
\begin{aligned}
 \Var_\pi(U)
 &=\Omega_{\mathrm{src}}
   +\E_1\!\left[\pi_1\pi_2
   \{\boldsymbol v-\E_1(\boldsymbol v\mid G)\}
   \{\boldsymbol v-\E_1(\boldsymbol v\mid G)\}^\top\right]\\
 &=\Omega_{\mathrm{src}}
   +\E_1[\pi_1\pi_2\Var_1(\boldsymbol v\mid G)].
\end{aligned}
\]
Adding the covariance $\Lambda\Sigma_\Delta\Lambda^\top$ of the independent imbalance limit proves~\eqref{eq:D-generic-covariance}. Finally, the target central limit theorem and $n_1/n_0\to\kappa_1/\kappa_0$ give
\[
 \sqrt{n_1}B_h(\widehat\eta-\eta)
 \rightsquigarrow
 N\!\left\{0,\frac{\kappa_1}{\kappa_0}
 B_h\Sigma_{\eta\eta}B_h^\top\right\}.
\]
The target release is independent of the source observations and treatment assignments, so this limit is independent of the source limit. Adding their covariance matrices in the expansion~\eqref{eq:D-main-expansion} proves~\eqref{eq:D-main-normality}.
\end{proof}

\begin{sproposition}[Complete statement of Proposition~\ref{prop:tmaic_universality} in the main text]\label{prop:D-main-universality}
Under the conditions of Lemma~\ref{thm:D-main-expansion}, suppose
\begin{equation}\label{eq:D-universality}
 \E_1[r\{Y(x,1)-a_x(L)-b_x(a_x)\}\mid G]=0,
 \qquad x=1,2.
\end{equation}
Then, without assuming $(\mathsf B_\pi)$,
\[
 N^{-1/2}\sum_i\boldsymbol\varphi^{\mathrm H}(O_i;\boldsymbol a)
 \rightsquigarrow N\{0,\Omega_U^{\mathrm H}(\boldsymbol a)\},
 \qquad
 \Omega_U^{\mathrm H}(\boldsymbol a)=\Var_\pi\{\boldsymbol\varphi^{\mathrm H}(O;\boldsymbol a)\}.
\]
The full estimator satisfies \eqref{eq:D-main-normality} with $\Omega_U^{\mathrm H}$ replacing $\Omega_{\mathsf B}^{\mathrm H}$. For fixed augmentation limits $\boldsymbol a$ and assignment probabilities $\pi_x(g)$, this covariance is the same for all source randomization procedures satisfying the stated sampling and design conditions.
\end{sproposition}
\begin{proof}
Condition~\eqref{eq:D-universality} is equivalent to $\Lambda=0$ in \eqref{eq:D-v-loading}. Together with conditional outcome centering, it gives
\[
 \E_\pi\{\varphi_x^{\mathrm H}(O;a_x)\mid G,X\}
 =\E_1[r\{m_x(L)-B_xH(L)\}\mid G],
 \qquad x=1,2.
\]
This conditional mean does not depend on the assigned treatment and has expectation zero because $B_x\bar\eta=\nu_x$. Lemma~\ref{lem:D-centered-row-clt} therefore gives the stated source limit without requiring $(\mathsf B_\pi)$. Combining this limit with the first-order expansion and the independent target-release limit gives the result for the full estimator.
\end{proof}

This is the universality principle of \citet[Theorem~3 and equation~(6)]{supp-bannick2025general}, applied here to transported H\'ajek estimation with stratum-specific assignment probabilities.

The two terms added to $\Omega_{\mathrm{src}}$ in \eqref{eq:D-generic-covariance} are positive semidefinite. When $a_x=m_x$, we have $b_x(m_x)=0$ and $\boldsymbol v=0$, so both terms vanish. For other universal augmentations, $\Lambda=0$ removes the imbalance term, but the within-stratum variance term may remain.

For designs satisfying $(\mathsf B_\pi)$, Bernoulli allocation gives $\Sigma_\Delta=D_\pi=\diag_g\{p_g\pi_1(g)\pi_2(g)\}$, while stratified permuted blocks of bounded size give $\Sigma_\Delta=0$. Thus the source covariance obtained using the Bernoulli formula minus the correct source covariance is
\[
 \Lambda(D_\pi-\Sigma_\Delta)\Lambda^\top.
\]
This difference is positive semidefinite when $\Sigma_\Delta\preceq D_\pi$ and is zero under universality. This comparison follows the covariance decomposition in \citet[Theorem~1 and equation~(3)]{supp-bannick2025general}, with the imbalance condition formulated here through the joint covariance matrix $\Sigma_\Delta$.

\subsection{Calibrated augmentation and covariance comparisons}\label{app:calibrated_augmentation}

Let $\widehat a_1^{(0)},\widehat a_2^{(0)}$ be the initial predictions, evaluated for every source participant, with deterministic limits $a_1^{(0)},a_2^{(0)}$. Define
\[
 Z(L)=\{1,1/r(L),a_1^{(0)}(L),a_2^{(0)}(L)\}^\top,
 \qquad
 \widehat Z_i=\{1,1/\widehat r_i,\widehat a_1^{(0)}(L_i),\widehat a_2^{(0)}(L_i)\}^\top.
\]
Within each arm $x$ and stratum $g$, regress $Y_i$ on $\widehat Z_i$ by weighted least squares with weights $\widehat r_i^2$. Use the resulting coefficients to compute $\widehat a_x^{\mathrm{cal}}(L_i)=\widehat\gamma_{x,G_i}^\top\widehat Z_i$ for every source participant, regardless of assigned treatment. This adapts the joint-calibration construction of \citet[Theorem~4 and Supplementary Material, Sections~E.2 and~E.4]{supp-bannick2025general} to the transport weights. The following conditions justify this calibration and the covariance comparisons below.

\begin{sassumption}[Calibration of the augmentation]\label{cond:D-joint-calibration}
Condition~\ref{cond:D-moments} holds with the envelope enlarged to include all calibration predictors,
\[
 F_a=1+|Y(1,1)|+|Y(2,1)|+|a_1^{(0)}(L)|+|a_2^{(0)}(L)|+1/r(L).
\]
Redundant predictors may be removed using a fixed subset common to both arms, provided every omitted predictor is an exact linear combination of those retained within each stratum, both in the population and, with probability tending to one, in the fitted sample. With $Z$ and $\widehat Z$ denoting the retained predictors, require $J_g^Z=\E_1(r^2ZZ^\top\mid G=g)$ to be positive definite for every $g$.

For $d_y^{(0)}=\widehat a_y^{(0)}-a_y^{(0)}$, require, for all $x,y\in\{1,2\}$ and $g$,
\begin{equation}\label{eq:D-joint-initial-fitting}
 \mathcal A_{N,x}(\widehat r d_y^{(0)}\1(G=g))=o_p(1),\quad
 \Pn(\widehat r d_y^{(0)}\1(G=g))=o_p(1),\quad
 \Pn\{\widehat r^2(d_y^{(0)})^2\}=o_p(1).
\end{equation}
These conditions follow from the fitting regimes in Sections~\ref{app:replacement} and~\ref{app:cross_fitting}, applied to each initial prediction for either arm and within each stratum. For smooth parametric fitting, the additional square-integrable envelope specified in Section~\ref{app:replacement} ensures the last convergence in~\ref{eq:D-joint-initial-fitting}.
\end{sassumption}

\begin{sproposition}[Complete statement of Proposition~\ref{prop:tmaic_calibrated_augmentation} in the main text]\label{prop:D-main-calibration}
Assume Conditions~\ref{ass:source_design}, \ref{ass:target_release} and~\ref{cond:D-joint-calibration}. The regression coefficients satisfy $\widehat\gamma_{xg}\to_p\gamma_{xg}$, defining the limiting augmentation
\begin{equation}\label{eq:D-calibration-limit}
 a_x^{\mathrm{cal}}(L)=\gamma_{x,G}^\top Z(L),
 \qquad
 \gamma_{xg}=(J_g^Z)^{-1}\E_1\{r^2Z m_x(L)\mid G=g\}.
\end{equation}
The fitted functions satisfy replacement criterion~\eqref{eq:D-replacement-criterion} with $\widehat a_x=\widehat a_x^{\mathrm{cal}}$ and $a_x=a_x^{\mathrm{cal}}$, and $\Pn[\widehat r^2\{\widehat a_x^{\mathrm{cal}}-a_x^{\mathrm{cal}}\}^2]=o_p(1)$. Their limits satisfy~\eqref{eq:D-universality} with $b_x(a_x^{\mathrm{cal}})=0$, so the corresponding T-MAIC estimator has the universal normal limit of Proposition~\ref{prop:D-main-universality}. If $(\mathsf B_\pi)$ also holds, its source covariance satisfies
\begin{equation}\label{eq:D-calibration-comparisons}
 \Omega_U^{\mathrm H}(\boldsymbol a^{\mathrm{cal}})
 \preceq\Omega_{\mathsf B}^{\mathrm H}(\boldsymbol 0),
 \qquad
 \Omega_U^{\mathrm H}(\boldsymbol a^{\mathrm{cal}})
 \preceq\Omega_{\mathsf B}^{\mathrm H}(\boldsymbol a^{(0)}).
\end{equation}
\end{sproposition}
\begin{proof}
\emph{Convergence of the fitted regressions.}
We first show that estimating the weights and predictors does not change the limits of the least squares equations. For a fixed scalar function $f$, put $V_f=\sup_{\beta\in\mathcal B}r_\beta\|H\||f|$ and suppose $\E_1V_f<\infty$. On the event $\widehat\beta\in\mathcal B$, whose probability tends to one, the mean value bound gives $|(\widehat r-r)f|\leq\|\widehat\beta-\beta_0\|V_f$. Consequently,
\begin{equation}\label{eq:D-fixed-weight-L2}
 \Pn[\{(\widehat r-r)f\}^2]
 \leq
 \underbrace{N\|\widehat\beta-\beta_0\|^2}_{O_p(1)}
 \underbrace{\frac{\max_iV_{f,i}}N}_{o_p(1)}
 \underbrace{\Pn V_f}_{O_p(1)}
 =o_p(1).
\end{equation}
The first bound follows from Lemma~\ref{lem:D-calibration}, and the third from the iid law of large numbers. For the second, the union bound and integrability give $N\PP(V_f>\epsilon N)\leq\epsilon^{-1}\E_1[V_f\1\{V_f>\epsilon N\}]\to0$.

Apply~\eqref{eq:D-fixed-weight-L2} to $f=1$, $1/r$, $a_1^{(0)}$, $a_2^{(0)}$, $Y(1,1)$ and $Y(2,1)$. Together with~\eqref{eq:D-joint-initial-fitting}, this gives $\Pn\|\widehat r\widehat Z-rZ\|^2=o_p(1)$ and $\Pn[\{(\widehat r-r)Y(x,1)\}^2]=o_p(1)$. For the reciprocal predictor, $\widehat r(1/\widehat r)=r(1/r)=1$ exactly. Cauchy--Schwarz therefore allows us to replace the estimated weights and predictors in the least squares equations by their fixed limits. Lemma~\ref{lem:assignment_lln} then gives
\[
\begin{aligned}
 \frac1{n_x(g)}\sum_{i:X_i=x,G_i=g}
 \widehat r_i^2\widehat Z_i\widehat Z_i^\top
 &\to_p J_g^Z,\\
 \frac1{n_x(g)}\sum_{i:X_i=x,G_i=g}
 \widehat r_i^2\widehat Z_iY_i
 &\to_p \E_1\{r^2Zm_x(L)\mid G=g\}.
\end{aligned}
\]
The fitted coefficient is the inverse of the first matrix multiplied by the second vector. Invertibility on the regression space specified in Condition~\ref{cond:D-joint-calibration} proves $\widehat\gamma_{xg}\to_p\gamma_{xg}$. The moment conditions for $a_x^{\mathrm{cal}}$ follow from those for the components of $Z$.

\emph{Replacing the fitted augmentation by its limit.}
For each predictor $Z_j$ and stratum $g$, Lemma~\ref{lem:assignment_lln} gives $\mathcal A_{N,x}\{rZ_j\1(G=g)\}=O_p(1)$. Estimating the weights preserves this bound because
\[
 \left|\mathcal A_{N,x}\{(\widehat r-r)Z_j\1(G=g)\}\right|
 \leq C\sqrt N\|\widehat\beta-\beta_0\|\Pn V_{Z_j}
 =O_p(1).
\]
Also, $\Pn|\widehat rZ_j|=O_p(1)$ and $\Pn(\widehat rZ_j)^2=O_p(1)$ by the preceding squared-error bound and the moment conditions.

For the four listed predictors, the components of $\widehat r(\widehat Z-Z)$ are
\[
 0,\qquad 1-\widehat r/r,\qquad
 \widehat r d_1^{(0)},\qquad \widehat r d_2^{(0)}.
\]
The last two satisfy the required bounds by~\eqref{eq:D-joint-initial-fitting}. For the reciprocal predictor, the moment conditions give $\E_1\|H\|^2<\infty$ and $\E_1\sup_{\beta\in\mathcal B}(r_\beta/r)\|H\|^2<\infty$. Taylor expansion of $r_\beta/r$ therefore gives
\[
 \mathcal A_{N,x}\{(1-\widehat r/r)\1(G=g)\}
 =-(\widehat\beta-\beta_0)^\top
   \mathcal A_{N,x}\{H\1(G=g)\}
   +O_p(N^{-1/2})
 =o_p(1).
\]
Moreover, \eqref{eq:D-fixed-weight-L2} with $f=1/r$ gives $\Pn(1-\widehat r/r)^2=o_p(1)$, which also implies $\Pn|1-\widehat r/r|=o_p(1)$.

Now expand the weighted prediction error as
\[
 \widehat r(\widehat a_x^{\mathrm{cal}}-a_x^{\mathrm{cal}})
 =\sum_g\1(G=g)
 \left[
  (\widehat\gamma_{xg}-\gamma_{xg})^\top\widehat rZ
  +\widehat\gamma_{xg}^\top\widehat r(\widehat Z-Z)
 \right].
\]
In the first term, coefficients tending to zero multiply quantities whose assignment sums and empirical second moments are bounded in probability. In the second, bounded coefficients multiply predictor errors satisfying the replacement and squared-error conditions. Since there are finitely many predictors and strata, both replacement conditions and the claimed empirical squared-error convergence follow.

\emph{Universality.}
The preceding step allows us to study the fixed limits $a_x^{\mathrm{cal}}$ in the first-order expansion. Their defining least squares equations are
\[
 \E_1[r^2Z\{m_x-a_x^{\mathrm{cal}}\}\mid G=g]=0.
\]
Put $u_x=m_x-a_x^{\mathrm{cal}}$. Since $1/r$ belongs to the regression span, these equations imply
\[
 \E_1(ru_x\mid G=g)
 =\E_1\{r^2(1/r)u_x\mid G=g\}=0.
\]
Conditional outcome centering then gives $\E_1[r\{Y(x,1)-a_x^{\mathrm{cal}}\}\mid G]=0$. Thus $b_x(a_x^{\mathrm{cal}})=0$ and Proposition~\ref{prop:D-main-universality} applies.

\emph{Covariance comparisons.}
Let $\boldsymbol a^c$ denote either $\boldsymbol a^{(0)}$ or $\boldsymbol0$, and put $c_x=a_x^c+b_x(a_x^c)$ and $w_x=a_x^{\mathrm{cal}}-c_x$. Both $c_x$ and $w_x$ are linear combinations of $Z$ within each stratum, because the regression includes an intercept and both initial predictions. The same least squares equations therefore give
\[
 \E_1(r^2u_xw_y\mid G)=0,
 \qquad x,y\in\{1,2\}.
\]
This includes the cross-arm equalities needed to compare the full covariance matrices. Define
\[
 V_w(L)=r(L)
 \begin{pmatrix}
  w_1(L)/\pi_1(G)\\
  -w_2(L)/\pi_2(G)
 \end{pmatrix},
 \qquad M_{\cdot g}=\E_1(V_w\mid G=g).
\]
Since $m_x-c_x=u_x+w_x$, the vector in~\eqref{eq:D-v-loading} for $\boldsymbol a^c$ is the calibrated vector plus $V_w$. The calibrated vector has conditional mean zero by universality, and its conditional covariance with $V_w$ is zero by the preceding orthogonality. Subtracting the two covariance formulas in~\eqref{eq:D-generic-covariance} consequently gives
\begin{equation}\label{eq:D-calibration-gap}
 \Omega_{\mathsf B}^{\mathrm H}(\boldsymbol a^c)
 -\Omega_U^{\mathrm H}(\boldsymbol a^{\mathrm{cal}})
 =\E_1[\pi_1(G)\pi_2(G)\Var_1(V_w\mid G)]
  +M\Sigma_\Delta M^\top\succeq0.
\end{equation}
Both terms are positive semidefinite, proving~\eqref{eq:D-calibration-comparisons}. The target coefficient $B_h$ is the same for all augmentations by Lemma~\ref{thm:D-main-expansion}, so adding the target covariance preserves both comparisons.
\end{proof}

\section{Source efficiency and estimator comparisons}\label{app:revised:E}
\subsection{Compatibility, the source tangent space, and efficiency}\label{app:source_efficiency}

This subsection gives the complete statement and proof of Theorem~\ref{thm:source_eif}. We study source efficiency with the target quantities $\zeta=(\eta^\top,\mu_0,\mu_2)^\top$ treated as known and fixed. We hold the known randomization law $R_{1,N}(\cdot\mid\mathbf G,D)$ unchanged and vary the source covariate distribution $Q_1$ and conditional outcome distributions $K_1,K_2$. At each perturbed source law, calibration determines $\beta_t$ through $\E_{1,t}(r_{\beta_t}H)=\bar\eta$. Thus $\eta$ remains fixed while $r_{\beta_t}$ and the target covariate distribution $Q_{0,t}=r_{\beta_t}Q_{1,t}$ may vary. Admissible source laws must be compatible with at least one target distribution satisfying the fixed summaries and the identification assumptions.

\subsubsection*{Local submodels and differentiation}
Let $\mathcal B$ be a compact coefficient neighbourhood with $\beta_0$ in its interior and $J=\E_1(rHH^\top)$ positive definite. Consider finite-dimensional source submodels indexed by $t$ near zero. Require $Q_{1,t}$ to be differentiable in quadratic mean (DQM) with score $u$, and each joint distribution $Q_{1,t}K_{x,t}$ to be DQM with score $u+v_x$, where $\E_1u=0$ and $K_xv_x=0$. All submodels must remain within the stated source model and satisfy the following local moment condition.

\begin{sassumption}[Local source regularity]\label{cond:E-local}
Under $\mathbb P_1^\pi$, the envelope
\[
 F(L,Y)=\sup_{\beta\in\mathcal B}e^{\beta^\top H(L)}(1+\|H(L)\|^2)(1+|Y|)
\]
has a finite second moment. Along each admissible submodel, there is a $t_0>0$ such that
\begin{equation}\label{eq:E-path-ui}
 \lim_{M\to\infty}\sup_{\|t\|<t_0}
 \E_{\pi,t}\{F^2\1(F>M)\}=0.
\end{equation}
Thus the contribution of large values of $F$ to its second moment vanishes uniformly along the submodel near $t=0$.
\end{sassumption}

For bounded scores $u,v_1,v_2$, simple submodels are obtained from $dQ_{1,t}/dQ_1=1+t^\top u$ and $dK_{x,t}/dK_x=1+t^\top v_x$, whenever these remain within the model. Their density ratios are uniformly bounded for sufficiently small $\|t\|$, so $\E_\pi F^2<\infty$ ensures~\eqref{eq:E-path-ui}.

The source tangent space is the closure in $L_2(\mathbb P_1^\pi)$ of the scores of admissible two-sided submodels. Following the usual notion of local regularity \citep[Chapter~25]{supp-vanderVaart1998}, we call $T_N$ regular for $\psi$ if, for every such submodel $P_t$ and every $h_N\to h$, the distribution of $\sqrt N\{T_N-\psi(P_{h_N/\sqrt N})\}$ under the corresponding source experiment converges to a limit independent of the submodel and $h$.

\begin{slemma}[Derivative of the calibrated functional]\label{lem:E-derivative}
Under Condition~\ref{cond:E-local}, consider a scalar submodel with score $s=u(L)+I_1v_1(L,Y)+I_2v_2(L,Y)$. With $\eta$ fixed, the local calibration solution $\beta_t$ and transported means $\nu_{x,t}$ are differentiable at $t=0$, with
\begin{align}
 \dot\beta&=-J^{-1}\E_1(rHu),\label{eq:E-beta-derivative}\\
 \dot\nu_x&=\E_1\{r(m_x-B_xH)u\}+\E_1\left[rK_x\{(Y-m_x)v_x\}\right].\label{eq:E-mean-derivative}
\end{align}
\end{slemma}
\begin{proof}
Condition~\ref{cond:E-local} permits differentiation of expectations and ensures continuity of the calibration moments and Jacobians, as justified below. The calibration residual at $\beta_0$ tends to zero, while the Jacobian remains uniformly positive definite on a small ball around $\beta_0$. The convex calibration objective therefore has an interior minimizer $\beta_t\to\beta_0$, which solves the calibration equations. Expanding these equations gives
\[
 0=\E_{1,t}(r_{\beta_t}H)-\bar\eta
   =t\E_1(rHu)+\{J+o(1)\}(\beta_t-\beta_0)+o(|t|).
\]
Since $J$ is nonsingular, this first gives $\beta_t-\beta_0=O(|t|)$ and then
\[
 \beta_t-\beta_0=-tJ^{-1}\E_1(rHu)+o(|t|),
\]
proving~\eqref{eq:E-beta-derivative}.

For the transported mean, write
\[
 \nu_{x,t}
 =\int r_{\beta_t}(l)y\,Q_{1,t}(dl)K_{x,t}(dy\mid l).
\]
The joint distribution $Q_{1,t}K_{x,t}$ has score $u+v_x$, so differentiation gives
\[
 \dot\nu_x
 =\E_1(rm_xu)
  +\E_1\{rK_x(Yv_x)\}
  +\E_1(rm_xH^\top)\dot\beta.
\]
Using $K_xv_x=0$, $\E_1(rm_xH^\top)=B_xJ$ and~\eqref{eq:E-beta-derivative}, we obtain
\[
 \dot\nu_x
 =\E_1\{r(m_x-B_xH)u\}
  +\E_1\!\left[rK_x\{(Y-m_x)v_x\}\right],
\]
which is~\eqref{eq:E-mean-derivative}.

To justify differentiation, let $p_t$ denote the marginal observed density along the submodel, with $p=p_0$. DQM gives $z_t=\sqrt{p_t}-\sqrt p=ts\sqrt p/2+\rho_t$, where $\|\rho_t\|_2=o(|t|)$ and $\|z_t\|_2=O(|t|)$. For $|f|\le F$, the identity $p_t-p=2\sqrt p\,z_t+z_t^2$ bounds $|\E_{\pi,t}f-\E_\pi f-t\E_\pi(fs)|$ by
\[
 2\|F\|_2\|\rho_t\|_2
 +M\|z_t\|_2^2
 +\|z_t\|_2
 \left\{2\int F^2\1(F>M)(p_t+p)\right\}^{1/2}.
\]
Divide by $|t|$, let $t\to0$, and then let $M\to\infty$. Condition~\eqref{eq:E-path-ui} makes the bound vanish, uniformly over $|f|\le F$. This also allows multiplication by any measurable function bounded by one. Assignment positivity gives the same conclusion for the arm-specific laws $Q_{1,t}K_{x,t}$. Applying the bound to the calibration moments and their derivatives, which are dominated by $F$, also establishes the uniform Jacobian convergence used above.
\end{proof}

\subsubsection*{Compatibility and the full tangent space}
Before imposing compatibility with the fixed target outcome means, the source tangent space is
\begin{equation}\label{eq:E-full-tangent}
 \mathcal H=\left\{u(L)+\sum_{x=1}^2I_xv_x(L,Y):\ \E_1u=0,\ K_xv_x=0,\ \E_1u^2+\sum_x\E_1\{\pi_xK_xv_x^2\}<\infty\right\}.
\end{equation}
Its covariate component and two outcome components are closed and mutually orthogonal in $L_2(\mathbb P_1^\pi)$. Every score in $\mathcal H$ can be approximated in this norm by bounded scores satisfying the same centering conditions. These are obtained by truncating $u$ and $v_x$, then subtracting the mean of the truncated $u$ and the conditional mean given $L$ of each truncated $v_x$.

\begin{sproposition}[Compatibility and the source tangent space]\label{prop:E-compatibility}
Allow any target conditional outcome distributions on the stated common support that satisfy the identification restriction and fixed target means. Under unanchored identification, every source law is compatible whenever $\mu_0,\mu_2$ are attainable means on that support. The same holds under anchored identification on $\mathbb R$, provided the transported first moments exist. For anchored identification on $[\ell,u]$, let $\delta(L)=m_1(L)-m_2(L)$. Compatibility holds if and only if $\mu_0\in[\ell,u]$ and
\begin{equation}\label{eq:E-compatibility}
 \ell+\E_1(r\delta_-)\le\mu_2\le u-\E_1(r\delta_+),\qquad \delta_-:=(-\delta)_+.
\end{equation}
On $[\ell,\infty)$, only $\mu_0\ge\ell$ and the lower inequality are required. On $(-\infty,u]$, only $\mu_0\le u$ and the upper inequality are required. Under Condition~\ref{cond:E-local}, the source tangent space is $\mathcal H$ in the unrestricted cases above and, for bounded or one-sided supports, whenever the applicable inequalities for $\mu_2$ are strict.
\end{sproposition}
\begin{proof}
Write $k_x(L)$ for the target conditional outcome mean in arm $x$, and choose the target arm-0 distribution independently of $L$ with mean $\mu_0$. Under unanchored identification, take $K_1$ as the target arm-1 conditional distribution and choose an arm-2 distribution with mean $\mu_2$, independently of $L$. This satisfies the required mean restrictions. Under anchored identification, the restriction is $k_1-k_2=\delta$. On $\mathbb R$, it is satisfied by choosing $k_2=\mu_2$ and $k_1=\mu_2+\delta$.

On $[\ell,u]$, requiring both $k_2$ and $k_1=k_2+\delta$ to lie in the allowed interval is equivalent to
\[
 \ell+\delta_-\le k_2\le u-\delta_+.
\]
Taking expectations under $Q_0$ and using $\E_0k_2=\mu_2$ gives~\eqref{eq:E-compatibility}. Conversely, suppose these inequalities hold and put $W=u-\ell-\E_1(r|\delta|)$. If $W>0$, choose
\[
 k_2=\ell+\delta_-+\lambda(u-\ell-|\delta|),
 \qquad
 \lambda=\frac{\mu_2-\ell-\E_1(r\delta_-)}{W}\in[0,1],
 \qquad
 k_1=k_2+\delta.
\]
Both conditional means then lie in $[\ell,u]$ and $\E_0k_2=\mu_2$. If $W=0$, the lower and upper bounds coincide almost surely, so choose $k_2=\ell+\delta_-$ and again set $k_1=k_2+\delta$. Each mean $k_x$ can be realized by an outcome equal to $u$ with conditional probability $(k_x-\ell)/(u-\ell)$ and to $\ell$ otherwise.

On $[\ell,\infty)$, choose $k_2=\ell+\delta_-+c$ and $k_1=\ell+\delta_++c$, where $c=\mu_2-\ell-\E_1(r\delta_-)\ge0$. For this support and for $\mathbb R$, compatible conditional distributions can be obtained by taking the target outcomes equal to their chosen conditional means given $L$. For outcomes bounded above by $u$, applying the lower-bound argument to $-Y$ gives the stated upper inequality.

Finally, consider a scalar source submodel with bounded scores as defined above. Its bounded density ratios ensure~\eqref{eq:E-path-ui}, and the calibration argument in Lemma~\ref{lem:E-derivative} gives continuous recalibration. Since $m_{x,t}=m_x+tK_x(Yv_x)$ and $|z_+-w_+|\le|z-w|$, the envelope ensures that both bounds in~\eqref{eq:E-compatibility} vary continuously with $t$. Strict inequalities therefore remain satisfied for sufficiently small positive and negative $t$, and the constructions above provide compatible target laws throughout that interval. Thus every bounded source score is admissible in these cases, as it is in the unrestricted cases. Since bounded scores are dense in $\mathcal H$, the source tangent space is $\mathcal H$.
\end{proof}

\subsubsection*{At the boundary of compatibility}
When a compatibility inequality holds with equality, some source perturbations are no longer admissible. We characterize the tangent space generated by submodels that remain compatible for both positive and negative values of $t$. For bounded outcomes, rescale the support to $[0,1]$. For outcomes bounded only below, retain only the lower constraint. Assume first that exactly one inequality holds with equality and the other, when present, is strict. For a source score $s$, define
\[
 A_O=\frac{I_1}{\pi_1}(Y-m_1)-\frac{I_2}{\pi_2}(Y-m_2),\quad
 D_s=\E_\pi(A_Os\mid L),\quad
 w_s=u+H^\top\dot\beta,\quad
 Z=\{\delta=0\}.
\]
Here $D_s$ gives the first-order change in the conditional contrast, $w_s$ describes the first-order relative change in the induced target covariate law, and $Z$ contains the covariate values where $m_1=m_2$. Set $(f,c)=(\delta_-,-\1(\delta<0))$ for the lower constraint and $(f,c)=(\delta_+,\1(\delta>0))$ for the upper constraint, and define
\[
 B_f=\E_1(rfH^\top)J^{-1},\qquad
 a_O=r(f-B_fH)+rcA_O,\qquad
 \mathcal H_Z=\{s\in\mathcal H:D_s=0\text{ on }Z\}.
\]

\begin{sproposition}[Tangent space at a compatibility boundary]\label{prop:E-boundary}
Under Condition~\ref{cond:E-local} and the target model of Proposition~\ref{prop:E-compatibility}, the source tangent space with exactly one active inequality is
\[
 \mathcal T_{\rm bi}=\mathcal H_Z\cap a_O^\perp.
\]
Thus its scores satisfy $D_s=0$ on $Z$ and $\E_\pi(a_Os)=0$. The efficient influence function derived for the full space $\mathcal H$ may therefore change at the boundary. If both bounded-support inequalities are active, the source outcomes are deterministic given $L$, take opposite endpoint values, and both transported-mean derivatives vanish on the two-sided tangent space. These conclusions concern two-sided submodels and do not establish inference under one-sided alternatives.
\end{sproposition}
\begin{proof}
The uniform differentiation result in Lemma~\ref{lem:E-derivative} gives the following right derivatives at $t=0$,
\begin{align*}
 \partial_+\E_{0,t}(\delta_t)_+&=\E_0\{\1(\delta>0)(\delta w_s+D_s)+\1_Z(D_s)_+\},\\
 \partial_+\E_{0,t}(-\delta_t)_+&=\E_0\{\1(\delta<0)(-\delta w_s-D_s)+\1_Z(-D_s)_+\}.
\end{align*}
Away from $Z$, these are the usual derivatives for the corresponding sign of $\delta$. On $Z$, the positive-part terms account for a contrast that starts at zero. At an active constraint, the relevant expectation cannot increase in either direction, so its right derivatives for $s$ and $-s$ must both be nonpositive. Adding them gives $\E_0(\1_Z|D_s|)\le0$, hence $D_s=0$ on $Z$. The two derivatives then reduce to $\langle a_O,s\rangle_\pi$ and its negative, forcing $\langle a_O,s\rangle_\pi=0$. This proves the necessary restrictions. Since $c=0$ on $Z$, we also have $a_O\in\mathcal H_Z$.

To prove sufficiency, we first construct bounded approximations that preserve $D_s=0$ on $Z$. Put $\tau=\E_\pi(A_O^2\mid L)=\sum_xK_x(Y-m_x)^2/\pi_x$, with $0/0=0$ below. Conditional Cauchy-Schwarz gives
\[
 \frac{D_s^2}{\tau}\le\E_\pi\{(I_1v_1+I_2v_2)^2\mid L\},
 \qquad
 s\longmapsto s-\1_Z\frac{D_s}{\tau}A_O
\]
as the corresponding bound and orthogonal projection onto $\mathcal H_Z$. Truncate and recenter the scores, restrict the outcome components to sets with bounded conditional first and second moments, and require $\tau\ge1/j$ where $\tau>0$ on $Z$. For bounded outcomes, the displayed projection then gives bounded corrections. On a half-line, instead use
\[
 A_M=\frac{I_1}{\pi_1}\{C_M(Y)-K_1C_M\}
     -\frac{I_2}{\pi_2}\{C_M(Y)-K_2C_M\},
 \qquad
 \tau_M=\sum_x\frac{\Cov_{K_x}(Y,C_M(Y))}{\pi_x},
\]
where $C_M$ truncates at $\pm M$. Then $\tau_M\uparrow\tau$ and $\E_\pi(A_M^2\mid L)\le\tau_M$. Restricting further to $\tau_M\ge\tau/2$, subtracting $\1_ZD_sA_M/\tau_M$ sets the contrast derivative to zero, with squared correction norm at most $2\E_1(\1_ZD_s^2/\tau)$. Applied to approximations of a score in $\mathcal H_Z$, this bound tends to zero by the conditional inequality above. Removing the restrictions successively therefore gives bounded scores dense in $\mathcal H_Z$. Off $Z$, also restrict outcome scores to $|\delta|\ge1/j$ and, for bounded outcomes, $|\delta|\le1-1/j$. These restrictions allow small perturbations to preserve signs. Where $|\delta|=1$, the outcomes are already deterministic and their conditional laws remain unchanged.

Suppose $a_O\ne0$. Choose a bounded score $b$ from these approximations with $\langle a_O,b\rangle_\pi\ne0$, and let $s_j\to s\in\mathcal H_Z\cap a_O^\perp$. Use the source factors $1+tu_j+zu_b$ and $1+tv_{xj}+zv_{xb}$. Because signs and equality on $Z$ are preserved, the expectation in the active constraint is continuously differentiable in $(t,z)$, with nonzero derivative in $z$. The implicit function theorem therefore supplies a correction $z(t)$ that keeps this expectation fixed, with
\[
 z'(0)=-\frac{\langle a_O,s_j\rangle_\pi}{\langle a_O,b\rangle_\pi}.
\]
The resulting score is $s_j+z'(0)b$, which converges to $s$ because $\langle a_O,s_j\rangle_\pi\to0$. The other inequality remains strict by continuity.

If $a_O=0$, its orthogonal covariate and outcome components must both vanish. Thus $f=B_fH$ and the source outcomes are deterministic wherever $c\ne0$. The constructed submodels preserve signs and equality on $Z$, so $f$ remains unchanged. Calibration then gives $\E_{1,t}(r_{\beta_t}f)=B_f\bar\eta$ exactly, and no additional correction is needed. In both cases, Proposition~\ref{prop:E-compatibility} ensures compatibility and the bounded source density ratios ensure~\eqref{eq:E-path-ui}. Every score in $\mathcal H_Z\cap a_O^\perp$ is therefore a limit of admissible scores, proving the tangent-space equality.

Finally, if both bounded-support inequalities are active, their sum gives $\E_0|\delta|=1$. Since $|\delta|\le1$, we have $|\delta|=1$ almost surely. The source outcomes are consequently deterministic at opposite endpoints, with $m_2=\delta_-$ and $m_1=\delta_+$. Their conditional means have zero first-order outcome derivatives. The two active constraints then force $\dot\nu_2=0$ and $\dot\nu_1=0$ along every admissible two-sided submodel. Rescaling gives the same conclusion on $[\ell,u]$.
\end{proof}

\subsubsection*{Canonical gradient and source efficiency}
\begin{stheorem}[Complete statement of Theorem~\ref{thm:source_eif}]\label{thm:E-main-eif}
Assume the source design of Web Appendix~\ref{webapp:randomization_designs}, the calibrated source model, Condition~\ref{cond:E-local}, and the full source tangent space~\eqref{eq:E-full-tangent}. Hold $\zeta$ and the known randomization law $R_{1,N}(\cdot\mid\mathbf G,D)$ fixed. The canonical source gradient of $\nu_x$, $x=1,2$, is
\begin{equation}\label{eq:E-eif}
 \phi_x(O)=r(L)\left[\frac{I_x}{\pi_x(G)}\{Y-m_x(L)\}+m_x(L)-B_xH(L)\right].
\end{equation}
For regular estimators of $\boldsymbol\nu$ with finite-variance limiting distributions, the covariance lower bound on the $\sqrt N$ scale is $\Omega_{\rm src}=\Var_\pi(\boldsymbol\phi)$. If the conditions of Lemma~\ref{thm:D-main-expansion} hold with $a_x=m_x$ and $\widehat\zeta=\zeta$, then T-MAIC is regular along the admissible submodels and attains this bound.
\end{stheorem}
\begin{proof}
Consider first a scalar submodel with bounded score $s=u(L)+I_1v_1(L,Y)+I_2v_2(L,Y)$. Since $\eta$ is fixed, differentiating the calibration equations gives
\[
 0=\left.\frac{d}{dt}\E_{1,t}(r_{\beta_t}H)\right|_{t=0}
   =\E_1(rHu)+J\dot\beta,
 \qquad
 \dot\beta=-J^{-1}\E_1(rHu).
\]
Also, $\dot m_x=K_x\{(Y-m_x)v_x\}$ because $K_xv_x=0$. Differentiating $\nu_{x,t}=\E_{1,t}(r_{\beta_t}m_{x,t})$ therefore gives
\begin{align*}
 \dot\nu_x
 &=\E_1(rm_xu)+\E_1(rm_xH^\top)\dot\beta
   +\E_1\!\left[rK_x\{(Y-m_x)v_x\}\right]\\
 &=\E_1\{r(m_x-B_xH)u\}
   +\E_1\!\left[rK_x\{(Y-m_x)v_x\}\right],
\end{align*}
where $\E_1(rm_xH^\top)J^{-1}=B_x$. Lemma~\ref{lem:E-derivative} justifies the same derivative for the admissible DQM submodels.

We now express this derivative as an inner product with the observed-data score. Conditional centering removes the products involving $u(Y-m_x)$ and $(m_x-B_xH)v_y$, while $I_xI_y=0$ for $x\ne y$. Consequently,
\begin{align*}
 \E_\pi(\phi_xs)
 &=\E_1\{r(m_x-B_xH)u\}
   +\E_1\!\left[\pi_x\frac{r}{\pi_x}K_x\{(Y-m_x)v_x\}\right]\\
 &=\dot\nu_x.
\end{align*}
It remains to check that $\phi_x$ belongs to $\mathcal H$. The intercept identity $Je_0=\bar\eta$ gives
\[
 B_x\bar\eta=B_xJe_0=\E_1(rm_x)=\nu_x,
 \qquad
 \E_1\{r(m_x-B_xH)\}=0.
\]
Moreover, $K_x\{r(Y-m_x)/\pi_x\}=0$, and Condition~\ref{cond:E-local}, conditional Jensen's inequality and assignment positivity give finite second moments. Thus $\phi_x\in\mathcal H$. The inner-product identity extends from bounded scores to their $L_2$ limits, so $\phi_x$ represents the derivative on the entire tangent space. Since it also belongs to that space, it is the canonical gradient.

For the covariance, put $f_x=r(m_x-B_xH)$ and $\sigma_x^2=K_x(Y-m_x)^2$. Conditional on $L$, the two residual components have mean zero, variances $r^2\sigma_x^2/\pi_x$, and zero covariance because $I_1I_2=0$. The law of total covariance therefore gives
\begin{equation}\label{eq:E-bound-matrix}
 \Omega_{\rm src}
 =\E_1(\boldsymbol f\boldsymbol f^\top)
  +\diag_{x=1,2}\E_1(r^2\sigma_x^2/\pi_x).
\end{equation}

Lemma~\ref{lem:E-car-lan} below establishes local asymptotic normality for the source experiment under CAR, with information $\E_\pi(s^2)$ along a scalar submodel. The information inequality for regular estimators therefore applies \citep[Chapter~8]{supp-vanderVaart1998}. For a scalar contrast $\psi=d^\top\boldsymbol\nu$, with gradient $\phi_\psi=d^\top\boldsymbol\phi$, it gives
\[
 \Var(Z)\ge
 \frac{\dot\psi_s^{\,2}}{\E_\pi(s^2)}
 =\frac{\{\E_\pi(\phi_\psi s)\}^2}{\E_\pi(s^2)}
\]
for every bounded admissible score with positive information, where $Z$ is the limiting centered estimator. Taking bounded scores approaching $\phi_\psi$ gives $\Var(Z)\ge\E_\pi(\phi_\psi^2)$. Applying this to every $d$ proves the matrix bound.

Finally, $a_x=m_x$ gives $b_x=0$ and $\varphi_x^{\rm H}=\phi_x$. Lemma~\ref{thm:D-main-expansion}, with the target quantities fixed, yields
\[
 \sqrt N(\widehat{\boldsymbol\nu}^{\rm H}-\boldsymbol\nu)
 =N^{-1/2}\sum_i\boldsymbol\phi(O_i)+o_p(1).
\]
Lemma~\ref{lem:D-centered-row-clt} gives a centered Gaussian limit with covariance $\Omega_{\rm src}$. To establish regularity, apply the same lemma jointly to $\boldsymbol\phi$ and the score vector $s$ of any admissible submodel. Their cross covariance is $\E_\pi(\boldsymbol\phi s^\top)=\dot{\boldsymbol\nu}$. Under local alternatives $t_N=h_N/\sqrt N$ with $h_N\to h$, LAN and change of measure shift the limiting mean by $\dot{\boldsymbol\nu}h$, while contiguity preserves the negligible remainder. Lemma~\ref{lem:E-derivative} gives the same shift in the parameter,
\[
 \sqrt N(\boldsymbol\nu_{t_N}-\boldsymbol\nu)
 \longrightarrow\dot{\boldsymbol\nu}h.
\]
Subtracting this shift leaves the limit $N(0,\Omega_{\rm src})$, independently of the submodel and local direction. This proves regularity and attainment.
\end{proof}

Under the conditions of Corollary~\ref{cor:D-main-normality}, equation~(\ref{eq:generic_source_covariance}) decomposes the source covariance of T-MAIC into $\Omega_{\rm src}$ and two positive semidefinite terms. The theorem above identifies $\Omega_{\rm src}$ as the source efficiency bound when the tangent space is $\mathcal H$. Both additional terms vanish when $a_x=m_x$.

\paragraph{Local likelihood under CAR.}
The following lemma justifies using $\E_\pi(ss^\top)$ as the information matrix despite dependence between treatment assignments.
\begin{slemma}[Local asymptotic normality under CAR]\label{lem:E-car-lan}
Under the source design of Web Appendix~\ref{webapp:randomization_designs}, consider an admissible finite-dimensional DQM submodel with score vector $s$. Let $p_{t,N}$ denote the density of the observed source sample along this submodel. For every $h_N\to h$,
\[
\begin{aligned}
 \log\frac{p_{h_N/\sqrt N,N}}{p_{0,N}}
 &=h_N^\top N^{-1/2}\sum_i s(O_i)
  -\frac12h_N^\top\mathcal I h_N+o_p(1),\\
 N^{-1/2}\sum_i s(O_i)&\rightsquigarrow N(0,\mathcal I),
 \qquad \mathcal I=\E_\pi(ss^\top).
\end{aligned}
\]
\end{slemma}
\begin{proof}
Write $q_{1,t}$ and $k_{x,t}$ for the covariate and conditional outcome densities. The observed sample density factors as
\[
 p_{t,N}(\mathbf l,\mathbf x,\mathbf y\mid D)
 =R_{1,N}(\mathbf x\mid\mathbf g,D)
  \prod_{i=1}^N q_{1,t}(l_i)k_{x_i,t}(y_i\mid l_i).
\]
The randomization factor is identical at every $t$, so it cancels from the likelihood ratio. For bounded scores, the submodels defined above therefore give
\[
 \log\frac{p_{h_N/\sqrt N,N}}{p_{0,N}}
 =\sum_i\log(1+h_N^\top u_i/\sqrt N)
  +\sum_{i,x}I_{xi}\log(1+h_N^\top v_{xi}/\sqrt N).
\]
Taylor expansion gives the stated linear term and a quadratic term converging to $\mathcal I$ by the covariate and assignment-weighted laws of large numbers. Boundedness makes the total third-order remainder $O(N^{-1/2})$. Since $K_xv_x=0$, the score has the same conditional mean $\E_1(u\mid G)$ in both arms. Lemma~\ref{lem:D-centered-row-clt} therefore gives the required Gaussian limit without an imbalance CLT.

For general DQM submodels, truncate and recenter the marginal and conditional scores to obtain bounded approximations. To compare the corresponding sample laws, generate independent draws from $K_1$ and $K_2$ conditional on each $L$, apply the common randomization rule, and retain the assigned outcome. This construction has exactly the required observed law. The product and marginalization inequalities for Hellinger distance give
\[
 H^2(\mathbb P_{P,N},\mathbb P_{P',N})
 \le N\sum_{x=1}^2H^2(Q_1K_x,Q'_1K'_x),
\]
where $\mathbb P_{P,N}$ and $\mathbb P_{P',N}$ are the observed sample laws under two source distributions. At local parameters $h_N/\sqrt N$, DQM bounds the limiting right-hand side by a constant times the squared distance between the factor scores. This tends to zero as the bounded approximations improve. The corresponding normalized score sums also approach each other in $L_2$, because the covariate rows are iid and conditional outcome centering removes cross-row covariances. These approximations transfer the bounded-score LAN expansion to the admissible DQM submodels, including convergent sequences $h_N\to h$. Any local mass outside the support of the base sample law is $o(1)$ by the same comparison.
\end{proof}

\subsection{Bernoulli comparisons with two-stage MAIC and Chen's entropy balancing}\label{app:competitors}\label{webapp:method_comparison}

We establish conditions under which two-stage MAIC \citep{supp-remiro2022two} and the entropy-balancing estimator of \citet*{supp-chen2023entropy} are first-order equivalent to T-MAIC with $a_x=m_x$. Throughout this subsection, source treatment assignment follows homogeneous Bernoulli randomization with probabilities $0<\pi_x<1$. All estimators use the same correctly specified density-ratio model, calibration functions $H$, and target summaries. We compare their normalized transported means and the corresponding anchored or unanchored treatment-effect estimates. Assume Condition~\ref{cond:D-moments} for $a_x=0$ and $a_x=m_x$, together with Condition~\ref{ass:target_release}.

Write
\[
 f_x(L)=r(L)\{m_x(L)-\nu_x\},\qquad
 f_\delta=\pi_2f_1+\pi_1f_2,\qquad
 \phi_{M,x}=\varphi_x^{\mathrm H}(O;0).
\]
The oracle comparison uses the true outcome regressions but retains estimated calibration weights and the released target summaries. Its source influence function is $\phi_x$ in \eqref{eq:E-eif}, and \eqref{eq:D-observed-row} gives
\begin{equation}\label{eq:E2-common-difference}
 \phi_{M,x}-\phi_x=(I_x/\pi_x-1)f_x.
\end{equation}
As shown below, the estimators share the target contribution $B_xC_h(\widehat\eta-\eta)$. Equality of their source influence functions therefore gives first-order equivalence, meaning that their difference is $o_p(N^{-1/2})$. All function equalities below hold almost surely.

\paragraph{Two-stage MAIC.}
Two-stage MAIC \citep{supp-remiro2022two} multiplies the MAIC weights by inverse estimated treatment probabilities and normalizes the resulting weights within each arm. Let $Z(L)$ be a fixed-dimensional vector whose first coordinate is one. We estimate the treatment probabilities using a logistic regression,
\[
 p_1(L;\alpha)=\operatorname{expit}\{\alpha^\top Z(L)\},
 \qquad
 p_2(L;\alpha)=1-p_1(L;\alpha),
\]
where $\widehat\alpha$ solves
\[
 \Pn[\{I_1-p_1(L;\widehat\alpha)\}Z]=0.
\]
Under homogeneous Bernoulli randomization, $\alpha_0=\{\log(\pi_1/\pi_2),0,\ldots,0\}^\top$. The two-stage estimator is
\begin{equation}\label{eq:E2-two-stage-estimator}
 \widehat\nu_x^{2S}
 =\frac{\Pn\{I_x\widehat rY/p_x(L;\widehat\alpha)\}}
 {\Pn\{I_x\widehat r/p_x(L;\widehat\alpha)\}}.
\end{equation}

Assume that $J_Z=\E_1(ZZ^\top)$ is finite and positive definite, that $\widehat\alpha$ is finite with probability tending to one, and that $\widehat\alpha\to_p\alpha_0$. For compact neighborhoods $\mathcal B$ and $\mathcal A$ of $\beta_0$ and $\alpha_0$, also assume
\begin{equation}\label{eq:E2-logistic-envelope}
 \E_1\left[\sup_{\beta\in\mathcal B,\alpha\in\mathcal A}
 \max_x\frac{r(L;\beta)}{p_x(L;\alpha)}
 (1+\|H\|+\|Z\|)^2\{1+|Y(1,1)|+|Y(2,1)|\}\right]<\infty.
\end{equation}
This condition controls the derivatives of the weighted means with respect to both the calibration and treatment-model parameters.

\begin{sproposition}[Two-stage MAIC and equivalence to T-MAIC]\label{prop:E2-two-stage}
Let $\mathsf P_Z$ denote the $L_2(Q_1)$ projection onto $\operatorname{span}(Z)$,
\[
 \mathsf P_Z f=\E_1(fZ^\top)J_Z^{-1}Z.
\]
Under the conditions above,
\begin{equation}\label{eq:E2-two-stage-expansion}
 \widehat\nu_x^{2S}-\nu_x
 =\Pn\left[\phi_x+(I_x/\pi_x-1)\{f_x-\mathsf P_Zf_x\}\right]
 +B_xC_h(\widehat\eta-\eta)+o_p(N^{-1/2}).
\end{equation}
For $\nu_x$, two-stage MAIC is first-order equivalent to T-MAIC with $a_x=m_x$ if and only if $f_x\in\operatorname{span}(Z)$. For the contrast $\nu_1-\nu_2$, equivalence holds if and only if $f_\delta\in\operatorname{span}(Z)$. Equivalence of the vector $(\widehat\nu_1,\widehat\nu_2)^\top$ therefore requires both $f_1$ and $f_2$ to belong to this span.
\end{sproposition}

\begin{proof}
The derivative of the population logistic score at $\alpha_0$ is $-\pi_1\pi_2J_Z$. The individual score derivatives are continuous and bounded in norm by $\|Z\|^2/4$, so their empirical average converges uniformly near $\alpha_0$. Taylor expansion of the score equation around $\alpha_0$, together with consistency of $\widehat\alpha$ and nonsingularity of $J_Z$, gives
\begin{equation}\label{eq:E2-logistic-expansion}
 \widehat\alpha-\alpha_0
 =(\pi_1\pi_2J_Z)^{-1}\Pn\{(I_1-\pi_1)Z\}+o_p(N^{-1/2}).
\end{equation}

If $\alpha$ is fixed at $\alpha_0$, then $p_x(L;\alpha_0)=\pi_x$ cancels between the numerator and denominator of \eqref{eq:E2-two-stage-estimator}. The resulting estimator is exactly MAIC with the same fitted calibration weights. To obtain the effect of estimating $\alpha$, differentiate the population ratios at $(\beta_0,\alpha_0)$. The quotient rule gives
\[
 -\pi_2\E_1\{r(m_1-\nu_1)Z^\top\}
 =-\pi_2\E_1(f_1Z^\top),
 \qquad
 \pi_1\E_1\{r(m_2-\nu_2)Z^\top\}
 =\pi_1\E_1(f_2Z^\top)
\]
for arms $1$ and $2$, respectively. The centering by $\nu_x$ comes from differentiating the denominator.

Condition~\eqref{eq:E2-logistic-envelope} gives uniform convergence of the empirical derivatives near $(\beta_0,\alpha_0)$. Together with Lemma~\ref{lem:D-calibration} and \eqref{eq:E2-logistic-expansion}, it therefore justifies the expansion
\[
 \widehat\nu_x^{2S}-\widehat\nu_x^{\mathrm{MAIC}}
 =-\Pn\{(I_x/\pi_x-1)\mathsf P_Zf_x\}
 +o_p(N^{-1/2}).
\]
Combining this expression with the MAIC expansion and \eqref{eq:E2-common-difference} proves \eqref{eq:E2-two-stage-expansion}. The target contribution is unchanged because the additional first-order term depends only on the source sample.

For arm $x$, the first-order difference from oracle T-MAIC has mean zero and variance
\[
 \frac{1-\pi_x}{\pi_x}\,
 \E_1\{(f_x-\mathsf P_Zf_x)^2\}.
\]
This variance vanishes if and only if $f_x\in\operatorname{span}(Z)$. For the contrast, subtracting the two arm contributions gives
\begin{equation}\label{eq:E2-two-stage-contrast}
 \frac{I_1-\pi_1}{\pi_1\pi_2}
 \{f_\delta-\mathsf P_Zf_\delta\},
\end{equation}
whose variance is $\E_1\{(f_\delta-\mathsf P_Zf_\delta)^2\}/(\pi_1\pi_2)$. It vanishes if and only if $f_\delta\in\operatorname{span}(Z)$. In either case, a positive variance gives a nondegenerate limit for the root-$N$ estimator difference by the iid central limit theorem. The stated conditions are therefore necessary and sufficient for first-order equivalence.

The projection is taken under the source covariate distribution $Q_1$ and applies to $r(m_x-\nu_x)$. Including $m_x$ among the treatment-model regressors alone does not generally ensure equivalence.
\end{proof}

\paragraph{Chen's additional interarm balance.}
The entropy-balancing estimator of \citet{supp-chen2023entropy} matches the target moments of $H$ within each treatment arm and balances additional functions $G_C(L)$ between arms. We consider equal allocation, $\pi_1=\pi_2=1/2$, and a fixed-dimensional vector $G_C$. The weights satisfy
\begin{equation}\label{eq:E2-chen-constraints}
 \begin{gathered}
 w_x(L)=\exp\{\xi_x^\top H(L)+s_x\gamma^\top G_C(L)\},
 \qquad s_1=1,\quad s_2=-1,\\
 \Pn(I_xw_xH)=\widehat{\bar\eta}\quad(x=1,2),\qquad
 \Pn(I_1w_1G_C-I_2w_2G_C)=0.
 \end{gathered}
\end{equation}
Since $H$ contains an intercept, $\Pn(I_x\widehat w_x)=1$, and the normalized arm mean is
\[
 \widehat\nu_x^C=\Pn(I_x\widehat w_xY).
\]

Let $\Pi_H$ denote the $L_2(Q_0)$ projection onto $\operatorname{span}(H)$. Define $T_C=G_C-\Pi_HG_C$ and remove linearly dependent coordinates. These residual functions describe the additional balance requirements beyond those already imposed by $H$. Write $J_T=\E_0(T_CT_C^\top)$ and $D_C=(H^\top,T_C^\top)^\top$. If all residual functions vanish, omit $T_C$ and its associated terms.

Assume that $\E_0(\|G_C\|^2+m_1^2+m_2^2)<\infty$ and that $J_T$ is positive definite. In the residualized parameterization described below, assume that the fitted coefficients are finite with probability tending to one and converge to the population solution corresponding to $w_x=r/\pi_x$. Also assume
\begin{equation}\label{eq:E2-chen-moments}
 \E_1\left[r^2\{1+\|D_C\|^2+Y(1,1)^2+Y(2,1)^2\}\right]<\infty.
\end{equation}
Finally, assume that the supremum of
\[
 (w_1+w_2)(1+\|D_C\|^2)
 \{1+|Y(1,1)|+|Y(2,1)|\}
\]
over a compact neighborhood of the true coefficients in this parameterization has finite expectation under the source law.

\begin{sproposition}[Chen's estimator and equivalence to T-MAIC]\label{prop:E2-chen}
Let $\Pi_C$ denote the $L_2(Q_0)$ projection onto $\operatorname{span}(H,G_C)$. Under the conditions above,
\begin{equation}\label{eq:E2-chen-expansion}
 \widehat\nu_x^C-\nu_x
 =\Pn\left[\phi_x+(I_x/\pi_x-1)r\{m_x-\Pi_Cm_x\}\right]
 +B_xC_h(\widehat\eta-\eta)+o_p(N^{-1/2}).
\end{equation}
If Condition~\ref{cond:D-moments} also holds for $a_x=\Pi_Cm_x$, Chen's estimator is first-order equivalent to T-MAIC with this augmentation. The equivalence also holds for estimated augmentations satisfying \eqref{eq:D-replacement-criterion} with limit $\Pi_Cm_x$.

For $\nu_x$, equivalence to T-MAIC with $a_x=m_x$ holds if and only if $m_x\in\operatorname{span}(H,G_C)$. For the contrast $\nu_1-\nu_2$, it holds if and only if $m_1+m_2\in\operatorname{span}(H,G_C)$.
\end{sproposition}

\begin{proof}
Both arms have the same weighted $H$ totals. Subtracting $\Pi_HG_C$ from the additional balance functions therefore leaves the interarm constraints unchanged. After reparameterization, the weights can be written as
\[
 w_x(L)=\exp\{\xi_x^\top H(L)+s_x\gamma^\top T_C(L)\},
\]
where we retain the notation $\xi_x$ and $\gamma$ for the new coefficients. Their population values are $\xi_x^*=\beta_0-(\log\pi_x)e_0$ and $\gamma^*=0$.

By construction, $\E_0(HT_C^\top)=0$. The Jacobian of the two arm calibration equations and the interarm equation with respect to $(\xi_1,\xi_2,\gamma)$ is therefore
\begin{equation}\label{eq:E2-chen-jacobian}
 \begin{pmatrix}
 J&0&0\\
 0&J&0\\
 0&0&2J_T
 \end{pmatrix}.
\end{equation}
The factor $2$ arises because differentiating the interarm equation with respect to $\gamma$ adds the contributions from both arms. The moment and integrability conditions justify Taylor expansion around the population solution. Consistency of the fitted coefficients and nonsingularity of the Jacobian then give
\begin{align}
 \widehat\xi_x-\xi_x^*
 &=J^{-1}\{\widehat{\bar\eta}-\Pn(I_xrH/\pi_x)\}
 +o_p(N^{-1/2}),\label{eq:E2-chen-xi}\\
 \widehat\gamma
 &=-\tfrac12J_T^{-1}
 \Pn\{r(I_1/\pi_1-I_2/\pi_2)T_C\}
 +o_p(N^{-1/2}).\label{eq:E2-chen-gamma}
\end{align}

Let $\Pi_T$ denote projection onto the span of the retained residual functions. Orthogonality gives $\Pi_Cm_x=\Pi_Hm_x+\Pi_Tm_x$. The derivatives of the population arm mean with respect to $\xi_x$ and $\gamma$ are $\E_0(m_xH^\top)$ and $s_x\E_0(m_xT_C^\top)$, respectively. Using $\Pi_Hm_x=B_xH$ and $B_x\bar\eta=\nu_x$, Taylor expansion of $\widehat\nu_x^C$ and substitution of \eqref{eq:E2-chen-xi} and \eqref{eq:E2-chen-gamma} give
\[
 \begin{aligned}
 \widehat\nu_x^C-\nu_x
 &=
 \Pn\left[
 \frac{I_x}{\pi_x}r\{Y-\Pi_Hm_x\}
 -\frac{s_x}{2}r
 \left(\frac{I_1}{\pi_1}-\frac{I_2}{\pi_2}\right)\Pi_Tm_x
 \right]\\
 &\quad+B_xC_h(\widehat\eta-\eta)+o_p(N^{-1/2}).
 \end{aligned}
\]
Under equal allocation,
\[
 \frac{s_x}{2}
 \left(\frac{I_1}{\pi_1}-\frac{I_2}{\pi_2}\right)
 =\frac{I_x}{\pi_x}-1.
\]
Combining this identity with the expression for $\phi_x$ proves \eqref{eq:E2-chen-expansion}.

Because the projection space contains the intercept,
\[
 \E_0(\Pi_Cm_x)=\E_0m_x=\nu_x,
 \qquad b_x(\Pi_Cm_x)=0.
\]
Substitution into \eqref{eq:D-observed-row} proves equivalence to T-MAIC with augmentation $\Pi_Cm_x$.

For arm $x$, the first-order difference from oracle T-MAIC has variance
\[
 \E_1\left[r^2\{m_x-\Pi_Cm_x\}^2\right].
\]
Since $r>0$, this variance vanishes if and only if $m_x\in\operatorname{span}(H,G_C)$. For the contrast, the first-order difference is
\begin{equation}\label{eq:E2-chen-contrast}
 2(I_1-1/2)r\{m_1+m_2-\Pi_C(m_1+m_2)\}.
\end{equation}
Its variance vanishes if and only if $m_1+m_2$ belongs to the same span. As in the two-stage comparison, the iid central limit theorem makes these conditions necessary and sufficient for first-order equivalence.
\end{proof}

\paragraph{Equivalence for the treatment effect.}
For estimators using the same target summaries, the delta method extends the equivalence conditions for $\nu_1$ and $\nu_1-\nu_2$ to the unanchored and anchored effects, respectively. These conditions are also necessary when the corresponding derivative of $g$ is nonzero. Under the conditions of Theorem~\ref{thm:E-main-eif}, if equivalence also holds along its local submodels, the estimators attain the same source efficiency bound with target summaries fixed.

\section{Variance estimation and target-summary inference}\label{app:revised:F}
\subsection{Source covariance estimation and delta-method inference}\label{app:inference}

We give the variance estimators used in main equation~(\ref{eq:treatment_effect_inference}). Write $N=n_1$ and let $\boldsymbol\varphi^{\rm H}$ be the limiting source row in Lemma~\ref{thm:D-main-expansion}. The source covariance is $\Omega=\Omega_{\mathsf B}^{\rm H}$ under $(\mathsf B_\pi)$, or $\Omega=\Omega_U^{\rm H}$ under universality, which does not require $(\mathsf B_\pi)$.

An observable estimate of the source row is
\begin{align*}
 \widehat J&=\Pn(\widehat rHH^\top),&
 \widehat B_x&=\Pn\left(\widehat r\frac{I_xYH^\top}{\pi_x}\right)\widehat J^{-1},\\
 \widehat b_x&=\frac{\Pn\{\widehat r I_x(Y-\widehat a_x)/\pi_x\}}{\Pn(\widehat r I_x/\pi_x)},&
 \widehat\varphi_x^{\rm H}&=\widehat r\left[\frac{I_x}{\pi_x}(Y-\widehat a_x-\widehat b_x)+\widehat a_x+\widehat b_x-\widehat B_xH\right],
\end{align*}
using fold-specific predictions when appropriate. Let $\widehat V_{\rm row}$ be the empirically centered covariance of these rows, and define
\[
 \widehat D_\pi=\diag_g\left\{\frac{n(g)}N\pi_1(g)\pi_2(g)\right\},\qquad
 \overline{\boldsymbol\varphi}_{xg}=\frac1{n_x(g)}\sum_{i:X_i=x,G_i=g}\widehat{\boldsymbol\varphi}^{\rm H}_i,\qquad
 \widehat\Lambda_{\cdot g}=\overline{\boldsymbol\varphi}_{1g}-\overline{\boldsymbol\varphi}_{2g}.
\]

\begin{sproposition}[Consistent source covariance]\label{prop:F-source-variance}
Assume Condition~\ref{ass:source_design}, finite second moments of $\boldsymbol\varphi^{\rm H}$, and
\begin{equation}\label{eq:F-row-l2}
 \Pn\|\widehat{\boldsymbol\varphi}^{\rm H}-\boldsymbol\varphi^{\rm H}\|^2=o_p(1).
\end{equation}
Under $(\mathsf B_\pi)$, if $\widehat\Sigma_\Delta\to_p\Sigma_\Delta$, then
\begin{equation}\label{eq:F-design-variance}
 \widehat\Omega=\widehat V_{\rm row}+\widehat\Lambda(\widehat\Sigma_\Delta-\widehat D_\pi)\widehat\Lambda^\top\to_p\Omega_{\mathsf B}^{\rm H}.
\end{equation}
Under universality, $\widehat V_{\rm row}\to_p\Omega_U^{\rm H}$ without the need of estimating $\Sigma_\Delta$.
\end{sproposition}
\begin{proof}
Lemma~\ref{lem:assignment_lln} gives convergence of fixed-row cell means and second moments. Equation~\eqref{eq:F-row-l2} transfers these limits to the fitted rows by Cauchy--Schwarz. In particular, $\widehat\Lambda\to_p\Lambda$, since the conditional arm-mean difference equals $\E_1(\boldsymbol v\mid G=g)$. The decomposition in Web Appendix~\ref{webapp:universal_applicability} gives $\Omega_{\mathsf B}^{\rm H}=\Var_\pi(\boldsymbol\varphi^{\rm H})+\Lambda(\Sigma_\Delta-D_\pi)\Lambda^\top$. Under universality, $\Lambda=0$ and $\Omega_U^{\rm H}=\Var_\pi(\boldsymbol\varphi^{\rm H})$.
\end{proof}

Sufficient conditions for~\eqref{eq:F-row-l2} are consistency of $\widehat J,\widehat B_x,\widehat b_x$, $\Pn(\widehat r^2+\|\widehat rH\|^2)=O_p(1)$, and
\begin{align}
 \Pn\{\widehat r^2(\widehat a_x-a_x)^2\}&=o_p(1),\label{eq:F-fit-l2}\\
 \Pn\left[(\widehat r-r)^2\{1+|Y|+|a_x|+\|H\|\}^2\right]&=o_p(1).\label{eq:F-tilt-l2}
\end{align}
The implication follows by expanding the row difference and using positivity. The fitting conditions in Web Appendices~\ref{app:replacement}--\ref{app:cross_fitting} must therefore hold at this squared-error strength. First-order replacement alone is insufficient. Consistency of $\widehat B_x$ and $\widehat b_x$ follows from the corresponding weighted laws of large numbers and residual-ratio limit.

Bernoulli randomization permits $\widehat\Sigma_\Delta=\widehat D_\pi$, and bounded stratified permuted blocks permit $\widehat\Sigma_\Delta=0$. Other designs require a justified covariance estimate, which the imbalance CLT alone does not provide. Using the Bernoulli formula instead gives limiting error $\Lambda(D_\pi-\Sigma_\Delta)\Lambda^\top$. Empty cells use a fixed convention on events of vanishing probability. Projection of $\widehat\Omega$ onto the positive semidefinite cone preserves consistency.

\begin{scorollary}[Target propagation and Wald inference]\label{thm:F-target-inference}
Assume Lemma~\ref{thm:D-main-expansion} and the applicable source CLT hold for the actual implementation using $\widehat\zeta$, including nuisance fitting. Suppose the independent target release satisfies $\sqrt{n_0}(\widehat\zeta-\zeta)\rightsquigarrow N(0,\Sigma_0)$, with $n_s/n\to\kappa_s\in(0,1)$ and $n=n_0+n_1$. For $\theta=\mathcal T(\boldsymbol\nu,\zeta)$, with $\mathcal T$ continuously differentiable near the truth, define
\[
 d=\nabla_{\boldsymbol\nu}\mathcal T,\qquad t=\nabla_\zeta\mathcal T,\qquad u=(d^\top B_h,0,0)^\top,\qquad q=t+u.
\]
Then
\begin{align}
 \widehat\theta^{\rm H}-\theta&=d^\top\Pn\boldsymbol\varphi^{\rm H}+q^\top(\widehat\zeta-\zeta)+o_p(n^{-1/2}),\label{eq:F-effect-expansion}\\
 \sqrt n(\widehat\theta^{\rm H}-\theta)&\rightsquigarrow N(0,V),\qquad V=\frac{d^\top\Omega d}{\kappa_1}+\frac{q^\top\Sigma_0q}{\kappa_0}.\label{eq:F-total-variance}
\end{align}
If $V>0$, consistent plug-in coefficients, source covariance and target quadratic form yield
\[
 \widehat{\rm se}^{\,2}=\frac{\widehat d^\top\widehat\Omega\widehat d}{n_1}+\frac{\widehat q^\top\widehat\Sigma_0\widehat q}{n_0},\qquad
 \widehat\theta^{\rm H}\pm z_{1-\alpha/2}\widehat{\rm se},
\]
with $n\widehat{\rm se}^{\,2}\to_p V$ and limiting coverage $1-\alpha$.
\end{scorollary}
\begin{proof}
Apply the delta method to $\widehat{\boldsymbol\nu}^{\rm H}-\boldsymbol\nu=\Pn\boldsymbol\varphi^{\rm H}+B_h(\widehat\eta-\eta)+o_p(n^{-1/2})$. The limiting source rows involve only source data and fixed functions, so their sum is independent of the target release. The independent CLTs give~\eqref{eq:F-total-variance}, and Slutsky's theorem gives coverage.
\end{proof}

For unanchored and anchored identification, respectively, the gradients are
\begin{align*}
 d_U&=(g'(\nu_1),0)^\top,&q_U^\top&=(g'(\nu_1)B_{1,h},-g'(\mu_0),0),\\
 d_A&=g'(w)(1,-1)^\top,&q_A^\top&=(g'(w)(B_{1,h}-B_{2,h}),-g'(\mu_0),g'(w)),
\end{align*}
where $w=\mu_2+\nu_1-\nu_2$. Anchored transportability applies to the additive conditional contrast before applying $g$. It does not equate the target and transported source contrasts on a nonlinear link scale. The true link arguments must lie in its interior, independently of the positive-variance condition. If an estimated argument is outside the domain, set the effect and standard error to zero and the interval to $[0,0]$. Consistency makes this event negligible, including for the logit domain $(0,1)$, so the asymptotic conclusions are unchanged. Previously specified conventions for other exceptional events remain in force.

\subsection{Full omission, partial omission, and covariance bounds}\label{app:target_covariance_bounds}

Following \citet[Section~2.4]{supp-cheng2020statistical}, we consider full omission (FO), partial omission (PO), and a Cauchy--Schwarz (CS) bound when target covariances are unavailable. Let $\Omega^{(0)}$ be the source covariance with the density ratio held fixed, using the same two-ratio normalization and augmentation. Its row is
\[
 \varphi_x^{(0)}=r\left[\frac{I_x}{\pi_x}(Y-a_x-b_x)+a_x-A_x\right],\qquad A_x=\E_1(ra_x),\qquad b_x=\nu_x-A_x.
\]
Its covariance is calculated using the same design correction as above, rather than automatically using the marginal row covariance. The working variances are
\[
 V_{\rm FO}=\frac{d^\top\Omega^{(0)}d}{\kappa_1}+\frac{t^\top\Sigma_0t}{\kappa_0},\qquad
 V_{\rm PO}=\frac{d^\top\Omega d}{\kappa_1}+\frac{t^\top\Sigma_0t}{\kappa_0}.
\]
FO omits calibration estimation from both contributions. PO retains its source effect but omits the target loading $u$. Consequently,
\begin{align*}
 V-V_{\rm PO}&=\frac{u^\top\Sigma_0u+2t^\top\Sigma_0u}{\kappa_0},\\
 V-V_{\rm FO}&=\frac{d^\top(\Omega-\Omega^{(0)})d}{\kappa_1}+V-V_{\rm PO}.
\end{align*}
Neither difference has a fixed sign, so FO and PO are not generally conservative.

If $A=t^\top\Sigma_0t$ and $C=u^\top\Sigma_0u$ are consistently estimable, Cauchy--Schwarz gives
\begin{equation}\label{eq:F-cs}
 V\le V_{\rm CS}:=\frac{d^\top\Omega d}{\kappa_1}+\frac{(\sqrt A+\sqrt C)^2}{\kappa_0},
\end{equation}
since $|t^\top\Sigma_0u|\le\sqrt{AC}$. Under the preceding CLT, replacing $\widehat{\rm se}$ by $\sqrt{\widehat V_{\rm CS}/n}$, with $\widehat V_{\rm CS}\to_p V_{\rm CS}>0$, yields limiting coverage at least $1-\alpha$, because the standardized error has limiting variance $V/V_{\rm CS}\le1$. Coverage tends to one if $V=0$. More generally, $q=\sum_jq_j$ and bounds $q_j^\top\Sigma_0q_j\le A_j$ give $q^\top\Sigma_0q\le(\sum_j\sqrt{A_j})^2$.

Here $A$ involves the outcome covariance block and $C$ the covariate covariance block. CS bounds their missing cross block. Missing within-block covariances require additional component bounds, including any unavailable covariance between target arm means for anchored inference. When $\widehat\eta$ is the iid empirical mean of $h(L)$, its block is $\Sigma_{\eta\eta}=\Var_0(h)=\E_1\{r(h-\eta)(h-\eta)^\top\}$ and can be estimated from transported source covariates. This substitution need not hold for adjusted or noisy summaries. The target CLT alone does not supply the required covariance information.

\clearpage
\section{Additional simulation studies}
\label{app:additional_simulations}

The complete results of all four simulation studies are available in an \href{https://94enrico.github.io/TMAIC/}{interactive supplement}, allowing readers to explore bias, empirical variance, relative efficiency, confidence interval coverage and length, estimator availability, and model-fitting failures across simulation scenarios. Below, we present Studies~3 and~4, which complement Studies~1 and~2 in the main text.

\subsection{Study 3: Binary outcomes and nonlinear effects}
\label{sec:sim_binary_outcomes}

We extended Study~2 to binary outcomes, evaluating relative efficiency (RE) and coverage of \(95\%\) confidence intervals for \(\theta_A\) and \(\theta_U\) on the risk difference and log odds ratio scales. We retained the same sample sizes, covariate distributions and randomization schemes. Conditional risks were generated as
\[
m_x(L)=\operatorname{expit}\{\alpha_x+.90\chi(L)+.40c_x\psi(L)\},
\qquad c_1=1,\quad c_0=c_2=-1,
\]
with intercepts determined by numerical integration to reproduce the marginal target risks reported in Web Tables~\ref{tab:sim_binary_rd} and~\ref{tab:sim_binary_logor}. The more and less frequent event profiles yielded marginal risk differences of \(0.0702\) and \(0.0390\), respectively, and a common log odds ratio of \(0.2877\). Within each profile, the anchored and unanchored estimands coincide on both scales.

We compared MAIC with T-MAIC using logistic regression, binomial generalized additive models (GAM) or probability forests (RF), with oracle T-MAIC as a benchmark. Both logistic regression and GAM contain the true linear predictor. As in Study~2, we fitted these models separately using all observations in each source arm and used five-fold cross-fitting for RF. We retained the same four approaches to variance estimation.

Web Tables~\ref{tab:sim_binary_rd} and~\ref{tab:sim_binary_logor} focus on source allocation \(1{:}3\). With less frequent events and \(n_s=100\), 118 of 5,000 treatment-1 samples had no events and 1,779 exhibited complete separation in the unpenalized component of the GAM. The inner fit converged in all 3,103 remaining samples, but the outer optimization of the smoothing parameters by restricted maximum likelihood failed in 2,738 (\(54.76\%\) of all replications). The optimizer reported a failed step in 2,677 cases and reached its iteration limit in 61. Requiring convergence at both stages left 365 valid unanchored risk differences (\(7.30\%\)). In 43 of these replications the GAM failed in arm~2, leaving 322 anchored estimates (\(6.44\%\)). Availability reached \(99.34\%\) for both estimands at \(n_s=400\).

Estimation on the log odds ratio scale additionally requires both estimated marginal risks to lie in \((0,1)\). Under anchored identification, the reconstructed treatment-1 risk can fall outside this interval even when both transported means lie within it. In the same scenario, the reconstructed risk fell outside \((0,1)\) in 260 of 5,000 replications for MAIC and 218 for oracle T-MAIC. For GAM, only five of the 322 otherwise available anchored estimates were lost at this stage. At \(n_s\geq800\), all methods yielded valid point estimates in every replication on both scales.

Efficiency gains were generally smaller than for continuous outcomes in Study~2. At \(n_s=1600\), logistic regression and GAM yielded comparable gains for the unanchored log odds ratio, both achieving RE of \(1.11\) with more frequent events and \(1.06\) with less frequent events, compared with \(1.07\) and \(1.01\) for RF, respectively.

Coverage was calculated among available intervals and should therefore be interpreted alongside estimator availability. At \(n_s=100\), undercoverage on the risk difference scale was most pronounced in the unanchored comparison with less frequent events. Despite little empirical bias, coverage under Full was \(86.1\%\) for MAIC and \(88.6\%\) for oracle T-MAIC, with mean estimated standard errors equal to \(88.3\%\) and \(91.3\%\) of their empirical standard deviations, respectively. On the log odds ratio scale, coverage under Full ranged from \(90.7\%\) to \(98.1\%\) across the displayed settings.

By \(n_s=1600\), coverage under Full ranged from \(93.3\%\) to \(94.9\%\) for the risk difference and from \(93.6\%\) to \(95.2\%\) for the log odds ratio. Coverage under FO and PO differed from Full by at most \(0.3\) percentage points, whereas CS increased coverage by \(0.6\) to \(1.5\) percentage points.

\subsection{Study 4: Randomization universality}
\label{sec:sim_study1}

We set \(n_0=n_1\in\{100,200,400,800,1600\}\) and define two equally likely randomization strata by \(G=\1(Z>0)\). We focus on the transported contrast \(\delta_{12}=\nu_1-\nu_2\) to examine source-randomization effects without the additional uncertainty from target outcome means, using the six designs in Web Table~\ref{tab:sim1_randomization}. We compare MAIC, oracle T-MAIC, and T-MAIC with correctly specified ordinary least squares augmentation using five-fold cross-fitting. 

\begin{figure}[H]
\centering
\includegraphics[width=\linewidth]{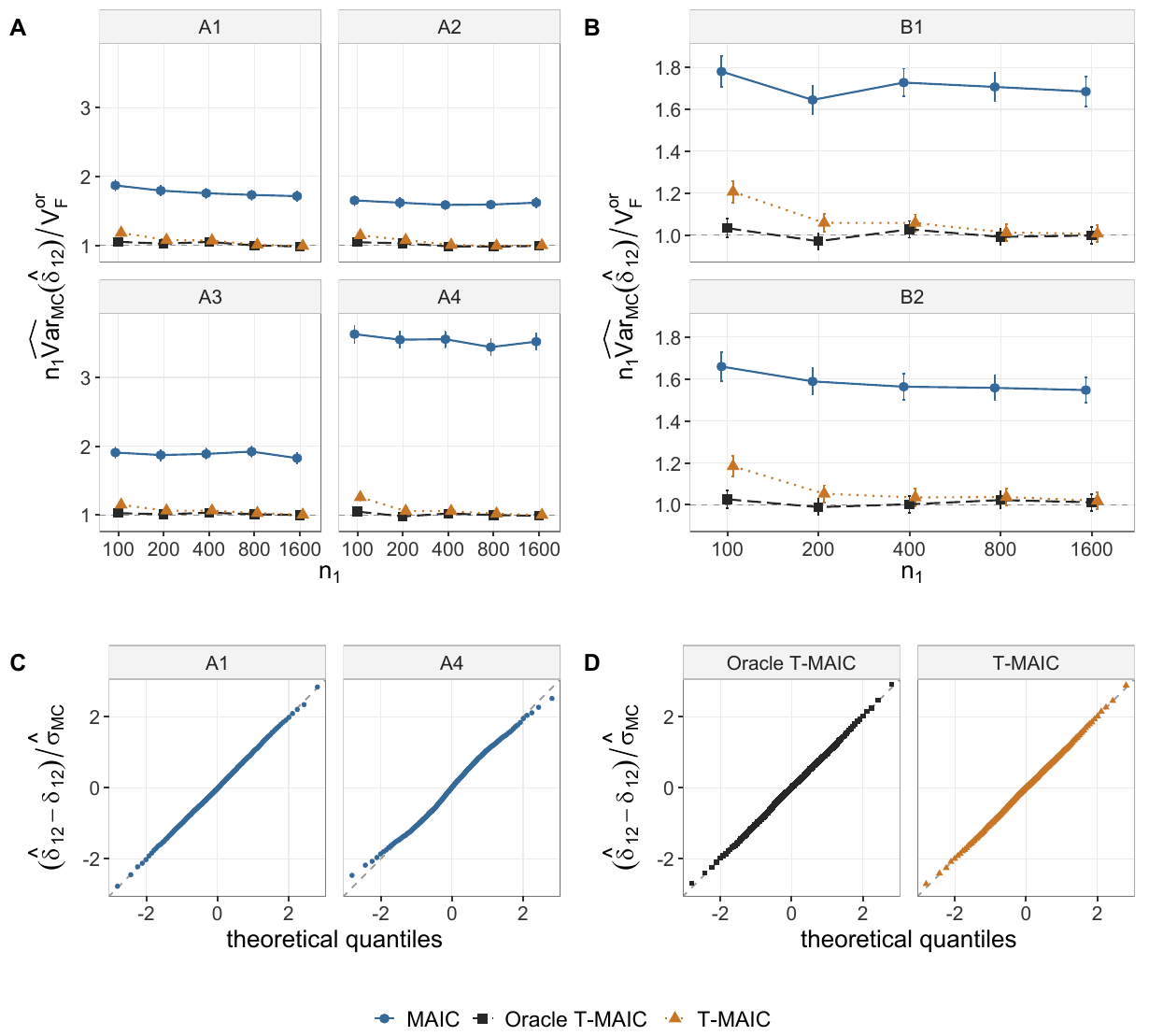}
\caption[Study~4: variance comparisons and normal Q--Q diagnostics.]{Study~4: variance comparisons and normal Q--Q diagnostics for \(\widehat{\delta}_{12}\). (A--B) Normalized variances \(n_1\widehat{\mathrm{Var}}_{\mathrm{MC}}(\widehat{\delta}_{12})/V_F^{\mathrm{or}}\), where \(\widehat{\mathrm{Var}}_{\mathrm{MC}}\) is the sample variance across Monte Carlo replications and \(V_F^{\mathrm{or}}\) is the variance of the limiting distribution of \(\sqrt{n_1}(\widehat{\delta}_{12}^{\mathrm{or}}-\delta_{12})\) for family \(F=A\) or \(B\), accounting for source and target sampling and calibration estimation. The gray horizontal dashed line marks a ratio of 1, indicating equality with the theoretical benchmark. Error bars show Monte Carlo uncertainty. (C--D) Empirical quantiles of \((\widehat{\delta}_{12}-\delta_{12})/\widehat{\sigma}_{\mathrm{MC}}\) against \(N(0,1)\) quantiles at \(n_1=1600\), for MAIC under A1 and A4 (C) and oracle and fitted T-MAIC under A4 (D). Here \(\delta_{12}\) is the population truth and \(\widehat{\sigma}_{\mathrm{MC}}=\{\widehat{\mathrm{Var}}_{\mathrm{MC}}(\widehat{\delta}_{12})\}^{1/2}\) is computed separately for each method--design combination. Diagonal dashed lines indicate equality of empirical and normal quantiles.}
\label{fig:sim1_universality}
\end{figure}

Web Figure~\ref{fig:sim1_universality} (panels A--B) plots each method's Monte Carlo variance relative to the asymptotic oracle T-MAIC variance, at the same sample size and allocation probabilities. Oracle T-MAIC ratios remained close to 1 across designs within each family. Note that the exact equality is not expected because the theoretical benchmark is asymptotic and the empirical variance is subject to Monte Carlo error. The excess variance of cross-fitted T-MAIC diminished as \(n_1\) increased, consistent with first-order equivalence to the oracle. In family B, the small-sample gap may reflect unequal allocation within strata, which leaves each outcome regression with fewer training observations in one stratum despite expected overall \(1{:}1\) balance. MAIC retained higher, design-dependent variance at each sample size. At \(n_1=1600\), normalized variances ranged from .98 to 1.02 for oracle and fitted T-MAIC. MAIC ratios ranged from 1.55 to 1.83 under A1, A2, A3, B1, and B2, and reached 3.52 under A4.

At \(n_1=1600\), normal Q--Q plots of standardized errors were approximately linear for MAIC under A1 but showed systematic curvature under A4 (Web Figure~\ref{fig:sim1_universality}C). Oracle and fitted T-MAIC closely followed the normal reference under A4 (Web Figure~\ref{fig:sim1_universality}D), consistent with the universal Gaussian limit despite non-Gaussian allocation imbalance. Results for other estimands, standard-error accuracy, and interval coverage are reported in the \href{https://94enrico.github.io/TMAIC/}{interactive supplement}.

\clearpage

\section{Data application}
\label{webapp:data_application}

\subsection{Trial populations, methods and results}

Semaglutide and dulaglutide are glucagon-like peptide-1 receptor agonists used to improve glycemic control in type 2 diabetes. The SUSTAIN FORTE trial \citep{supp-frias2021efficacy} compared once-weekly semaglutide 2~mg with semaglutide 1~mg, whereas SUSTAIN~7 \citep{supp-pratley2018semaglutide} randomized participants to two doses of each drug, semaglutide 0.5~mg and 1~mg, and dulaglutide 0.75~mg and 1.5~mg. The two trials included adults with inadequately controlled type 2 diabetes taking metformin, but had different inclusion criteria in terms of baseline glycated hemoglobin (HbA1c), body mass index (BMI) and duration of type 2 diabetes. 

Using IPD from both trials, we compared semaglutide 2~mg (treatment~1) with dulaglutide 1.5~mg (treatment~0), with semaglutide 1~mg (treatment~2) as the common comparator and SUSTAIN FORTE as the source trial. The target was the population from which participants in the two selected SUSTAIN~7 arms were recruited. The outcome was the change in HbA1c from baseline to week~40 (mmol/mol), with negative differences favoring semaglutide 2~mg. This data application is part of an evidence network that has been previously published in a network meta-analysis by \citet{supp-lingvay2022indirect}. We have adapted it here to illustrate the methodologies, and our results should not be used to support superiority claims for semaglutide versus dulaglutide. 

The estimand was \(\theta=\mu_1-\mu_0\), which we identified in two ways (Section \ref{s:notation_framework}). The anchored difference is \(\theta_A=(\nu_1-\nu_2)+(\mu_2-\mu_0)\) (both anchored formulations coincide for the mean difference) and the unanchored difference is \(\theta_U=\nu_1-\mu_0\). We treat the anchored comparison as primary and report the unanchored comparison as a secondary analysis, based on the same fitted weights and augmentations.

We analyze the participant-level data of the two trials, retaining the trial-specific derivations of the week~40 outcomes available in the analysis datasets. In SUSTAIN FORTE, we use observed week~40 HbA1c values, whereas in SUSTAIN~7, missing week~40 values were imputed by carrying forward the last observation. We retained participants with complete data on the required baseline variables and available week-40 HbA1c, which excluded 28 SUSTAIN FORTE participants and one SUSTAIN~7 participant. The analysis therefore included 933 source participants (468 receiving semaglutide 2~mg and 465 receiving semaglutide 1~mg) and 599 target participants (300 receiving semaglutide 1~mg and 299 receiving dulaglutide 1.5~mg). SUSTAIN FORTE randomized participants to the two semaglutide doses through a central interactive web response system, stratified by country (Japan or not Japan) \citep{supp-frias2021efficacy}. Because the block size was not disclosed to preserve allocation concealment, the primary analysis assumed permuted blocks within the two country strata, for which \(\Sigma_\Delta=0\) and the final term of Equation \ref{eq:generic_source_covariance} vanishes. As a sensitivity analysis, we declared Bernoulli randomization with a single stratum and \(\Sigma_\Delta=\pi_1\pi_2=0.25\). This changes only the source variance, not the weights or point estimates.

We balanced the SUSTAIN~7 means of age, sex (proportion female), baseline BMI, baseline HbA1c, and diabetes duration. The T-MAIC augmentation used separate Gaussian generalized additive models (GAMs) for each source arm, with cubic regression splines for the four continuous covariates, a sex main effect, tensor-product interactions for the six pairs of continuous covariates, and female-specific deviations of each spline. Each GAM was fitted by restricted maximum likelihood (REML) on the training folds of a five-fold cross-fitting scheme with independent uniform fold labels. Two-stage MAIC \citep{supp-remiro2022two} multiplied the MAIC weights by inverse fitted probabilities from a logistic treatment model with the five covariates as linear terms. The entropy-balancing estimator of \citet{supp-chen2023entropy}, labeled Chen MAIC, balanced the five target means within each source arm, without additional between-arm balancing functions.

We also report two comparisons that combine arm means without population adjustment, with variances equal to the sums of the arm-mean sampling variances: (1) the anchored comparison of \citet{supp-bucher1997results}, which uses all four arms; (2) a naive unanchored comparison, the SUSTAIN FORTE semaglutide 2~mg mean minus the SUSTAIN~7 dulaglutide 1.5~mg mean. For the population-adjusted methods, we used the variance estimator of Section \ref{sec:target_summary_inference} and 95\% Wald confidence intervals. The Full approach used the covariance of the target covariate and outcome summaries estimated from SUSTAIN~7 IPD, which is usually unavailable to the analyst but was estimable here. The Cauchy--Schwarz (CS) approach retained the variances of these summaries and bounded the covariances between the covariate and outcome summaries.

\begin{figure}[H]
\centering
\includegraphics[width=\linewidth]{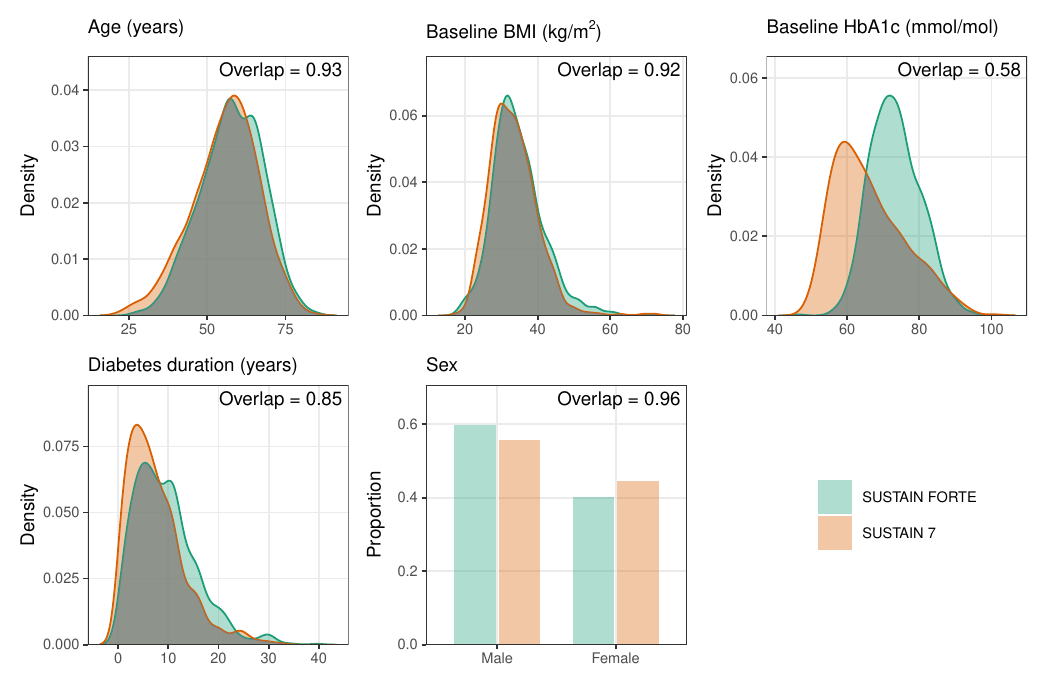}
\caption[Data application: covariate overlap between the trials.]{Data application: distributions of the covariates in SUSTAIN FORTE (source, \(n=933\)) and SUSTAIN~7 (target, \(n=599\)) before weighting. Continuous covariates show Gaussian kernel density estimates, with the area shared by the two densities shaded in gray; sex shows the proportions of men and women. The overlap coefficient is the area under the smaller of the two densities, or the sum of the smaller proportions for sex.}
\label{fig:application-overlap}
\end{figure}

Panel~A of Web Table~\ref{tab:application-summary} shows that, before weighting, SUSTAIN FORTE participants were older and had higher BMI, longer diabetes duration, and markedly higher baseline HbA1c than SUSTAIN~7 participants. The standardized mean difference was 0.84 for baseline HbA1c, compared with absolute values between 0.09 and 0.34 for the other covariates. This imbalance is consistent with the eligibility criteria, which required a screening HbA1c of 8.0--10.0\% (64--86~mmol/mol) in SUSTAIN FORTE and 7.0--10.5\% (53--91~mmol/mol) in SUSTAIN~7 \citep{supp-frias2021efficacy,supp-pratley2018semaglutide}. Web Figure~\ref{fig:application-overlap} shows that the overlap coefficient was 0.58 for baseline HbA1c and at least 0.85 for the remaining covariates, with 9.0\% of SUSTAIN FORTE participants and 50.8\% of SUSTAIN~7 participants having a baseline HbA1c below 64~mmol/mol. The SUSTAIN FORTE range nevertheless covered almost all SUSTAIN~7 values; the largest exception was diabetes duration, with 19 SUSTAIN~7 participants below the SUSTAIN FORTE minimum of 0.54 years.

The MAIC weights, shared by T-MAIC, had a pooled Kish effective sample size (ESS) of 195.2, i.e., 20.9\% of the 933 source participants. Because the largest weights fell in the semaglutide 2~mg arm, the arm-level ESS was 69.3 of 468 participants in that arm and 185.9 of 465 in the semaglutide 1~mg arm (Panel~B of Web Table~\ref{tab:application-summary}). Two-stage MAIC gave similar arm-level values, whereas Chen MAIC gave a more even ESS of 100.6 and 134.8. The MAIC weights balanced the pooled source sample on the five target means, but chance imbalance remained between the weighted arms. For instance, weighted mean baseline HbA1c was 65.2~mmol/mol in the semaglutide 2~mg arm and 67.1~mmol/mol in the semaglutide 1~mg arm, against a target mean of 66.1~mmol/mol (Web Table \ref{tab:application_weighted_baseline}).

\begin{figure}[H]
\centering
\includegraphics[width=\linewidth]{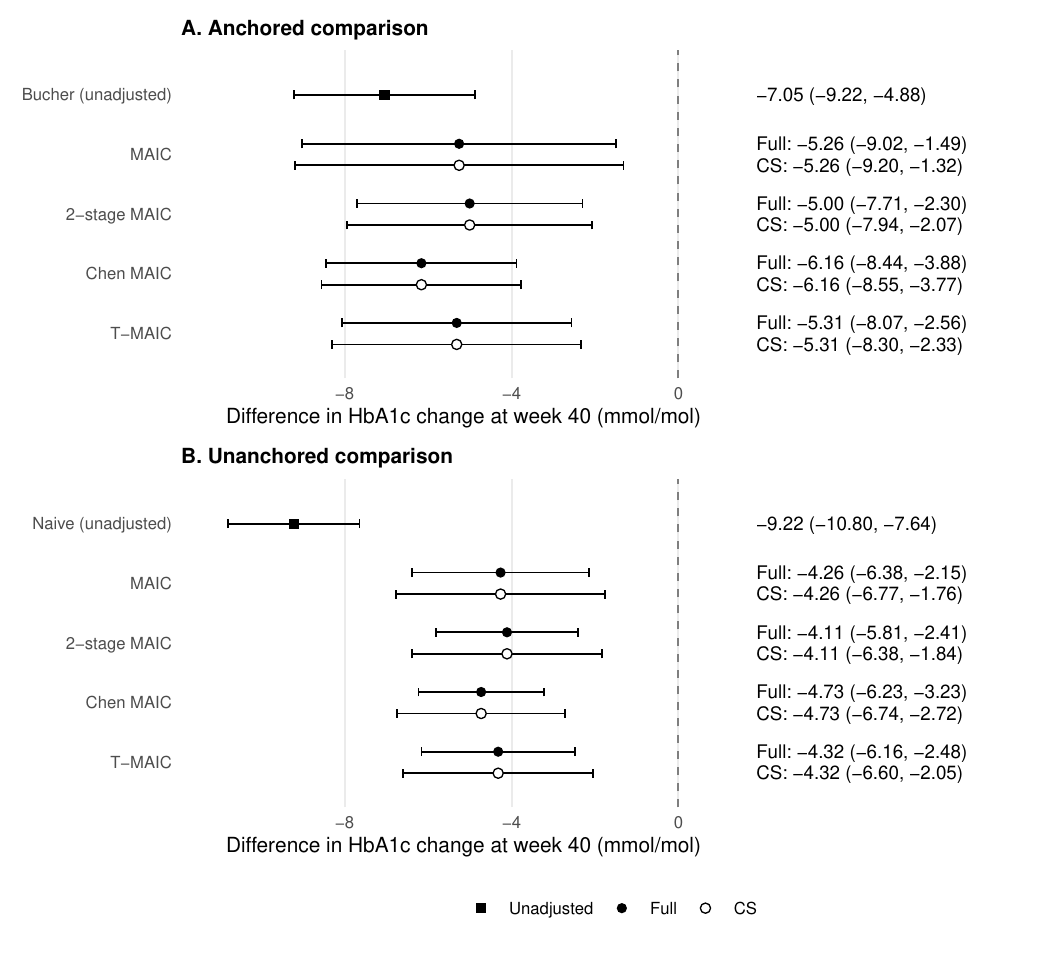}
\caption[Data application: anchored and unanchored estimates and confidence intervals.]{Data application: anchored (A) and unanchored (B) differences in HbA1c change from baseline to week~40 (mmol/mol) between semaglutide 2~mg and dulaglutide 1.5~mg, with 95\% confidence intervals. Negative values favor semaglutide 2~mg. Source inference assumes stratified permuted blocks within country strata. The first row of each panel is an unadjusted comparison: the Bucher comparison in A and the naive comparison of the SUSTAIN FORTE semaglutide 2~mg arm with the SUSTAIN~7 dulaglutide 1.5~mg arm in B. Neither applies population adjustment, and both intervals use independent arm-mean variances. Full, estimated full target covariance; CS, Cauchy--Schwarz bound.}
\label{fig:application-forest}
\end{figure}

All population-adjusted anchored estimates favored semaglutide 2~mg, with 95\% confidence intervals excluding zero under both covariance approaches (Panel~B of Web Table~\ref{tab:application-summary} and Web Figure~\ref{fig:application-forest}). MAIC estimated a difference of \(-5.26\)~mmol/mol, with a Full interval of \([-9.02,-1.49]\). T-MAIC gave a similar point estimate of \(-5.31\)~mmol/mol, with a narrower interval of \([-8.07,-2.56]\). Relative to MAIC, its estimated standard error decreased from 1.92 to 1.40 (27.0\%) under Full and from 2.01 to 1.52 (24.3\%) under CS. Two-stage MAIC estimated \(-5.00\)~mmol/mol, with a comparable standard-error reduction of 28.2\% under Full.

Chen MAIC gave the estimate furthest from MAIC, \(-6.16\)~mmol/mol, and the smallest standard error among the adjusted methods, 39.4\% below that of MAIC under Full. 
Because the SUSTAIN~7 contrast \(\widehat\mu_2-\widehat\mu_0=-4.77\)~mmol/mol enters every anchored estimate, the differences between the adjusted methods arise from the transported dose contrast \(\widehat\delta_{12}\). This contrast ranged from \(-0.23\)~mmol/mol for two-stage MAIC to \(-1.39\)~mmol/mol for Chen MAIC, compared with \(-0.49\)~mmol/mol for MAIC and \(-0.54\)~mmol/mol for T-MAIC. The smaller Chen MAIC standard error may reflect the finite-sample cost of the flexible GAM augmentation in an arm with an ESS of 69, or the different weights of Chen MAIC. We did not examine simpler working models that could separate these explanations.

The unadjusted Bucher estimate was \(-7.05\)~mmol/mol (\([-9.22,-4.88]\)), further from zero than every population-adjusted anchored estimate. Its interval was the narrowest because the comparison applies no weights, but the estimate applies to the target population in the absence of effect modification by the imbalanced covariates. Its difference from MAIC, 1.79~mmol/mol, arises from the transported dose contrast, which was \(-2.28\)~mmol/mol before weighting.

The unanchored estimates also favored semaglutide 2~mg, with intervals excluding zero under both covariance approaches, but lay closer to zero than the anchored estimates (Panel~C of Web Table~\ref{tab:application-summary} and Web Figure~\ref{fig:application-forest}). MAIC estimated \(-4.26\)~mmol/mol (\([-6.38,-2.15]\)) and T-MAIC \(-4.32\)~mmol/mol (\([-6.16,-2.48]\)). Relative to MAIC, the T-MAIC standard error decreased by 13.2\% under Full and 9.2\% under CS, compared with 27.0\% and 24.3\% for the anchored comparison. This smaller gain is consistent with the structure of the two estimates. The unanchored estimate depends on the source trial only through \(\widehat\nu_1\), whose standard error T-MAIC reduced by 18.4\%, whereas the anchored estimate depends on \(\widehat\delta_{12}\), whose standard error T-MAIC reduced by 36.1\%.

The naive unanchored estimate was \(-9.22\)~mmol/mol (\([-10.80,-7.64]\)), more than twice the MAIC estimate. Weighting moved the semaglutide 2~mg mean from \(-23.95\)~mmol/mol in the unweighted SUSTAIN FORTE arm to \(\widehat\nu_1=-18.99\)~mmol/mol under MAIC, which accounts for the 4.96~mmol/mol difference between the two estimates. Chen MAIC again gave the estimate furthest from MAIC, \(-4.73\)~mmol/mol, and the smallest standard error, 29.2\% below that of MAIC under Full.

The two formulations differ by \(\theta_U-\theta_A=\nu_2-\mu_2\), the transported minus the observed semaglutide 1~mg mean. This difference was 0.99~mmol/mol for MAIC and T-MAIC, 0.90 mmol/mol for two-stage MAIC and 1.43~mmol/mol for Chen MAIC, against \(-2.17\)~mmol/mol before weighting, which is the difference between the naive and Bucher estimates. If the unanchored condition also held for semaglutide 1~mg, this difference would be zero, so a difference beyond sampling variation would cast doubt on the analogous condition for semaglutide 2~mg. Under Full, the 95\% confidence interval for this difference included zero for every adjusted method, e.g., \([-1.15,3.13]\) for MAIC and \([-0.69,2.68]\) for T-MAIC, whereas the unweighted interval \([-3.66,-0.68]\) excluded zero. Note that a difference compatible with zero does not verify the condition for semaglutide 2~mg.

Declaring Bernoulli randomization changed every standard error by at most 0.0002 for the anchored and 0.0006 for the unanchored comparison. With a single stratum, the H\'ajek centering term \(b_x(a_x)\) gives the weighted residuals mean zero, so the imbalance component of Equation \ref{eq:generic_source_covariance} vanishes at first order under either declaration. The sensitivity analysis therefore does not show how a design with nonzero imbalance within country strata would change the standard errors.

Limitations of the analysis are that we did not examine other potential effect modifiers, such as background sulfonylurea use, which was permitted in SUSTAIN FORTE but not in SUSTAIN~7 \citep{supp-frias2021efficacy,supp-pratley2018semaglutide}. We assessed overlap only through the marginal distributions in Web Figure~\ref{fig:application-overlap}, not the joint covariate distributions. The working GAM was chosen during exploratory analysis, and we did not examine alternative outcome models, covariate sets, or effect scales. Finally, the trials differed in masking (SUSTAIN FORTE was double-blind and SUSTAIN~7 was open-label) and in the handling of missing week~40 outcomes, as discussed earlier.  

\subsection{Weighted balance and weight distributions}

\begin{figure}[H]
\centering
\includegraphics[width=\linewidth]{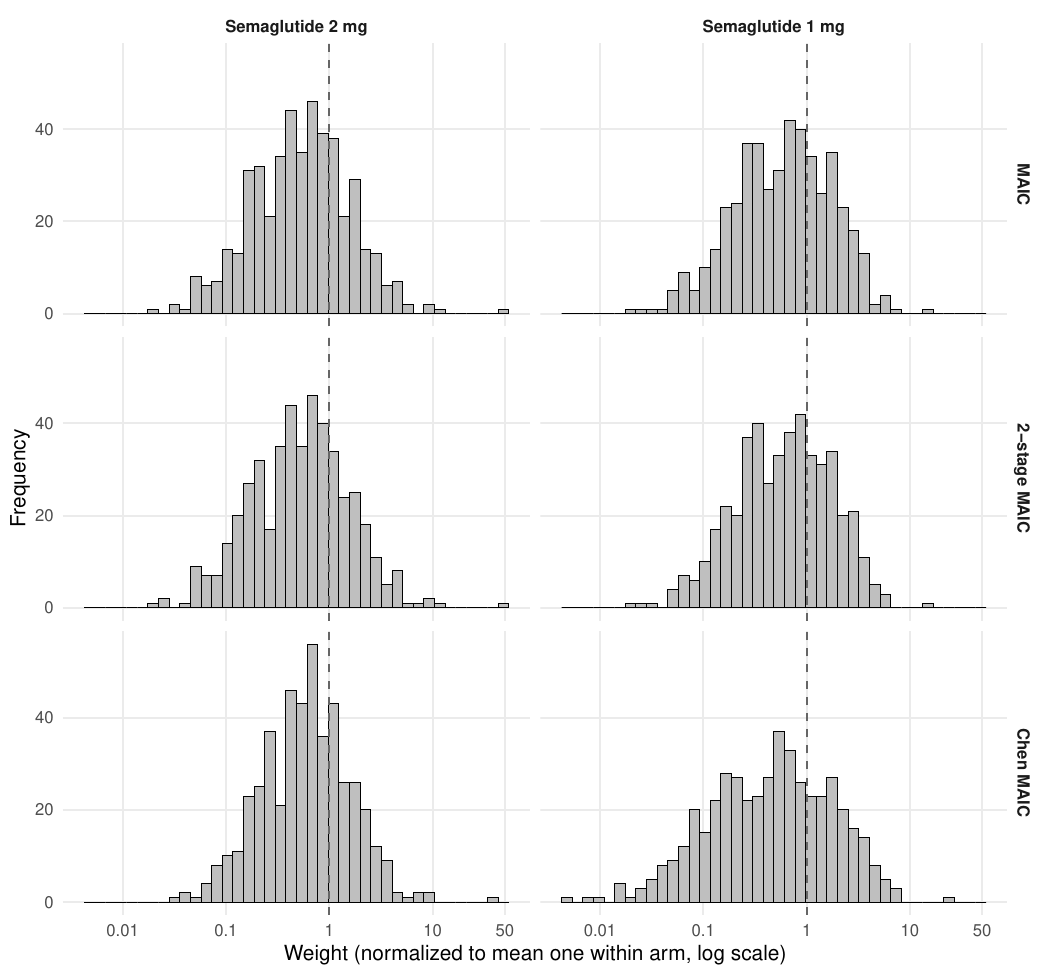}
\caption{Data application: distribution of the SUSTAIN FORTE weights by method and treatment arm, normalized to mean one within each arm and shown on a logarithmic scale. The dashed line marks the mean weight. MAIC and T-MAIC share the same weights. Two-stage MAIC and Chen MAIC define their weights within each arm.}
\label{fig:application-weights}
\par\smallskip\noindent\small \textbf{Abbreviations:} MAIC, Matching-adjusted indirect comparison; T-MAIC, Treatment-augmented matching-adjusted indirect comparison.
\end{figure}

This appendix reports covariate balance after weighting (Web Table~\ref{tab:application_weighted_baseline}) and the distribution of the weights (Web Figure~\ref{fig:application-weights}) in the data application. Weighted means and standard deviations use weights normalized to sum to one within each sample, and the effective sample size is the Kish ESS \((\sum_i w_i)^2/\sum_i w_i^2\). MAIC reproduced the five target means exactly in the pooled source sample, as required by its calibration constraints. Within arms, the MAIC weighted means departed from the target means, most markedly for diabetes duration, with 6.65 years in the semaglutide 2~mg arm and 8.34 years in the semaglutide 1~mg arm against a target mean of 7.47 years. Two-stage MAIC left similar departures, whereas Chen MAIC matched the target means exactly in each arm.

The weights were right-skewed under all three weighting methods, with medians between 0.50 and 0.65 against a within-arm mean of one (Web Figure~\ref{fig:application-weights}). In every arm, the largest weight exceeded the smallest by a factor of at least 800. Web Figure~\ref{fig:application-weights} therefore uses a logarithmic scale, so that the few large weights remain visible. 

After normalization to mean one within arm, the largest MAIC weight was 46.0 in the semaglutide 2~mg arm and 16.5 in the semaglutide 1~mg arm. The 10\% of semaglutide 2~mg participants with the largest MAIC weights held 45.0\% of the total weight in that arm. Two-stage MAIC gave a similar pattern, with maxima of 48.5 and 15.4. Chen MAIC reduced the largest weight in the semaglutide 2~mg arm to 35.1 but increased it to 21.7 in the semaglutide 1~mg arm, consistent with its more even arm-level ESS of 100.6 and 134.8.

\clearpage


\clearpage
\begin{table}[H]
\centering
\caption[Study~3. Relative efficiency and coverage for the risk difference.]{Study~3. Success, relative efficiency (RE) and coverage of 95\% confidence intervals for the risk difference under Bernoulli allocation (source \(1{:}3\), target \(1{:}1\), \(n_0=n_1=n_s\)).}
\label{tab:sim_binary_rd}

\fontsize{10}{9.7}\selectfont
\setlength{\tabcolsep}{2.6pt}
\renewcommand{\arraystretch}{1}
\smallskip
\begin{tabular*}{\linewidth}{@{\extracolsep{\fill}}clrrrrrr@{\hspace{3\tabcolsep}}rrrrrr@{}}
\hline
\noalign{\vskip 2pt}
\multicolumn{14}{@{}l}{\textbf{More frequent events}\quad\((\mu_0,\mu_1,\mu_2)=(0.3913, 0.4615, 0.3000)\)} \\[1pt]
& & \multicolumn{6}{c@{\hspace{3\tabcolsep}}}{Anchored \(\theta_A\)} & \multicolumn{6}{c}{Unanchored \(\theta_U\)} \\
\cmidrule(lr){3-8}\cmidrule(lr){9-14}
\(n_s\) & \textbf{Method} &
\textbf{Success} & \textbf{RE} & \textbf{Full} & \textbf{FO} & \textbf{PO} & \textbf{CS} &
\textbf{Success} & \textbf{RE} & \textbf{Full} & \textbf{FO} & \textbf{PO} & \textbf{CS} \\
\hline
100  & MAIC     & 100.00 & 1.00 & 92.8 & 92.3 & 92.2 & 94.5 & 100.00 & 1.00 & 90.4 & 90.0 & 89.7 & 92.7 \\
     & Oracle   & 100.00 & 1.13 & 93.6 & 93.0 & 93.1 & 95.5 & 100.00 & 1.12 & 92.1 & 91.2 & 91.7 & 94.1 \\
     & Logistic &  93.02 & 1.05 & 92.2 & 91.2 & 91.5 & 94.4 &  93.02 & 1.01 & 89.0 & 88.1 & 88.2 & 92.0 \\
     & GAM      &  29.18 & 1.03 & 92.0 & 91.0 & 91.4 & 94.4 &  29.20 & 0.94 & 90.5 & 88.6 & 89.8 & 92.7 \\
     & RF       &  99.90 & 0.99 & 92.8 & 92.7 & 92.4 & 94.7 &  99.90 & 0.97 & 90.6 & 90.3 & 90.0 & 92.9 \\
\hline
200  & MAIC     & 100.00 & 1.00 & 93.5 & 93.4 & 93.2 & 94.9 & 100.00 & 1.00 & 92.5 & 92.6 & 92.2 & 94.3 \\
     & Oracle   & 100.00 & 1.11 & 94.2 & 94.0 & 93.8 & 95.7 & 100.00 & 1.12 & 93.1 & 93.1 & 92.7 & 94.8 \\
     & Logistic &  99.98 & 1.07 & 92.5 & 92.5 & 92.3 & 94.3 &  99.98 & 1.05 & 91.1 & 90.7 & 90.9 & 93.0 \\
     & GAM      &  96.64 & 1.03 & 91.6 & 91.5 & 91.3 & 93.8 &  96.64 & 1.01 & 89.3 & 88.7 & 88.9 & 91.4 \\
     & RF       & 100.00 & 1.00 & 93.7 & 93.6 & 93.4 & 95.1 & 100.00 & 0.99 & 92.3 & 92.5 & 91.9 & 94.3 \\
\hline
400  & MAIC     & 100.00 & 1.00 & 93.6 & 93.7 & 93.4 & 95.1 & 100.00 & 1.00 & 93.3 & 93.5 & 93.0 & 94.5 \\
     & Oracle   & 100.00 & 1.12 & 94.1 & 94.2 & 93.8 & 95.7 & 100.00 & 1.12 & 93.7 & 93.8 & 93.5 & 94.9 \\
     & Logistic & 100.00 & 1.10 & 93.6 & 93.5 & 93.3 & 95.2 & 100.00 & 1.09 & 92.8 & 92.9 & 92.6 & 94.1 \\
     & GAM      & 100.00 & 1.09 & 93.3 & 93.2 & 92.9 & 94.6 & 100.00 & 1.07 & 91.9 & 92.0 & 91.6 & 93.6 \\
     & RF       & 100.00 & 1.04 & 93.9 & 94.0 & 93.7 & 95.4 & 100.00 & 1.02 & 93.5 & 93.5 & 93.4 & 94.5 \\
\hline
800  & MAIC     & 100.00 & 1.00 & 94.4 & 94.5 & 94.1 & 95.4 & 100.00 & 1.00 & 94.3 & 94.4 & 94.1 & 95.2 \\
     & Oracle   & 100.00 & 1.10 & 94.1 & 94.1 & 93.9 & 95.4 & 100.00 & 1.12 & 94.2 & 94.2 & 94.1 & 95.3 \\
     & Logistic & 100.00 & 1.08 & 93.7 & 93.8 & 93.5 & 95.2 & 100.00 & 1.09 & 93.8 & 93.8 & 93.7 & 95.0 \\
     & GAM      & 100.00 & 1.08 & 93.6 & 93.8 & 93.4 & 95.2 & 100.00 & 1.09 & 93.4 & 93.6 & 93.3 & 94.6 \\
     & RF       & 100.00 & 1.05 & 94.5 & 94.5 & 94.3 & 95.6 & 100.00 & 1.04 & 94.4 & 94.5 & 94.3 & 95.3 \\
\hline
1600 & MAIC     & 100.00 & 1.00 & 94.9 & 95.1 & 94.8 & 96.1 & 100.00 & 1.00 & 94.6 & 94.7 & 94.5 & 95.7 \\
     & Oracle   & 100.00 & 1.13 & 94.9 & 94.9 & 94.7 & 96.0 & 100.00 & 1.12 & 94.8 & 94.8 & 94.7 & 96.0 \\
     & Logistic & 100.00 & 1.12 & 94.6 & 94.7 & 94.5 & 96.0 & 100.00 & 1.11 & 94.6 & 94.7 & 94.6 & 95.8 \\
     & GAM      & 100.00 & 1.11 & 94.5 & 94.6 & 94.3 & 95.9 & 100.00 & 1.11 & 94.5 & 94.6 & 94.3 & 95.7 \\
     & RF       & 100.00 & 1.08 & 94.8 & 95.0 & 94.7 & 96.2 & 100.00 & 1.07 & 94.9 & 95.1 & 94.8 & 96.0 \\
\hline
\noalign{\vskip 3pt}
\multicolumn{14}{@{}l}{\textbf{Less frequent events}\quad\((\mu_0,\mu_1,\mu_2)=(0.1429, 0.1818, 0.1000)\)} \\[1pt]
& & \multicolumn{6}{c@{\hspace{3\tabcolsep}}}{Anchored \(\theta_A\)} & \multicolumn{6}{c}{Unanchored \(\theta_U\)} \\
\cmidrule(lr){3-8}\cmidrule(lr){9-14}
\(n_s\) & \textbf{Method} &
\textbf{Success} & \textbf{RE} & \textbf{Full} & \textbf{FO} & \textbf{PO} & \textbf{CS} &
\textbf{Success} & \textbf{RE} & \textbf{Full} & \textbf{FO} & \textbf{PO} & \textbf{CS} \\
\hline
100  & MAIC     & 100.00 & 1.00 & 90.1 & 90.2 & 89.7 & 92.0 & 100.00 & 1.00 & 86.1 & 86.4 & 85.8 & 88.1 \\
     & Oracle   & 100.00 & 1.10 & 91.7 & 91.8 & 91.4 & 93.3 & 100.00 & 1.10 & 88.6 & 88.6 & 88.3 & 90.5 \\
     & Logistic &  61.72 & 0.93 & 90.1 & 89.5 & 89.4 & 92.3 &  62.06 & 0.90 & 88.4 & 88.1 & 87.9 & 90.8 \\
     & GAM      &   6.44 & 1.01 & 92.5 & 91.9 & 91.3 & 94.7 &   7.30 & 0.97 & 91.8 & 90.4 & 91.0 & 94.2 \\
     & RF       &  84.88 & 0.93 & 93.9 & 94.0 & 93.4 & 95.5 &  85.06 & 0.93 & 93.0 & 93.5 & 92.6 & 94.7 \\
\hline
200  & MAIC     & 100.00 & 1.00 & 92.5 & 92.7 & 92.2 & 93.7 & 100.00 & 1.00 & 90.5 & 90.8 & 90.3 & 91.8 \\
     & Oracle   & 100.00 & 1.08 & 93.3 & 93.6 & 93.1 & 94.6 & 100.00 & 1.07 & 92.0 & 92.1 & 91.8 & 93.0 \\
     & Logistic &  97.24 & 0.98 & 91.2 & 91.3 & 90.7 & 93.0 &  97.24 & 0.96 & 88.8 & 88.8 & 88.5 & 90.5 \\
     & GAM      &  63.68 & 0.94 & 90.2 & 90.3 & 89.7 & 92.2 &  63.68 & 0.90 & 88.7 & 88.7 & 88.6 & 90.6 \\
     & RF       &  99.18 & 0.96 & 92.9 & 92.9 & 92.6 & 93.9 &  99.18 & 0.96 & 90.9 & 91.3 & 90.8 & 92.4 \\
\hline
400  & MAIC     & 100.00 & 1.00 & 93.5 & 93.8 & 93.4 & 94.5 & 100.00 & 1.00 & 92.5 & 92.8 & 92.4 & 93.5 \\
     & Oracle   & 100.00 & 1.09 & 94.1 & 94.3 & 93.9 & 95.1 & 100.00 & 1.09 & 93.3 & 93.6 & 93.1 & 94.4 \\
     & Logistic & 100.00 & 1.04 & 92.3 & 92.6 & 92.0 & 93.5 & 100.00 & 1.04 & 91.4 & 91.7 & 91.2 & 92.4 \\
     & GAM      &  99.34 & 1.02 & 91.5 & 91.7 & 91.4 & 93.0 &  99.34 & 1.01 & 90.5 & 90.6 & 90.3 & 91.8 \\
     & RF       & 100.00 & 0.98 & 93.6 & 93.8 & 93.5 & 94.5 & 100.00 & 0.97 & 93.0 & 93.2 & 92.8 & 93.5 \\
\hline
800  & MAIC     & 100.00 & 1.00 & 94.1 & 94.3 & 94.1 & 95.1 & 100.00 & 1.00 & 94.1 & 94.2 & 94.0 & 94.8 \\
     & Oracle   & 100.00 & 1.09 & 94.3 & 94.4 & 94.1 & 95.2 & 100.00 & 1.10 & 94.4 & 94.5 & 94.3 & 95.2 \\
     & Logistic & 100.00 & 1.06 & 93.8 & 93.9 & 93.7 & 94.8 & 100.00 & 1.07 & 93.6 & 93.8 & 93.5 & 94.5 \\
     & GAM      & 100.00 & 1.05 & 93.4 & 93.5 & 93.2 & 94.4 & 100.00 & 1.05 & 92.9 & 93.1 & 92.9 & 94.1 \\
     & RF       & 100.00 & 1.01 & 93.9 & 94.0 & 93.8 & 94.9 & 100.00 & 1.01 & 94.3 & 94.4 & 94.2 & 95.0 \\
\hline
1600 & MAIC     & 100.00 & 1.00 & 94.1 & 94.2 & 94.1 & 95.0 & 100.00 & 1.00 & 94.0 & 94.2 & 94.0 & 94.6 \\
     & Oracle   & 100.00 & 1.08 & 94.4 & 94.5 & 94.4 & 95.3 & 100.00 & 1.09 & 93.9 & 94.0 & 93.9 & 94.8 \\
     & Logistic & 100.00 & 1.07 & 94.0 & 94.1 & 93.9 & 94.9 & 100.00 & 1.07 & 93.5 & 93.6 & 93.4 & 94.1 \\
     & GAM      & 100.00 & 1.06 & 93.9 & 93.8 & 93.7 & 94.8 & 100.00 & 1.07 & 93.3 & 93.4 & 93.2 & 94.1 \\
     & RF       & 100.00 & 1.02 & 93.9 & 94.1 & 93.9 & 94.8 & 100.00 & 1.02 & 93.6 & 93.7 & 93.6 & 94.3 \\
\hline
\end{tabular*}
\par\smallskip
\raggedright
Success is the percentage of 5,000 replications with a valid point estimate. Full, FO, PO and CS give coverage (\%) among valid intervals. RE is the empirical variance of MAIC divided by that of the indicated method on replications valid for both and the oracle. Oracle, Logistic, GAM and RF denote T-MAIC variants.
\end{table}

\clearpage
\begin{table}[H]
\centering
\caption[Study~3. Relative efficiency and coverage for the log odds ratio.]{Study~3. Success, relative efficiency (RE) and coverage of 95\% confidence intervals for the log odds ratio under Bernoulli allocation (source \(1{:}3\), target \(1{:}1\), \(n_0=n_1=n_s\)).}
\label{tab:sim_binary_logor}

\fontsize{10}{9.7}\selectfont
\setlength{\tabcolsep}{2.6pt}
\renewcommand{\arraystretch}{1}
\smallskip
\begin{tabular*}{\linewidth}{@{\extracolsep{\fill}}clrrrrrr@{\hspace{3\tabcolsep}}rrrrrr@{}}
\hline
\noalign{\vskip 2pt}
\multicolumn{14}{@{}l}{\textbf{More frequent events}\quad\((\mu_0,\mu_1,\mu_2)=(0.3913, 0.4615, 0.3000)\)} \\[1pt]
& & \multicolumn{6}{c@{\hspace{3\tabcolsep}}}{Anchored \(\theta_A\)} & \multicolumn{6}{c}{Unanchored \(\theta_U\)} \\
\cmidrule(lr){3-8}\cmidrule(lr){9-14}
\(n_s\) & \textbf{Method} &
\textbf{Success} & \textbf{RE} & \textbf{Full} & \textbf{FO} & \textbf{PO} & \textbf{CS} &
\textbf{Success} & \textbf{RE} & \textbf{Full} & \textbf{FO} & \textbf{PO} & \textbf{CS} \\
\hline
100  & MAIC     &  99.86 & 1.00 & 97.9 & 97.8 & 97.7 & 99.0 & 100.00 & 1.00 & 92.5 & 92.1 & 91.9 & 94.9 \\
     & Oracle   &  99.96 & 1.15 & 97.8 & 97.5 & 97.6 & 98.9 & 100.00 & 1.14 & 94.2 & 93.2 & 93.6 & 96.0 \\
     & Logistic &  92.96 & 1.06 & 97.0 & 96.2 & 96.4 & 98.4 &  93.02 & 1.01 & 90.9 & 89.7 & 90.3 & 93.8 \\
     & GAM      &  29.16 & 1.03 & 97.2 & 96.2 & 96.7 & 98.5 &  29.20 & 0.93 & 91.6 & 90.3 & 90.8 & 93.9 \\
     & RF       &  99.74 & 0.99 & 98.1 & 97.8 & 97.7 & 99.1 &  99.90 & 0.96 & 93.3 & 92.8 & 92.6 & 95.1 \\
\hline
200  & MAIC     &  99.98 & 1.00 & 96.0 & 96.0 & 95.6 & 97.5 & 100.00 & 1.00 & 93.6 & 93.8 & 93.3 & 95.5 \\
     & Oracle   & 100.00 & 1.13 & 96.0 & 96.0 & 95.8 & 97.5 & 100.00 & 1.13 & 94.3 & 94.0 & 94.0 & 95.6 \\
     & Logistic &  99.98 & 1.08 & 94.7 & 94.7 & 94.3 & 96.6 &  99.98 & 1.05 & 91.9 & 91.6 & 91.6 & 93.9 \\
     & GAM      &  96.64 & 1.04 & 94.0 & 93.9 & 93.5 & 96.2 &  96.64 & 1.01 & 90.1 & 89.8 & 89.8 & 92.6 \\
     & RF       &  99.98 & 1.00 & 95.9 & 96.0 & 95.6 & 97.5 & 100.00 & 0.99 & 93.7 & 93.9 & 93.3 & 95.4 \\
\hline
400  & MAIC     & 100.00 & 1.00 & 94.8 & 95.0 & 94.7 & 96.0 & 100.00 & 1.00 & 93.8 & 94.0 & 93.6 & 95.0 \\
     & Oracle   & 100.00 & 1.13 & 95.2 & 95.3 & 94.9 & 96.5 & 100.00 & 1.13 & 94.0 & 94.1 & 94.0 & 95.6 \\
     & Logistic & 100.00 & 1.10 & 94.7 & 94.6 & 94.3 & 95.9 & 100.00 & 1.09 & 93.3 & 93.2 & 92.9 & 94.6 \\
     & GAM      & 100.00 & 1.09 & 94.2 & 94.3 & 93.9 & 95.5 & 100.00 & 1.07 & 92.4 & 92.4 & 92.1 & 94.1 \\
     & RF       & 100.00 & 1.04 & 95.0 & 95.2 & 94.8 & 96.2 & 100.00 & 1.02 & 93.8 & 94.0 & 93.7 & 95.1 \\
\hline
800  & MAIC     & 100.00 & 1.00 & 94.9 & 95.0 & 94.7 & 95.9 & 100.00 & 1.00 & 94.5 & 94.6 & 94.4 & 95.3 \\
     & Oracle   & 100.00 & 1.11 & 94.3 & 94.5 & 94.2 & 96.0 & 100.00 & 1.12 & 94.5 & 94.5 & 94.4 & 95.6 \\
     & Logistic & 100.00 & 1.09 & 94.3 & 94.3 & 94.0 & 95.7 & 100.00 & 1.09 & 94.0 & 94.1 & 93.8 & 95.3 \\
     & GAM      & 100.00 & 1.08 & 94.0 & 94.1 & 93.8 & 95.6 & 100.00 & 1.09 & 93.9 & 93.9 & 93.7 & 94.9 \\
     & RF       & 100.00 & 1.05 & 94.9 & 95.0 & 94.8 & 96.1 & 100.00 & 1.04 & 94.7 & 94.8 & 94.5 & 95.5 \\
\hline
1600 & MAIC     & 100.00 & 1.00 & 95.2 & 95.3 & 95.0 & 96.4 & 100.00 & 1.00 & 94.9 & 95.0 & 94.8 & 95.8 \\
     & Oracle   & 100.00 & 1.13 & 95.1 & 95.1 & 94.9 & 96.2 & 100.00 & 1.12 & 94.8 & 94.9 & 94.8 & 96.1 \\
     & Logistic & 100.00 & 1.12 & 94.8 & 94.9 & 94.6 & 96.2 & 100.00 & 1.11 & 94.8 & 94.9 & 94.7 & 95.8 \\
     & GAM      & 100.00 & 1.11 & 94.6 & 94.9 & 94.4 & 96.1 & 100.00 & 1.11 & 94.6 & 94.7 & 94.4 & 95.9 \\
     & RF       & 100.00 & 1.08 & 95.0 & 95.2 & 94.8 & 96.4 & 100.00 & 1.07 & 95.0 & 95.2 & 94.9 & 96.2 \\
\hline
\noalign{\vskip 3pt}
\multicolumn{14}{@{}l}{\textbf{Less frequent events}\quad\((\mu_0,\mu_1,\mu_2)=(0.1429, 0.1818, 0.1000)\)} \\[1pt]
& & \multicolumn{6}{c@{\hspace{3\tabcolsep}}}{Anchored \(\theta_A\)} & \multicolumn{6}{c}{Unanchored \(\theta_U\)} \\
\cmidrule(lr){3-8}\cmidrule(lr){9-14}
\(n_s\) & \textbf{Method} &
\textbf{Success} & \textbf{RE} & \textbf{Full} & \textbf{FO} & \textbf{PO} & \textbf{CS} &
\textbf{Success} & \textbf{RE} & \textbf{Full} & \textbf{FO} & \textbf{PO} & \textbf{CS} \\
\hline
100  & MAIC     &  94.76 & 1.00 & 96.5 & 96.8 & 96.2 & 97.6 &  97.60 & 1.00 & 92.5 & 92.7 & 92.1 & 95.0 \\
     & Oracle   &  95.60 & 1.13 & 96.4 & 96.4 & 96.2 & 97.7 &  98.42 & 1.03 & 95.2 & 95.3 & 94.8 & 96.6 \\
     & Logistic &  60.36 & 0.98 & 91.9 & 91.6 & 91.7 & 93.9 &  62.04 & 0.96 & 90.7 & 90.4 & 90.1 & 93.3 \\
     & GAM      &   6.34 & 1.05 & 93.4 & 92.7 & 92.7 & 95.6 &   7.30 & 0.97 & 92.3 & 92.6 & 92.3 & 95.1 \\
     & RF       &  82.70 & 0.85 & 95.8 & 96.1 & 95.6 & 97.1 &  85.00 & 0.90 & 95.6 & 96.0 & 95.2 & 97.2 \\
\hline
200  & MAIC     &  99.32 & 1.00 & 96.5 & 96.8 & 96.3 & 97.6 & 100.00 & 1.00 & 93.0 & 93.2 & 92.8 & 94.4 \\
     & Oracle   &  99.50 & 1.11 & 96.2 & 96.4 & 96.1 & 97.4 &  99.94 & 1.04 & 94.3 & 94.5 & 94.0 & 95.8 \\
     & Logistic &  96.78 & 1.05 & 94.2 & 94.3 & 94.0 & 95.8 &  97.24 & 1.01 & 90.7 & 90.7 & 90.4 & 92.8 \\
     & GAM      &  63.40 & 0.98 & 92.2 & 92.4 & 92.1 & 93.9 &  63.68 & 0.93 & 89.8 & 89.9 & 89.7 & 91.9 \\
     & RF       &  98.60 & 0.90 & 96.5 & 96.9 & 96.3 & 97.5 &  99.16 & 0.94 & 93.5 & 93.8 & 93.4 & 95.0 \\
\hline
400  & MAIC     & 100.00 & 1.00 & 96.5 & 96.7 & 96.3 & 97.5 & 100.00 & 1.00 & 93.5 & 93.7 & 93.4 & 94.5 \\
     & Oracle   & 100.00 & 1.13 & 96.3 & 96.4 & 96.2 & 97.2 & 100.00 & 1.09 & 94.4 & 94.6 & 94.3 & 95.7 \\
     & Logistic & 100.00 & 1.08 & 95.4 & 95.4 & 95.2 & 96.4 & 100.00 & 1.04 & 92.5 & 92.7 & 92.4 & 93.8 \\
     & GAM      &  99.34 & 1.06 & 94.6 & 94.8 & 94.4 & 95.9 &  99.34 & 1.02 & 91.6 & 91.8 & 91.4 & 93.1 \\
     & RF       &  99.96 & 0.98 & 96.7 & 96.9 & 96.6 & 97.4 & 100.00 & 0.97 & 94.1 & 94.2 & 94.0 & 94.9 \\
\hline
800  & MAIC     & 100.00 & 1.00 & 95.3 & 95.4 & 95.2 & 96.2 & 100.00 & 1.00 & 94.6 & 94.9 & 94.5 & 95.4 \\
     & Oracle   & 100.00 & 1.09 & 95.3 & 95.4 & 95.1 & 96.2 & 100.00 & 1.09 & 95.0 & 95.1 & 94.9 & 95.8 \\
     & Logistic & 100.00 & 1.07 & 94.7 & 94.8 & 94.6 & 95.8 & 100.00 & 1.06 & 94.3 & 94.5 & 94.3 & 95.0 \\
     & GAM      & 100.00 & 1.06 & 94.5 & 94.5 & 94.4 & 95.4 & 100.00 & 1.05 & 93.6 & 93.7 & 93.5 & 94.6 \\
     & RF       & 100.00 & 1.01 & 95.2 & 95.3 & 95.1 & 96.2 & 100.00 & 1.00 & 94.7 & 94.9 & 94.7 & 95.4 \\
\hline
1600 & MAIC     & 100.00 & 1.00 & 94.8 & 94.9 & 94.6 & 95.5 & 100.00 & 1.00 & 94.1 & 94.3 & 94.0 & 95.0 \\
     & Oracle   & 100.00 & 1.08 & 95.1 & 95.1 & 95.0 & 95.9 & 100.00 & 1.07 & 94.4 & 94.5 & 94.4 & 95.2 \\
     & Logistic & 100.00 & 1.06 & 94.6 & 94.7 & 94.5 & 95.6 & 100.00 & 1.06 & 93.8 & 93.8 & 93.8 & 94.6 \\
     & GAM      & 100.00 & 1.06 & 94.5 & 94.5 & 94.4 & 95.4 & 100.00 & 1.06 & 93.6 & 93.6 & 93.5 & 94.3 \\
     & RF       & 100.00 & 1.02 & 94.6 & 94.6 & 94.4 & 95.7 & 100.00 & 1.01 & 93.9 & 94.0 & 93.9 & 94.9 \\
\hline
\end{tabular*}
\par\smallskip
\raggedright
Success is the percentage of 5,000 replications with a valid point estimate. Full, FO, PO and CS give coverage (\%) among valid intervals. RE is the empirical variance of MAIC divided by that of the indicated method on replications valid for both and the oracle. Oracle, Logistic, GAM and RF denote T-MAIC variants.
\end{table}

\clearpage
\begin{table}[!ht]
\centering
\caption[Source randomization designs in Study~4.]
{Source randomization designs in Study~4.\\
Let \(\Delta_g=\{n_1(g)-\pi_1(g)n(g)\}/\sqrt{n_1}\) and \(\boldsymbol\Delta=(\Delta_0,\Delta_1)^\top\). The column \(\Sigma_\Delta\) gives the limiting covariance matrix of \(\boldsymbol\Delta\). Here \(I_2\) is the \(2\times2\) identity matrix and \(\Xi=\left(\begin{smallmatrix}1&-1\\-1&1\end{smallmatrix}\right)\). Universality comparisons are made within A1--A4 and within B1--B2, because comparisons between the two families also change the conditional treatment probabilities.}
\label{tab:sim1_randomization}

\small

\setlength{\tabcolsep}{2.5pt}
\begin{tabular}{@{}
    c
    >{\raggedright\arraybackslash}p{0.135\linewidth}
    c
    >{\raggedright\arraybackslash}p{0.298\linewidth}
    c
    >{\raggedright\arraybackslash}p{0.236\linewidth}
@{}}
\hline
\textbf{Code} &
\textbf{Design} &
\(\boldsymbol{\{\pi_1(0),\pi_1(1)\}}\) &
\textbf{Construction} &
\(\boldsymbol{\Sigma_\Delta}\) &
\textbf{Purpose} \\
\hline

A1 &
Bernoulli &
\((1/2,1/2)\) &
Independent treatment assignment within strata. &
\(I_2/8\) &
Reference design with independent \(O_p(\sqrt{n_1})\) within-stratum imbalance. \\[5pt]

A2 &
Stratified permuted blocks &
\((1/2,1/2)\) &
Permuted blocks of size four within each stratum, with two assignments to each treatment per complete block. &
\(0\) &
Suppresses first-order within-stratum imbalance while preserving the A1 marginal probabilities. \\[5pt]

A3 &
Cross-stratum pairing &
\((1/2,1/2)\) &
Participants are paired across strata by enrollment order, and each pair receives \((1,2)\) or \((2,1)\) with equal probability. Unmatched participants are randomized independently. &
\(\Xi/8\) &
Introduces cross-stratum imbalance covariance while preserving the A1 marginal probabilities. \\[5pt]

A4 &
Random stratum totals &
\((1/2,1/2)\) &
Draw \(R\in\{-1,1\}\) equiprobably, set
\(d_g=\min\{\lfloor\sqrt{n_1}\rfloor,\lfloor n(g)/2\rfloor\}\) and
\(n_1(g)=n(g)/2+(2g-1)Rd_g+R_g\), where \(R_g=0\) for even \(n(g)\) and \(R_g=\pm1/2\) otherwise, then randomize uniformly conditional on the totals. &
\(\Xi\) &
Yields \(\boldsymbol\Delta\rightsquigarrow R(-1,1)^\top\), a non-Gaussian two-point limit with covariance \(\Xi\), testing the Gaussian imbalance assumption. \\[5pt]

B1 &
Stratum-specific Bernoulli &
\((1/4,3/4)\) &
Independent assignment within strata using the stratum-specific probabilities. &
\(3I_2/32\) &
Reference design with nonconstant conditional treatment probabilities. \\[5pt]

B2 &
Stratified permuted blocks &
\((1/4,3/4)\) &
Permuted blocks of size four, with one treatment-1 assignment in stratum~0 and three in stratum~1. &
\(0\) &
Suppresses first-order imbalance while preserving the B1 marginal probabilities. \\

\hline
\end{tabular}

\end{table}

\clearpage
\begin{table}[htbp]
\patchcmd{\endtabular}{\vspace*{-20pt}}{}{}{}
\expandafter\patchcmd\csname endtabular*\endcsname{\vspace*{-20pt}}{}{}{}
\centering
\caption{Baseline characteristics and comparisons of semaglutide 2 mg versus dulaglutide 1.5 mg, anchored through semaglutide 1 mg (B) and unanchored (C): change in HbA1c from baseline to week 40 (week 40 minus baseline; mmol/mol).}
\label{tab:application-summary}
\small
\linespread{1}\selectfont
\renewcommand{\arraystretch}{1.15}
\setlength{\tabcolsep}{3pt}

\begin{tabular*}{\linewidth}{@{\extracolsep{\fill}}lrrr@{}}
\toprule
\multicolumn{4}{@{}l@{}}{\textbf{A. Baseline characteristics before weighting}} \\
\midrule
Covariate & \multicolumn{1}{c}{\shortstack{SUSTAIN FORTE\\$n=933$}} & \multicolumn{1}{c}{\shortstack{SUSTAIN~7\\$n=599$}} & SMD \\
\midrule
Age (years) & 57.81 (9.93) & 55.65 (10.60) & $0.211$ \\
Female (\%) & 40.2 & 44.4 & $-0.085$ \\
Baseline BMI (kg/m$^2$) & 34.61 (7.02) & 33.33 (6.53) & $0.188$ \\
Baseline HbA1c (mmol/mol) & 73.24 (6.91) & 66.13 (9.84) & $0.836$ \\
Diabetes duration (years) & 9.47 (6.17) & 7.47 (5.65) & $0.339$ \\
\bottomrule
\end{tabular*}

\par\vspace{1pt}
\setlength{\tabcolsep}{2pt}

\begin{tabular*}{\linewidth}{@{\extracolsep{\fill}}lrrrrrrr@{}}
\multicolumn{8}{@{}l@{}}{\textbf{B. Anchored difference in HbA1c change at week 40 (mmol/mol)}} \\
\midrule
 & \multicolumn{2}{c}{Source-arm ESS} & & \multicolumn{2}{c}{Full} & \multicolumn{2}{c@{}}{CS} \\
\cmidrule(lr){2-3}\cmidrule(lr){5-6}\cmidrule(l){7-8}
Method & \multicolumn{1}{c}{\shortstack{Sema 2 mg\\$n=468$}} & \multicolumn{1}{c}{\shortstack{Sema 1 mg\\$n=465$}} & Estimate & \multicolumn{1}{c}{95\% CI} & Width & \multicolumn{1}{c}{95\% CI} & Width \\
\midrule
Bucher & -- & -- & $-7.05$ & $[-9.22, -4.88]$ & 4.34 & -- & -- \\
MAIC & 69.3 & 185.9 & $-5.26$ & $[-9.02, -1.49]$ & 7.54 & $[-9.20, -1.32]$ & 7.88 \\
2-stage MAIC & 64.2 & 193.8 & $-5.00$ & $[-7.71, -2.30]$ & 5.41 & $[-7.94, -2.07]$ & 5.86 \\
Chen MAIC & 100.6 & 134.8 & $-6.16$ & $[-8.44, -3.88]$ & 4.56 & $[-8.55, -3.77]$ & 4.78 \\
T-MAIC & 69.3 & 185.9 & $-5.31$ & $[-8.07, -2.56]$ & 5.50 & $[-8.30, -2.33]$ & 5.97 \\
\midrule
\multicolumn{8}{@{}l@{}}{\textbf{C. Unanchored difference in HbA1c change at week 40 (mmol/mol)}} \\
\midrule
Naive & & & $-9.22$ & $[-10.80, -7.64]$ & 3.16 & -- & -- \\
MAIC & & & $-4.26$ & $[-6.38, -2.15]$ & 4.23 & $[-6.77, -1.76]$ & 5.01 \\
2-stage MAIC & & & $-4.11$ & $[-5.81, -2.41]$ & 3.39 & $[-6.38, -1.84]$ & 4.54 \\
Chen MAIC & & & $-4.73$ & $[-6.23, -3.23]$ & 3.00 & $[-6.74, -2.72]$ & 4.03 \\
T-MAIC & & & $-4.32$ & $[-6.16, -2.48]$ & 3.67 & $[-6.60, -2.05]$ & 4.55 \\
\bottomrule
\end{tabular*}

\par\vspace{5pt}
\begin{minipage}{\linewidth}
\footnotesize
\raggedright
\setlength{\parskip}{2pt}
\noindent Values in A are means (SD), except Female (\%). SMD: $(\bar{x}_S-\bar{x}_T)/\sqrt{(s_S^2+s_T^2)/2}$.
\par Negative effects favor semaglutide 2 mg. Pooled MAIC/T-MAIC ESS: 195.2/933. Source inference assumes stratified permuted blocks within country strata (Japan or not Japan). The Bucher and naive intervals use independent arm-mean variances and are shown under Full. Source-arm ESS in B also applies to C.
\par \textbf{Abbreviation:} SMD, Standardized Mean Difference; ESS, Effective Sample Size (Kish weight-concentration diagnostic); CI, Confidence Interval; Full, estimated full target covariance; CS, Cauchy--Schwarz bound; Width, upper minus lower limit (mmol/mol).
\end{minipage}
\end{table}

\clearpage
\begin{table}[htbp]
\centering
\caption{Matching covariates in SUSTAIN~7 and in SUSTAIN FORTE before and after weighting, for the pooled source sample and each source arm.}
\label{tab:application_weighted_baseline}
\small
\setlength{\tabcolsep}{3pt}
\begin{tabular*}{\linewidth}{@{\extracolsep{\fill}}lrrrrr@{}}
\toprule
Covariate & SUSTAIN~7 & \multicolumn{4}{c@{}}{SUSTAIN FORTE} \\
\cmidrule(l){3-6}
 & ($n=599$) & Unweighted & MAIC & 2-stage MAIC & Chen MAIC \\
\midrule
\multicolumn{6}{@{}l}{\textbf{Pooled source} ($n=933$)} \\
\midrule
Age (years) & 55.65 (10.60) & 57.81 (9.93) & 55.65 (10.43) & -- & -- \\
Female (\%) & 44.4 & 40.2 & 44.4 & -- & -- \\
Baseline BMI (kg/m$^2$) & 33.33 (6.53) & 34.61 (7.02) & 33.33 (6.42) & -- & -- \\
Baseline HbA1c (mmol/mol) & 66.13 (9.84) & 73.24 (6.91) & 66.13 (7.27) & -- & -- \\
Diabetes duration (years) & 7.47 (5.65) & 9.47 (6.17) & 7.47 (5.50) & -- & -- \\
ESS & 599 & 933.0 & 195.2 & -- & -- \\
\midrule
\multicolumn{6}{@{}l}{\textbf{Semaglutide 2 mg} ($n=468$)} \\
\midrule
Age (years) & 55.65 (10.60) & 57.68 (9.93) & 55.10 (10.24) & 55.09 (10.28) & 55.65 (10.26) \\
Female (\%) & 44.4 & 40.8 & 45.0 & 44.3 & 44.4 \\
Baseline BMI (kg/m$^2$) & 33.33 (6.53) & 34.81 (6.80) & 33.58 (5.66) & 33.45 (5.60) & 33.33 (5.69) \\
Baseline HbA1c (mmol/mol) & 66.13 (9.84) & 73.41 (6.88) & 65.23 (8.36) & 65.03 (8.42) & 66.13 (8.04) \\
Diabetes duration (years) & 7.47 (5.65) & 9.23 (6.23) & 6.65 (5.60) & 6.78 (5.76) & 7.47 (6.06) \\
ESS & 599 & 468.0 & 69.3 & 64.2 & 100.6 \\
\midrule
\multicolumn{6}{@{}l}{\textbf{Semaglutide 1 mg} ($n=465$)} \\
\midrule
Age (years) & 55.65 (10.60) & 57.94 (9.94) & 56.23 (10.60) & 56.17 (10.55) & 55.65 (10.64) \\
Female (\%) & 44.4 & 39.6 & 43.8 & 44.2 & 44.4 \\
Baseline BMI (kg/m$^2$) & 33.33 (6.53) & 34.40 (7.23) & 33.07 (7.13) & 33.25 (7.18) & 33.33 (7.31) \\
Baseline HbA1c (mmol/mol) & 66.13 (9.84) & 73.07 (6.95) & 67.09 (5.71) & 67.23 (5.73) & 66.13 (5.38) \\
Diabetes duration (years) & 7.47 (5.65) & 9.71 (6.11) & 8.34 (5.24) & 8.18 (5.17) & 7.47 (4.76) \\
ESS & 599 & 465.0 & 185.9 & 193.8 & 134.8 \\
\bottomrule
\end{tabular*}
\par\smallskip
\begin{minipage}{\linewidth}
\footnotesize
Values are means (SD), except Female (\%). Weighted means and SDs use weights normalized to sum to one within each sample.
MAIC and T-MAIC share the same weights. Two-stage MAIC and Chen MAIC weights are defined within each arm, so they have no pooled column.
ESS, Kish effective sample size $(\sum_i w_i)^2/\sum_i w_i^2$.
\end{minipage}
\end{table}

\clearpage

\clearpage

\clearpage

\clearpage

\end{document}